\documentclass[reprint,superscriptaddress,amsmath,amssymb,aps,pra]{revtex4-2}
\usepackage{mathtools}
\usepackage{graphicx}
\usepackage{bm}
\usepackage{braket}
\usepackage{mathrsfs}
\usepackage{times}
\usepackage{enumitem}
\usepackage{xcolor}
\usepackage{tikz}
\usetikzlibrary{matrix}
\usepackage{dsfont}

\usepackage{amsthm}

\newcommand{\HIS}{\mathcal{H}_{\mathrm{IS}}}%
\newcommand{\Pigs}{\Pi_{\mathrm{gs}}}%
\newcommand{\ncol}{n_{\mathrm{c}}}%

\newcommand{\Panc}{\Pi_{\mathrm{anc}}}%
\newcommand{\UDL}{U_{\mathrm{DL}}}%
\newcommand{\ORK}{\Omega^{\mathrm{RK}}}%
\newcommand{\conf}{\mathcal{X}}%

\theoremstyle{plain}
\newcounter{globalct}

\newtheorem{theorem}[globalct]{Theorem}
\newtheorem{lemma}[globalct]{Lemma}

\newtheorem{corollary}[globalct]{Corollary}

\newtheorem{proposition}[globalct]{Proposition}

\usepackage{ifthen}
\usepackage{algorithm}
\usepackage[noend]{algpseudocode}
\algrenewcomment[1]{\(\triangleright\) {\small\emph{#1}}}

\usepackage{hyperref}%
\hypersetup{colorlinks=true,allcolors=blue}%

\begin{document}

\title{Quantum approximation of the hardcore partition function with Rydberg atoms}

\author{Tian Xia}%
 \email{tian.xia.th@dartmouth.edu}
\affiliation{\mbox{Thayer School of Engineering, Dartmouth College, Hanover, New Hampshire 03755, USA}}

\author{Salil Bedkihal}%
\affiliation{\mbox{Thayer School of Engineering, Dartmouth College, Hanover, New Hampshire 03755, USA}}

\author{James D. Whitfield}%
\affiliation{\mbox{Department of Physics and Astronomy, Dartmouth College, Hanover, New Hampshire 03755, USA}}

\author{Mattias Fitzpatrick}%
\affiliation{\mbox{Thayer School of Engineering, Dartmouth College, Hanover, New Hampshire 03755, USA}}
\affiliation{\mbox{Department of Physics and Astronomy, Dartmouth College, Hanover, New Hampshire 03755, USA}}

\date{\today}

\begin{abstract}
Quantum computing promises to speed up classically hard combinatorial optimization problems. Recent algorithms on the Rydberg atom hardware platform observed a superlinear speedup over simulated annealing in solving the maximum independent set (MIS) problem on certain unit disk graph instances \cite{ebadi2022quantum}. Here, instead of using Rydberg atoms to solve the MIS problem exactly or finding maximal independent sets, we encode the hardcore Gibbs distribution with tunable fugacities in the ground state of a stoquastic frustration-free (SFF) parent Hamiltonian whose local terms are single-atom projectors conditioned on the Rydberg blockade. We analyze the algorithmic complexity of preparing SFF ground states on Rydberg-atom platforms using spectral filtering based on Chebyshev polynomial expansions and Jackson kernels, combined with detectability-lemma operators. We also develop complementary classical and quantum protocols for efficient state verification of the hardcore Gibbs distribution. Leveraging quantum samples produced on Rydberg devices, we obtain estimators for the hardcore partition function and generalize the framework to the estimation of the monomer-dimer partition function and the evaluation of the Tutte polynomial. Our approach highlights the interplay between quantum many-body dynamics, statistical mechanics, and graph theory. The proposed protocol improves the spectral-gap dependence of classical Glauber dynamics quadratically, from $1/\gamma$ to $1/\sqrt{\gamma}$.
\end{abstract}

\maketitle

\section{Introduction}\label{section:introduction}
In recent years, numerous quantum algorithms have been proposed to solve $\mathbf{NP}$-hard optimization problems that are classically intractable \cite{farhi2001quantum, smelyanskiy2001simulations, albash2018adiabatic, santoro2002theory, boixo2013experimental, johnson2011quantum, harrow2017quantum}. The fundamental idea behind various quantum optimization algorithms is based on the encoding of the target combinatorial problem in the ground state of a programmable system. Although there has been a larger body of work on quantum optimization of $\mathbf{NP}$-complete problems, quantum approximation schemes of $\mathbf{\#P}$-complete problems are relatively underexplored. The complexity class $\mathbf{\#P}$ was first introduced by Valiant \cite{valiant1979complexity}, and $\mathbf{\#P}$-complete problems are known to be at least as hard as $\mathbf{NP}$-complete problems \cite{valiant1979complexity2}. Many $\mathbf{\#P}$-complete problems involve computing the cardinality of exponentially large combinatorial structures (such as the number of independent sets in a graph \cite{dyer2002counting}, the number of colorings in a graph \cite{jerrum1995very, vstefankovivc2009adaptive}, the volume of convex bodies \cite{dyer1991random, dyer1991computing}, or the permanent of non-negative matrices \cite{jerrum2004polynomial}). From a statistical physics perspective, these problems are closely related to the task of estimating a Gibbs partition function. Mathematically, for a classical Hamiltonian ${H}_c: \conf \rightarrow \mathbb{R}$ specifying the energy of each configuration, where $\conf$ denotes the set of all valid configurations and $s$ is a valid configuration, the Gibbs distribution at inverse temperature $\beta$ is given by
\begin{equation} \label{equation:1}
 \pi_{\beta, \boldsymbol{\lambda}}(s) = \frac{1}{\Xi(\beta, \boldsymbol{\lambda})} \left[\prod _{i\in s}\boldsymbol{\lambda}_i\right]   e^{-\beta{H}_c(s)}
\end{equation}
where the normalization factor $\Xi: [0, \infty] \times [0, \infty]^n \rightarrow \mathbb{R}$
\begin{equation} \label{equation:2}
\Xi(\beta, \boldsymbol{\lambda}) = \sum_{s \in {\conf}} \left[\prod_{i\in s}\boldsymbol{\lambda}_i\right]e^{-\beta {H}_c(s)}
\end{equation}
is the grand canonical partition function with site-dependent fugacity $\boldsymbol{\lambda}$. For suitable $H_c$ and parameters, $\Xi$ is the (weighted) number of combinatorial objects: for constraint Hamiltonians $H_c\geq 0$ that count violated constraints this is the low-temperature limit $\Xi(\infty,\boldsymbol{\lambda})$, whereas for the hardcore model studied below, where the constraint is built into $\conf$, it is $\Xi(0,\boldsymbol{\lambda})$.

Previous works on approximately counting independent sets on graphs (or approximating the partition function) classically fall into two broad categories. Both categories hold under uniform fugacity ($\boldsymbol{\lambda} = [\lambda]^n$ where $n$ is the number of sites, and we will hereafter slightly abuse the notation $\lambda$ to denote uniform fugacity). The first line of research initiated by Weitz \cite{weitz2006counting} presented a fully polynomial-time approximation scheme (FPTAS) based on correlation decay for the partition function of graphs of maximum degree $\Delta_G$ when $\lambda < \lambda_c(\Delta_G)$, where {$\lambda_c(d)=(d-1)^{d-1}/(d-2)^{d}$ is the uniqueness threshold of the hardcore model on the infinite $d$-regular tree}. The second major line of celebrated works resorts to fast-mixing Markov chains that sample independent sets \cite{dyer1991random, dyer2002counting, dyer2000markov, martinelli2007fast, sinclair1989approximate, vigoda2001note}. {Complementing these algorithms, it is known that beyond $\lambda_c(\Delta_G)$ there is no polynomial-time approximation scheme for general graphs of maximum degree $\Delta_G$ unless $\mathbf{RP} = \mathbf{NP}$} \cite{sly2012computational}. In particular, for uniform sampling {($\lambda=1$)}, the approximation is $\mathbf{NP}$-hard if $\Delta_G \geq 6$. We stress that $\lambda_c(\Delta_G)$ is a worst-case threshold over all graphs of maximum degree $\Delta_G$. For restricted families such as planar or unit disk graphs, efficient sampling can persist beyond it (on $\mathbb{Z}^2$ strong spatial mixing holds up to $\lambda\approx 2.5$ \cite{vera2013improved}, whereas $\lambda_c(4)=27/16$), and hardness of approximation is established only at much larger fugacity. On the other hand, quantum computing holds great potential for advancing the computation of partition functions, though substantial challenges remain.

Quantum Markov chains \cite{szegedy2004quantum, magniez2007search} can improve the dependence on a reversible chain's spectral gap. We denote that discrete-step gap by $\gamma_{\mathrm{MC}}$, reserving $\gamma$ for the normalized parent Hamiltonian below. Under their respective walk-oracle and annealing assumptions, Refs.~\cite{harrow2020adaptive, arunachalam2022simpler} give partition-function algorithms using $\widetilde{\mathcal O}(\log|\conf|/(\varepsilon\sqrt{\gamma_{\mathrm{MC}}}))$ quantum-walk steps, with quantum phase estimation \cite{kitaev1995quantum} and amplitude estimation \cite{brassard2000quantum} as basic tools. The state-space dependence has been improved to $\widetilde{\mathcal O}(\log^{3/4}|\conf|/(\varepsilon\sqrt{\gamma_{\mathrm{MC}}}))$ under the access assumptions of Ref.~\cite{cornelissen2023sublinear}. Here $\varepsilon$ is a relative counting accuracy, and the chain gap is the relevant minimum along the algorithm's schedule. Related work studies approximation regimes for quantum partition functions and free energies, including dense local Hamiltonians and equivalences to other computational tasks \cite{Bravyi2022}.

\begin{figure*}
\includegraphics[width=\linewidth]{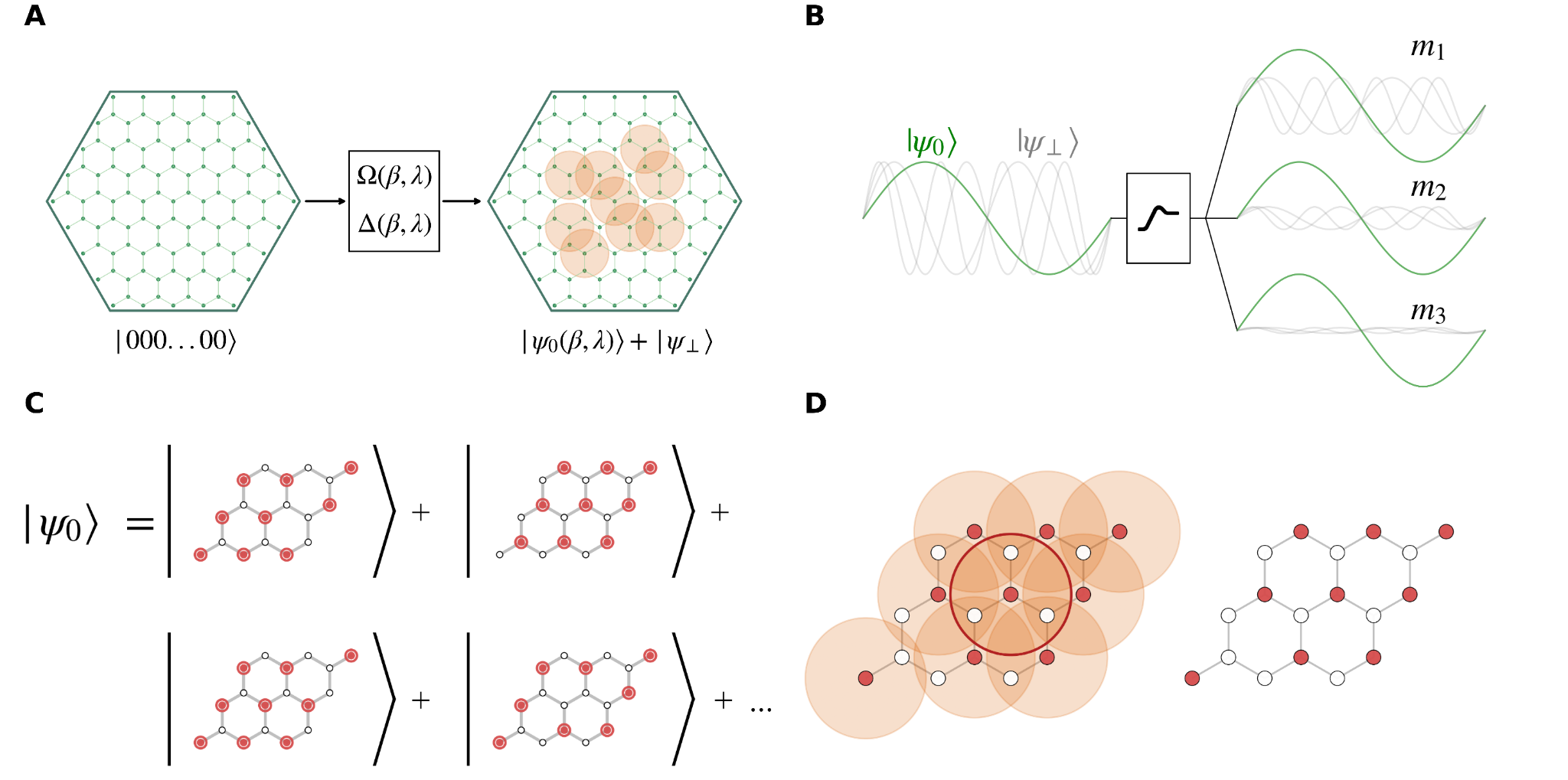}
\caption{\label{fig:wide}\textbf{Hardcore model in Rydberg atom arrays.} (\textbf{a}) Evolution of the arranged atoms under the parent Hamiltonian $H_q(\beta, \boldsymbol{\lambda})$. The atoms, initially in the ground state $\ket{00...000}$ are evolved by tuning the Rabi drive $\Omega(\beta, \boldsymbol{\lambda})$ and detuning $\Delta(\beta, \boldsymbol{\lambda})$ until the system has overlap with the Gibbs state $\ket{\psi_0(\beta, \boldsymbol{\lambda})}$ encoded as the ground state of the parent Hamiltonian $H_q$. (\textbf{b}) To prepare the ground state of $H_q$, we take advantage of the fact that $H_q$ is frustration-free, and implement an eigenvalue filter using the detectability lemma (DL) operator to damp eigenstates $\ket{\psi_{\perp}}$ that are perpendicular to the ground state $\ket{\psi_0}$, which encodes the Gibbs distribution. The filters are labeled by polynomial degrees $m_1 < m_2 < m_3...$, the larger of which damps stronger excitations, as illustrated by the grey wavefunctions that are effectively filtered out. (\textbf{c}) The ground state corresponds to a Gibbs distribution and a coherent superposition of all valid independent set configurations under the {inverse} temperature $\beta$ and fugacity $\boldsymbol{\lambda}$. (\textbf{d}) We adjust the blockade radius $r_b$ so that all of the neighbors of each atom in {the Rydberg state $\ket{r}\equiv\ket{1}$} are within the blockade radius $r_b$. A state consistent with the blockade physics is a valid independent set configuration, where each vertex in the independent set forbids neighbors to be included in the set. }
\end{figure*}

Recently, significant strides have been made in the realization of spin models with trapped neutral atoms \cite{bernien2017probing, labuhn2016tunable, guardado2018probing, lienhard2018observing, levine2018high}. Using optical tweezers, atoms can be individually arranged in fully programmable arrays in one \cite{endres2016atom}, two \cite{barredo2016atom, kim2016situ}, or even three dimensions \cite{barredo2018synthetic}. Armed with this new experimental progress, we propose an algorithm to prepare Gibbs states and approximately count the number of independent sets on unit disk graphs (UDG) on Rydberg atom arrays at any fugacity. The coherent filtering step has inverse-square-root gap dependence. Our key findings can be summarized below.

\textbf{(1)} Building on the parent-Hamiltonian framework of Wild et al.~\cite{wild2021quantum}, we develop coherent Gibbs-state preparation at finite positive site-dependent fugacities. The normalized projector parent is stoquastic and frustration-free, allowing us to combine the detectability lemma \cite{aharonov2011detectability,anshu2016simple} with Chebyshev filtering along an annealed fugacity schedule. For the logarithmic path extent $t_\star$ of Sec.~\ref{section:annealing}, an explicit fine ladder of $\ell=\mathcal O(1+nt_\star)$ stages has a product of consecutive squared overlaps bounded below by a constant. Under coherent DL access and certified gap bounds, sequential heralded filtering prepares the coherent Gibbs state to infidelity $\kappa$ using $\mathcal O(\ell\sqrt{1+\Delta_G^2/\gamma_{\min}}\log(2\ell/\kappa))$ expected DL sweeps. Here $\gamma_{\min}$ is the smallest parent gap on the chosen ladder, and $\gamma=n\gamma_{\mathrm{MC}}$ for the single-site heat-bath chain. A supplied coarse ladder with constant consecutive overlaps and the required coherent phase operations reduces the rung count to $\mathcal O(1+\sqrt{nt_\star})$, with the same gap dependence up to logarithms. Randomized walk lengths give unheralded traversal with an inverse-infidelity overhead, while heralded odd-walk rounds suppress excited weight. These constructions improve the inverse-gap exponent quadratically. An overall speedup also depends on the annealing path, ladder construction, and classical mixing behavior.

\textbf{(2)} We give a classical identity tester for distributions promised to be hardcore models on a known graph, assuming known finite positive activity bounds and sufficiently accurate reference marginals. At bounded degree, it uses $\widetilde{\mathcal O}(n\operatorname{poly}(\lambda_{\max},\lambda_{\min}^{-1})/\eta^2)$ samples for total-variation separation $\eta$. A two-point Le Cam argument \cite{yu1997assouad} gives the lower bound $\Omega(\log\lambda/\varepsilon_{\mathrm S})$ for large-fugacity alternatives separated by symmetric KL divergence $\varepsilon_{\mathrm S}$. For quantum verification, sequential local-projector measurements and a final independent-set readout certify the coherent target using $\widetilde{\mathcal O}((1+\Delta_G^2/\gamma)/\kappa)$ independent copies at infidelity threshold $\kappa$, with $n$ local tests per copy. A coherent filter reduces this to $\mathcal O(\kappa^{-1}\log(2/\delta))$ copies at failure probability $\delta$, with a gap-dependent cost per filtered test. Taking $\kappa=\eta^2$ also certifies total-variation accuracy $\eta$.

\textbf{(3)} Given sufficiently accurate Gibbs samples, we introduce a partition-function estimation framework combining fugacity annealing and site removal. A two-sided estimator on a supplied coarse ladder satisfying our overlap and length bounds uses $\widetilde{\mathcal O}((1+nt_\star)/\varepsilon^2)$ samples for relative accuracy $\varepsilon$, giving $\widetilde{\mathcal O}(n/\varepsilon^2)$ when $t_\star$ is polylogarithmic in $n$. State preparation and ladder construction contribute separately to the runtime. The framework applies to three-dimensional unit-ball graphs and, through suitable embeddings of the reduction graphs, to monomer-dimer partition functions and proper three-colorings. We also discuss the associated phase transitions and computational complexity.

In more detail, the content of the manuscript is organized as follows. In Sec.~\ref{section:stoquastic-sampling}, we introduce how to construct the parent Hamiltonian {$H_q(\beta, \boldsymbol{\lambda})$}. We discuss how to harness the detectability lemma for state preparation. In Sec.~\ref{section:verification}, we discuss classical identity testing within the hardcore family and quantum verification of its coherent encoding. In Sec.~\ref{section:algorithms-for-counting-independent-sets}, we provide a classical framework to approximate the hardcore partition function given access to a Rydberg Gibbs state sampler, and extend the framework to related approximation problems. We also discuss the finite temperature physics of regular lattices and related computational complexity results. A summary and outlook are provided in Sec.~\ref{section:summary-and-outlook}.

\section{Hardcore model Gibbs sampling} \label{section:stoquastic-sampling}

{The notation used throughout is summarized in Table~\ref{table:notation} of Appendix~\ref{appendix:notation}.} Given a graph $G = (V, E)$ and a vertex-dependent fugacity $\boldsymbol{\lambda}$, the hardcore Gibbs partition function in classical literature is defined as
\begin{equation} \label{equation:3}
    \mathcal{Z}(\boldsymbol{\lambda}) = \sum_{I \in \mathcal{S}(G)} \left[\prod_{i\in I} \boldsymbol{\lambda}_i\right]
\end{equation}
where $\mathcal{S}(G)$ denotes the set of independent sets of $G$. The fugacity induces a Gibbs measure $\pi$ on $G$. For the rest of the paper, we identify $\Xi(0, \boldsymbol{\lambda}) = \mathcal{Z}(\boldsymbol{\lambda})$. We are interested in preparing the Gibbs measure $\pi$ specifically on unit disk graphs. Unit disk graphs are geometric intersection graphs that have an edge $(u, v)$ if and only if $\|u-v\|_2 \leq 1$.  It is also important to note that every induced subgraph is also a unit disk graph. {Unit disk graphs have bounded degree only if the points have a minimum separation, as is the case for atoms in tweezer arrays. Whenever we write $\Delta_G=\mathcal{O}(1)$ this is assumed.} The maximum independent set problem on unit disk graphs is $\mathbf{NP}$-complete \cite{CLARK1990165}, and appears in many possibly practical situations such as wireless network designs \cite{1456167}.

\subsection{Parent Hamiltonian}\label{section:parent}

We are interested in encoding the hardcore Gibbs measure into the ground state of a parent Hamiltonian. The Gibbs measure $\pi$ with the grand canonical partition function in Eq.~(\ref{equation:2}) can be expressed as a pure coherent encoding
\begin{equation}
    \ket{\Psi(\beta, \boldsymbol{\lambda})} = \frac{1}{\sqrt{\Xi}} \sum_{s} \left[\prod_{i\in s} \boldsymbol{\lambda}_i^{1/2}\right]e^{-\beta H_c(s)/2} \ket{s}
\end{equation}
where $H_c(s)$ is the classical energy.

For the hardcore model, given a graph $G = (V, E)$, we assign to each independent set $I$ a Hamiltonian $H_c(I) = -\sum_i n_i$ which is the negative cardinality of the set. In this convention, low-energy states are large independent sets. Assign to each vertex $i$ a site-local fugacity $\boldsymbol{\lambda}_i$. The resulting coherent hardcore quantum Gibbs state is
\begin{equation} \label{equation:5}
\begin{aligned}
    &\ket{\Psi} = \frac{1}{{\sqrt{\Xi_G}}} \sum_{I \in \mathcal{S}(G)} \left[\prod_{i \in I} \boldsymbol{\lambda}_i ^{1/2}\right] e^{\beta|I|/2} \ket{I} \\
\end{aligned}
\end{equation}
with a partition function $\Xi_G = \sum_{I\in \mathcal{S}(G)}\left[\prod_{i \in I} \boldsymbol{\lambda}_i\right] e^{\beta|I|}$ which is the generalized version of the hardcore Gibbs partition in Eq.~(\ref{equation:3}). {Only the effective fugacities $\omega_i:=\boldsymbol{\lambda}_ie^{\beta}$ enter, $\Xi_G(\beta,\boldsymbol{\lambda})=\mathcal{Z}(e^{\beta}\boldsymbol{\lambda})$, so that a change of temperature is equivalent to a uniform rescaling of all fugacities; we keep both parameters to make contact with Ref.~\cite{wild2021quantum}.} It is instructive to analyze the quantum state in several limit cases. When $\beta = 0$ and $\boldsymbol{\lambda} = \mathbf{1}$, the quantum state is a uniform superposition of all independent sets of $G$. When $\beta \rightarrow \infty$ at fixed $\boldsymbol{\lambda} > 0$, the distribution concentrates on maximum independent sets. Therefore, sampling at zero temperature is equivalent to finding the maximum independent set of $G$. {Where $\ket{\Psi}$ appears below as the ground state of the parent Hamiltonian it is also written $\ket{\psi_0}$, and $\ket{\psi_\perp}$ denotes any state orthogonal to it.}

To construct a parent Hamiltonian for the hardcore Gibbs state, we follow Ref.~\cite{wild2021quantum}. For finite positive activities, we work on $\HIS$ and consider an ergodic reversible heat-bath chain converging to the classical equilibrium distribution $\pi$ at inverse temperature $\beta$. Its row-stochastic transition matrix is $M(\beta, \boldsymbol{\lambda}) = (1/n)\sum_k M_k(\beta, \boldsymbol{\lambda})$, where $M_k(\beta, \boldsymbol{\lambda})$ updates site $k$. Each update satisfies detailed balance: for any two microstates $s,s'$, $\pi(s)\,[M_k]_{s,s'} = \pi(s')\,[M_k]_{s',s}$. A similarity transformation converts $M$ into the real symmetric parent Hamiltonian
\begin{equation}\label{equation:6}
    H_q(\beta, \boldsymbol{\lambda}) = n\left(\mathbb{I} - e^{-\frac{1}{2}(\beta H_c - {\Lambda})}Me^{\frac{1}{2}(\beta H_c - {\Lambda})}\right)
\end{equation}
where $\Lambda = \sum_i n_i \ln \boldsymbol{\lambda}_i$. Equivalently, with $D=\operatorname{diag}(\pi)$, the symmetrized transition is $D^{1/2}MD^{-1/2}$.

Consider the Glauber heat-bath Markov chain \cite{glauber1963time, luby1999fast, dyer2000markov} on independent sets with effective fugacity $\omega_i = \boldsymbol{\lambda}_i e^{\beta}$. In each update step, a vertex $i$ is selected uniformly at random. If all neighbors of $i$ are unoccupied, the occupation of site $i$ is resampled from the conditional Gibbs distribution: $n_i$ is set to $1$ with probability $\omega_i/(1+\omega_i)$ and to $0$ with probability $1/(1+\omega_i)$, independently of the current value of $n_i$. If any neighbor is occupied, the independent set constraint forces $n_i = 0$. The constraint is enforced by the projector {$P_i^{(0)}$}, which is a special case of a generalized family of projectors.
\begin{equation}
    P_i^{(d)} = \prod_{\substack{s = 0 \\s\neq d}}^{|\mathcal{N}(i)|} \frac{\sum_{{j\in\mathcal{N}(i)}}n_j - s}{d - s}, \quad d = 0,1,...,|\mathcal{N}(i)|,
\end{equation}
{which projects onto the configurations with exactly $d$ excited neighbors of site $i$}. A simple algebraic expansion gives
\begin{equation}
    P_i^{(0)}= \prod_{s = 1}^{|\mathcal{N}(i)|} \left(1 - \frac{\sum_{{j\in\mathcal{N}(i)}}n_j}{s}\right) = \prod_{j \in \mathcal{N}(i)} (1 - n_j),
\end{equation}
which enforces the independent set constraint, since the projector forbids all neighboring excitations if $n_i = 1$. The local heat-bath transition yields the parent Hamiltonian for sampling independent sets at every fugacity
\begin{equation} \label{equation:9}
    H_q(\beta, \boldsymbol{\lambda}) = \sum_{i}P_i^{(0)} \left[V_i^en_i + V_i^g (1-n_i) - {\ORK_i} \sigma_i^x\right]
\end{equation}
with parameters {$\ORK_i = \omega_i^{1/2}/(1+\omega_i)$, $V_i^e = 1/(1+\omega_i)$, $V_i^g = \omega_i/(1+\omega_i)$},
and the {neighborhood} projector
\begin{equation}
    P_{i}^{(0)} = \sum_{S \subseteq \mathcal{N}(i)} (-1)^{|S|} \prod_{j \in S} n_j.
\end{equation}%
In the case {$(\ORK_i)^2 = V_i^e V_i^g$}, which holds by construction, the parent Hamiltonian $H_q$ is a Rokhsar--Kivelson (RK) Hamiltonian that is local, stoquastic, and frustration-free (SFF) \cite{castelnovo2005quantum} {(Appendix~\ref{appendix:FF}). With the parameters above each local term is an orthogonal projector,
\begin{equation}\label{equation:Hi-projector}
H_i=P_i^{(0)}\otimes\ket{\phi_i^\perp}\bra{\phi_i^\perp},\qquad \ket{\phi_i^\perp}=\frac{\omega_i^{1/2}\ket{0}_i-\ket{1}_i}{\sqrt{1+\omega_i}},
\end{equation}
and $\mathbb{I}-H_i$ is exactly the symmetrized heat-bath update of site $i$, so that $H_q=\sum_iH_i$ coincides with Eq.~(\ref{equation:6}).

Two properties of $H_q$ are used throughout. First, every $H_i$ maps the independent-set subspace $\HIS:=\mathrm{span}\{\ket{I}: I\in\mathcal{S}(G)\}$ to itself, and all statements below about the uniqueness of the ground state and about the spectral gap $\gamma$ refer to the restriction of $H_q$ to $\HIS$. On the full $2^n$-dimensional space the kernel of $H_q$ is highly degenerate, because a configuration that violates the blockade freezes the terms around the violation (for instance $H_q\ket{1^n}=0$ if $G$ has no isolated vertex). The blockade penalty $\sum_{\langle i,j\rangle}n_in_j$ commutes with every $H_i$ and may be added to lift this degeneracy without affecting frustration-freeness. Second, the detectability lemma used below requires $H=\sum_iH_i$ with projectors $H_i^2=H_i$, which holds identically for Eq.~(\ref{equation:9}). For a general frustration-free Hamiltonian with $0\preccurlyeq H_i\preccurlyeq\mathbb{I}$ one replaces each term by the projector $H_i'$ onto its range; $H'=\sum_iH_i'\succcurlyeq H$ has the same ground space and a gap $\gamma'\geq\gamma$. If instead $\|H_i\|>1$, as for the normalization of Ref.~\cite{wild2021quantum} where $H_i=(1+\omega_i^{-1})H_i'$, then $H'\preccurlyeq H$ and one only has $\gamma'\ge\gamma\min_i\omega_i/(1+\omega_i)$.}
Hereafter, we simply assume, without loss of generality, that $H$ can be written as a sum of projectors {$H_i$ with $H_i^2 = H_i$}.

\subsection{Computation Model}\label{section:model}

In this subsection, we provide a physical model in which the parent Hamiltonian in Eq.~(\ref{equation:9})  can be efficiently implemented. In recent years, multiple groups have demonstrated coherent control of a large number of neutral atoms in a 2D plane using optical tweezers \cite{levine2018high, bernien2017probing, labuhn2016tunable, guardado2018probing, lienhard2018observing}. In neutral atom systems, each atom is a qubit with a ground state $\ket{0}$ and a highly excited Rydberg state $\ket{1}$. The quantum dynamics of the system is described by the Rydberg Hamiltonian ${H}_R$
\begin{equation} \label{equation:11}
{H}_R = \frac{\hbar}{2}\sum_i\Omega_i \sigma_i^x -\hbar\sum_i \Delta_i n_i + \sum_{\langle i, j\rangle}V_{ij} n_in_j
\end{equation}
where $n_i = \ket{1}_i\bra{1}$ is the occupancy number and $V_{ij} = V_0/(|r_i - r_j|)^6$ is the interaction potential that defines the blockade radius. The terms $\Omega_i$ and $\Delta_i$ are respectively the Rabi frequency and laser detuning at atom $i$ that realize a homogeneous two-photon coupling between ground and Rydberg states.

Several limitations exist in using the Rydberg atoms to optimize for maximum independent sets, both from a utility perspective and from a computational complexity perspective. Since the platform is restricted to unit disk graphs, it lacks the ability to handle arbitrary graphs {that are not unit disk graphs}. It is proven to be $\mathbf{NP}$-hard to determine whether an arbitrary graph can be embedded into a unit disk graph \cite{BREU19983}, and therefore, there are no methods to encode arbitrary graphs into the Rydberg platform without incurring physical or computational overheads. To make the platform more applicable for general-purpose combinatorial optimization, multiple methods have been explored to extend the platform to compute maximum independent sets on graphs beyond the unit disk graphs \cite{kim2022rydberg, byun2022finding, lechner2015quantum, qiu2020programmable, dlaska2022quantum, nguyen2023quantum}. However, these approaches are either limited by the specific types of graph under consideration \cite{byun2022finding}, or require higher-dimension topologies that are difficult to implement \cite{kim2022rydberg}. Alternatively, schemes that design gadgets have been proposed \cite{nguyen2023quantum}, but their implementation requires a $\mathcal{O}(n^2)$ blowup on the number of vertices, which in turn {degrades} the approximation ratio. Finally, schemes involving nonlocal interactions require either complex four-body interactions \cite{lechner2015quantum, dlaska2022quantum} or tunable Ising interactions \cite{qiu2020programmable}.

\subsection{Hardcore Gibbs State Preparation}\label{section:preparation}

Preparing a hardcore Gibbs state on a quantum computer poses an interesting tension between computational complexity and physical intuition. From the perspective of complexity theory, above the uniqueness threshold, the problem becomes $\mathbf{NP}$-hard {in the worst case over graphs of maximum degree $\Delta_G$}. Yet, from a physics standpoint, suitable ergodic couplings to a thermal bath can drive an open quantum system toward a mixed thermal state, but this physical mechanism provides no general rapid-mixing guarantee. This motivates dissipative Gibbs state preparation as a quantum computing strategy, in which engineered coupling to a controlled environment drives the system into the desired thermal state. In practice, this can be achieved using Lindbladian dynamics or quantum channels tailored to have the Gibbs state as their unique fixed point \cite{chen2023quantum}. By tuning the system--bath interaction rates and spectral properties, one can target specific temperatures and Hamiltonians, including those corresponding to the hardcore model. While this approach exploits natural thermalization processes, it also faces challenges, including engineering the required dissipators with high precision, avoiding unwanted heating or decoherence, and ensuring the convergence time remains practical for large systems. For a quantum channel whose restriction to diagonal density matrices is the heat-bath update, that invariant classical sector reproduces the corresponding distribution dynamics and its spectrum. This observation neither fixes the spectrum on coherences nor proves a gap for the entire Liouvillian. In particular, a diagonal classical embedding does not prepare the pure square-root encoding $\ket\Psi$. The coherent filtering construction below addresses that stronger state-preparation task.

{Preparing the parent ground state and measuring it is sufficient to sample the hardcore measure. Classical sampling alone does not supply the phases or coherence required for ground-state preparation.} Ground state preparation is known to be a notoriously hard problem. The runtime of many ground state preparation algorithms is inherently dependent on the spectral gap of the Hamiltonian.
For finite positive activities, the parent spectrum is related exactly to that of the reversible heat-bath transition matrix. Write $\widetilde M=D^{1/2}MD^{-1/2}$, with $D=\operatorname{diag}(\pi)$, so $H_q=n(\mathbb I-\widetilde M)$ on $\HIS$. The chain is irreducible and aperiodic, and each symmetrized heat-bath update is a projector, so $1=\eta_1>\eta_2\ge\cdots\ge0$. The Perron vector of $\widetilde M$ is the coherent Gibbs state, which is the unique ground state on $\HIS$. Define $\gamma_{\mathrm{MC}}=1-\eta_2$. Then
\begin{equation}\label{equation:gap-relation}
 \gamma=n(1-\eta_2)=n\gamma_{\mathrm{MC}}.
\end{equation}
This is exactly the gap of the continuous-time heat-bath generator $n(M-\mathbb I)$, with rate one per site and relaxation time $1/\gamma$. A discrete batch of $n$ random single-site updates instead has gap
\begin{equation}\label{equation:discrete-sweep-gap}
 \operatorname{gap}(M^n)=1-\eta_2^n
             =1-(1-\gamma/n)^n.
\end{equation}
These conventions agree to leading order for a small parent gap, but the gaps are not identical. For $0<\eta<1/2$, the standard lower bound
$t_{\mathrm{mix}}(\eta)\ge[\eta_2/(1-\eta_2)]\ln(1/(2\eta))$
counts single-site steps \cite{levin2017markov}.

Decoupling the positive RK coefficients generally destroys frustration-freeness while preserving stoquasticity when the off-diagonal signs remain nonpositive. At fixed positive base activities and $\beta\to\infty$, the heat-bath gap closes on every finite graph with an edge: the two endpoints of an edge extend to distinct maximal independent sets; each maximal independent set becomes absorbing when removals vanish and no insertion is possible. The limiting transition matrix therefore has at least two eigenvalues equal to one, and continuity of its eigenvalues implies $\gamma\to0$. This limiting statement is distinct from exponentially slow mixing at a fixed activity on particular growing graph families.

One frequently proposed approach to ground state preparation is adiabatic state preparation \cite{albash2018adiabatic, farhi2000quantum}, which slowly transforms the Hamiltonian from some easy-to-prepare $H_0$ to the Hamiltonian of interest $H_1$ along some smooth path. From the adiabatic theorem, if the rate of change of the Hamiltonian is much slower than the instantaneous gap along the evolution path, then at the end of the process, it will have prepared the ground state of $H_1$. Adiabatic state preparation \textit{may} have some quantum advantage when adiabatic evolution can be implemented on NISQ devices with low noise and control overhead. In our case, since the parent Hamiltonian ${H}_q(\beta, \boldsymbol{\lambda})$ is generated by $M$, the adiabatic preparation time of ${H}_q$ {along the RK path involves this same spectral gap. Standard sufficient adiabatic bounds also depend on derivatives of the path and contain inverse powers of the minimum gap; a small gap alone does not establish a matching lower bound on the actual runtime. Ref.~\cite{wild2021quantum} reports classical-like scaling for the paths studied numerically.} In principle, on knowing the phase diagram of the Hamiltonian \cite{wild2021quantum}, one can prepare a path that skirts first-order phase transitions that plague adiabatic state preparation. While knowing the phase diagram of the system is helpful for analyzing non-trivial physical properties of the system, {determining it is itself computationally demanding for generic instances}. Variational quantum eigensolver (VQE) is another popular approach in the literature to prepare ground states, {but its use here is heuristic and does not guarantee efficient optimization of the variational parameters or a certified approximation of the target state.}

Spectral gap amplification for frustration-free Hamiltonians \cite{somma2013spectral, bravyi2010complexity, somma2007quantum} is the idea of transforming a local Hamiltonian into a new Hamiltonian that keeps the same ground space but pushes excited states to high energy, effectively increasing the gap. For many frustration-free systems, one can achieve a quadratic boost {with suitable normalization and ancillary access, replacing a small spectral gap by one of square-root order. The added registers, oracle operations, and path requirements must be included when translating this spectral statement into an algorithmic cost.} Related to spectral gap amplification protocols are classes of quantum algorithms that implement Markov chain dynamics with provable quadratic speedups over their classical counterparts. These algorithms, often based on the quantum walk framework, exploit the fact that {the phase gap of a quantum walk associated with a reversible chain scales as $\sqrt{\gamma_{\mathrm{MC}}}$. Under appropriate overlap and coherent-access assumptions, stationary-state preparation along a sequence of chains can exploit inverse-square-root dependence on these gaps} \cite{somma2008quantum, wocjan2008speedup, ge2016rapid}. By preparing and evolving quantum states corresponding to the stationary distribution, they can accelerate tasks such as sampling, approximate counting, and Gibbs state preparation. In particular, techniques like Szegedy's quantum walk \cite{szegedy2004quantum} construction or quantum fast-forwarding enable the simulation of many steps of a Markov chain in sublinear time, providing rigorous theoretical guarantees while still preserving the underlying stationary distribution.

\subsection{Spectral Filtering with Detectability Lemma}\label{section:filtering}

Sampling over independent sets or related constraint structures maps neatly onto the ground states of frustration-free Hamiltonians that can be engineered in Rydberg systems. This creates a direct experimental setting for studying ideas inspired by the PCP theorem. In the classical PCP framework \cite{dinur2007pcp}, gap amplification is achieved through random walks on expander graphs, which repeatedly check local constraints while rapidly mixing over the underlying structure to enforce global consistency. Analogously, in the quantum setting, the detectability lemma (DL) offers a powerful algorithmic method for amplifying the spectral gap of frustration-free Hamiltonians by iteratively applying layers of local projectors while preserving the ground state. By combining DL-based amplification with Chebyshev polynomial filtering, one can enlarge the {effective} spectral gap of a one-parameter frustration-free Hamiltonian family, thereby accelerating ground-state preparation. This not only deepens the connection between PCP-inspired constructions and quantum many-body physics but also provides a path to implementing such ideas in programmable Rydberg platforms. The detectability lemma states the following theorem.

\begin{lemma} [Detectability lemma (DL) \cite{aharonov2011detectability, anshu2016simple}]  Let the lattice Hamiltonian ${H} = \sum_i {H}_i$ be a frustration-free local Hamiltonian {whose terms $H_i$ are projectors,} with ground space projector {$\Pigs$} and spectral gap $\gamma$. Choose some ordering of the terms ${H}_i$ and let {$\mathrm{DL}(H) = \prod_i (\mathbb{I} - {H}_i)$} where the product is taken with respect to this ordering. Then
\begin{equation}
    {\left\|\mathrm{DL}(H) - \Pigs\right\| \leq \left(1 + \gamma/g^2\right)^{-1/2},}
\end{equation}
where {$g = \max_i |\{{H}_j : [{H}_i, {H}_j]\neq 0\}|$ is the largest number of terms that fail to commute with a given term} and is only dependent on the lattice geometry.
\end{lemma}

 We can map the lemma to the parent Hamiltonian in which each vertex supports a local term $H_i = P_i^{(0)}[V_i^e n_i + V_i^g(1 - n_i) - {\ORK_i} \sigma_i^x]${, the projector of Eq.~(\ref{equation:Hi-projector}). {For finite positive fugacities, two terms $H_i$ and $H_j$ fail to commute if and only if $i$ and $j$ are adjacent, hence $g=\Delta_G$. Allowing zero fugacities gives the sufficient bound $g\le\Delta_G$, where $\Delta_G$ is the maximum degree.}} To compute the number of alternating layer projectors, we partition the projectors $(\mathbb{I} - H_i)$ into {layers of mutually commuting terms}, which is equivalent to a proper coloring of the underlying Rydberg unit disk graph $G$. The smallest number of colors needed to color $G$ is the chromatic number $\chi(G)$ that can be loosely upper bounded by $\chi(G) \leq \Delta_G + 1$. In general, the bound is not tight. In regular lattices, each of the lattices is a covering graph of a finite template through {a subgroup $T$ of its translation group, chosen such that the quotient has no loops}, so $\chi(G)$ has a tighter upper bound of $\chi(G) \leq \chi(G/T)$ of the quotient graph of $G$. For example, square, hexagonal, and kagome lattices have respective quotient graphs $K_2, K_2$ and $K_3$ {(up to edge multiplicities)}, which implies that the respective chromatic numbers are upper bounded by $\chi(K_2) = 2, \chi(K_2) = 2$ and $\chi(K_3) = 3$. It is classically intractable to compute an optimal coloring for a random unit disk graph without structure, so in practice, one could use a greedy coloring algorithm to compute {$\ncol\le\Delta_G+1$} and the layer assignments.

For the filtering algorithms below, we assume finite positive target fugacities and $\Delta_G\ge1$, and restrict all operators and gaps to $\HIS$. A vertex of zero fugacity is fixed in $\ket{0}$ and can be deleted. If the remaining graph is edgeless, the target is the product of the one-qubit states $(\ket{0}+\sqrt{\omega_i}\ket{1})/\sqrt{1+\omega_i}$ and can be prepared directly; formulas with $g^{-1}$ or $(1-\tilde\delta)^{-1}$ are unnecessary in this case. A stated gap bound is an input promise, rather than a claim that the gap can be estimated efficiently.

 Given the layer decomposition of the parent Hamiltonian $H_q = \sum_i H_i$ into layers {$C_1, \dots, C_{\ncol}$}, we construct a series of layer projectors {$\Pi_a := \prod_{i \in C_a}(\mathbb{I} - H_i)$ for every layer $a$}, which in turn generates the detectability lemma operator. Since {$\Pi_a$} is a product of commuting projectors, {$\Pi_a$} is itself a projector onto {the common kernel of the terms in layer $a$}. Then, define the detectability lemma operator of $H_q$ as
\begin{equation} \label{equation:DL-vertex}
    \mathrm{DL}(H_q) := {\Pi_1 \cdots\Pi_{\ncol} = \prod_{a=1}^{\ncol} \prod_{i \in C_a} (\mathbb{I} - H_i).}
\end{equation}
The {operator} $\mathrm{DL}(H_q)$, by construction, is an approximate ground state projector (AGSP) that approximates the projector onto the ground state of $H_q$. AGSPs were introduced to prove various properties of gapped ground states, such as exponential correlation decay \cite{gosset2016correlation} and area laws for many-body Hamiltonians \cite{arad2013area, arad2012improved}, but we have repurposed them for algorithmic ground state preparation.

{Two remarks are essential for what follows. First, $\mathrm{DL}$ is a product of non-commuting projectors and is neither Hermitian nor normal, so the norm of a polynomial $f(\mathrm{DL})$ is \emph{not} controlled by the values of $f$ on the spectrum of $\mathrm{DL}$. All filters below are therefore functions of the Hermitian operator
\begin{equation}\label{equation:A-def}
\begin{aligned}
A&:=\mathrm{DL}^\dagger\mathrm{DL}\\
 &=\Pi_{\ncol}\cdots\Pi_2\Pi_1\Pi_2\cdots\Pi_{\ncol},
 \qquad 0\preccurlyeq A\preccurlyeq\mathbb I .
\end{aligned}
\end{equation}}
that is, of the squared singular values of $\mathrm{DL}$, which is also what quantum singular value transformation provides (Sec.~\ref{section:implementation}). Because $\Pigs\mathrm{DL}=\mathrm{DL}\,\Pigs=\Pigs$, $A$ is block diagonal with respect to $\ket{\psi_0}$ and its orthogonal complement, and on $\HIS$ its spectrum is contained in $\{1\}\cup[0,1-\tilde{\delta}]$. Thus $\tilde{\delta}$ is a lower bound on the spectral gap of $A$ (not of $\mathrm{DL}$), and one application of $A$ costs two DL sweeps. Second, since $\mathbb{I}-H_i$ is the symmetrized single-site heat-bath update, $\mathrm{DL}$ restricted to $\HIS$ is the similarity transform of one \emph{systematic-scan} sweep of Glauber dynamics, and $A$ that of a forward-backward sweep. {The relaxation time of this reversible chain is $1/\mathrm{gap}(A)\le1/\tilde{\delta}$ forward--backward steps, each costing two directed sweeps. This is the spectral baseline used below; mixing from a specified initial state can require an additional logarithmic factor.}

\subsubsection{Optimal Chebyshev Filtering}\label{section:chebyshev}

Applying the DL operator multiple times suppresses the excited state only at a rate linear in $\tilde{\delta}$: $\|\mathrm{DL}^m(H_q) - \Pigs\| \leq (1 - \tilde{\delta})^{m/2} \leq e^{-\tilde{\delta} m/2}$, where we have defined $\tilde{\delta} = \gamma/(\Delta_G^2 + \gamma)$. Therefore, to suppress the higher energy states to a leakage below $\epsilon_f$ with this guarantee, one needs to apply the operator $m = \mathcal{O}(\tilde{\delta}^{-1}\log(1/\epsilon_f))$ times. In fact, no polynomial $p$ of $A$ with nonnegative coefficients in the monomial basis and $p(1)=1$, including probabilistic mixtures of repeated DL applications, can achieve suppression with degree $o(1/\tilde{\delta})$ when the spectrum of $A$ reaches $1-\tilde{\delta}$, because then $p(1-\tilde{\delta})\ge(1-\tilde{\delta})^m$, and the Chebyshev construction below is optimal among all degree-$m$ polynomial filters that use only the promise $\operatorname{spec}(A|_\perp)\subseteq[0,1-\tilde{\delta}]$.

To reduce the number of rounds, our goal is to construct a filter $\mathcal{P}_m(A)$ such that $\mathcal{P}_m(x)$ is minimax for $x \in [0, 1-\tilde{\delta}]$ subject to $\mathcal{P}_m(1)=1$. Since $A$ is Hermitian, $\mathcal{P}_m(A)$ is defined by the spectral theorem and satisfies $\|\mathcal{P}_m(A)|_\perp\| \leq \max_{x \in [0,1-\tilde{\delta}]} |\mathcal{P}_m(x)|$. Pick $\mathcal{P}_m$ to be a rescaled and shifted Chebyshev polynomial defined as
\begin{equation}\label{equation:Pm}
    \mathcal{P}_m(x)  = \frac{T_m\left(\frac{2x}{1 - \tilde{\delta}} -1\right)}{T_m\left(\frac{2}{1-\tilde{\delta}} - 1\right)}, \quad \text{where } \tilde{\delta} = \frac{\gamma}{\Delta_G^2 + \gamma}
\end{equation}
and $T_m(x) = \cos(m \arccos x)$ is the $m$-th degree Chebyshev polynomial of the first kind. At the endpoint of the interval $x = 1$, $\mathcal{P}_m(1) = 1$ and
\begin{equation} \label{equation:chebyshev-polynomial}
    \sup_{0\le x\leq 1-\tilde{\delta}}|\mathcal{P}_m(x)| \leq \frac{1}{T_m\left(\frac{2}{1-\tilde{\delta}} - 1\right)} \leq 2e^{-2m\sqrt{\tilde{\delta}}}.
\end{equation}
The equation above follows from the well-known properties of the Chebyshev polynomial \cite{arad2012improved}
\begin{equation}
    \begin{aligned}
        &|T_m(x)| \leq 1 & \quad |x| \leq 1 \\
        &T_m(x) \,\geq\, \frac{1}{2} e^{2m \sqrt{(x-1)/(x+1)}} &\quad  x > 1,\\
    \end{aligned}
\end{equation}
evaluated at $x=(1+\tilde{\delta})/(1-\tilde{\delta})$, for which $(x-1)/(x+1)=\tilde{\delta}$.
The filter is optimal: if a polynomial $q$ of degree at most $m$ with $q(1)=1$ had a smaller maximum modulus on $[0,1-\tilde{\delta}]$, then $\mathcal{P}_m-q$ would alternate in sign between the $m+1$ extremal points of $\mathcal{P}_m$ in that interval and vanish at $x=1$, giving a nonzero polynomial of degree at most $m$ with $m+1$ roots.
The constructed polynomial $\mathcal{P}_m(x)$ can be thought of as a filter with a passband at the single eigenvalue $x=1$ and an exponential suppression in the stopband on the entire excitation interval $0\le x \leq 1-\tilde{\delta}$. Using the detectability lemma, we get
\begin{equation}
    \|\mathcal{P}_m(A) \ket{\psi_{\perp}}\| \leq 2e^{-2m \sqrt{\tilde{\delta}}}.
\end{equation}
We call
\begin{equation}
    \epsilon_f:=\max_{0\le x\le1-\tilde{\delta}}|f(x)|
\end{equation}
the \emph{leakage} of a filter $f$. Thus, to suppress the excited states to below $\epsilon_f$, it suffices to pick $m = \mathcal{O}(\tilde{\delta}^{-1/2} \log 1/\epsilon_f)\,=\mathcal{O}(\Delta_G\gamma^{-1/2}\log1/\epsilon_f)$, i.e., $2m$ DL sweeps instead of $\mathcal{O}(\tilde{\delta}^{-1}\log1/\epsilon_f)$. However, some care is required since the ground state amplitude of the input state might be exponentially small. Let the input state $\ket{\Psi_{\mathrm{in}}}$ have overlap $o_{\mathrm{in}}:=|\braket{\psi_0|\Psi_{\mathrm{in}}}|^2$ with the ground state; for $\ket{\Psi_{\mathrm{in}}}=\ket{0^n}$ one has $o_{\mathrm{in}}=1/\Xi_G$. After renormalizing, the ground space overlap increases, and the infidelity satisfies
\begin{equation}
    1 - F \leq 4 e^{-4m \sqrt{\tilde{\delta}}}/o_{\mathrm{in}}=\,{4 e^{-4m \sqrt{\tilde{\delta}}}}{\Xi_G}
\end{equation}
Choosing
\begin{equation}
    m \geq \frac{1}{2\sqrt{\tilde{\delta}}} \left(\ln 2{\sqrt{\Xi_G}} + \frac{1}{2} \ln \left(\frac{1}{\kappa}\right)\right)
\end{equation}
is sufficient to achieve $1- F \leq \kappa$. Note that the dependence of the degree on the ground state weight is only logarithmic, with $\ln \Xi_G=\Theta(n \ln(1 + \omega))$ for bounded-degree graphs and uniform effective fugacity $\omega$. The success probability of the filter is a separate matter, addressed in Sec.~\ref{section:annealing}.

{The optimal filter has a second property that will be used repeatedly. In the basis of the shifted Chebyshev polynomials $T_k(2x-1)$ its coefficients are nonnegative and sum to one,
\begin{equation}\label{equation:walk-basis}
\mathcal{P}_m(x)=\sum_{k=0}^{m}w_k\,T_k(2x-1),\quad w_k\ge0,\quad\sum_{k=0}^mw_k=1 ,
\end{equation}
as shown in Appendix~\ref{appendix:walk-basis}. The operators $T_k(2A-\mathbb{I})$ are the blocks of the $k$-th power of a unitary walk (Sec.~\ref{section:rkf} and Appendix~\ref{appendix:halmos}). Equation~(\ref{equation:walk-basis}) therefore states that the optimal filter is a {convex combination of powers of a unitary walk}, whereas convex combinations of powers of the stochastic sweep cannot do better than $1/\tilde{\delta}$. This is the algebraic origin of the quadratic speedup, and it is what makes the randomized implementation of Sec.~\ref{section:rkf} possible.}

\subsubsection{\texorpdfstring{{Annealed Schedule and Success Probability}}{Annealed schedule, success probability, and cost}} \label{section:annealing}
{The estimate above controls only the \emph{degree} of the filter. The filter is not unitary since when realized through a block encoding (Sec.~\ref{section:implementation}) it is applied only if a flag measurement succeeds, which happens with probability $\|\mathcal{P}_m(A)\ket{\Psi_{\mathrm{in}}}\|^2\simeq o_{\mathrm{in}}$. {For $\ket{\Psi_{\mathrm{in}}}=\ket{0^n}$ the initial overlap is $1/\Xi_G$, exponentially small for bounded-degree graph families at fixed positive uniform fugacity,} so that filtering $\ket{0^n}$ in a single shot requires exponentially many repetitions (or exponentially many rounds of amplitude amplification) irrespective of the gap. We therefore climb a ladder of effective fugacities. Let $\boldsymbol{\omega}$ be the target, $\omega_{\max}=\max_v\omega_v$, fix constants $c_\beta,c_0>0$, and set
\begin{equation}\label{equation:ladder}
\begin{aligned}
\boldsymbol{\omega}^{(j)}&=e^{-(\ell-j)c_\beta/n}\,\boldsymbol{\omega},\qquad j=1,\dots,\ell,\\
\ell&=1+\Big\lceil \frac{n}{c_\beta}\ln\frac{n\,\omega_{\max}}{c_0}\Big\rceil
\end{aligned}
\end{equation}
($\ell=1$ if $n\omega_{\max}\le c_0$), together with $\boldsymbol{\omega}^{(0)}=\boldsymbol{0}$, whose Gibbs state is $\ket{\Psi_0}=\ket{0^n}$. Each step $j\to j+1$ with $j\ge1$ is a global cooling move $\beta\to\beta+c_\beta/n$, and $\sum_v\omega_v^{(1)}\le c_0$. Denote by $\ket{\Psi_j}$ the coherent Gibbs state at $\boldsymbol{\omega}^{(j)}$ and by $o_j:=|\braket{\Psi_{j-1}|\Psi_j}|^2$ the consecutive overlaps. The key property of the ladder, derived in Appendix~\ref{appendix:overlaps} from the convexity of the log-partition function, is that the product of \emph{all} consecutive overlaps is bounded below by a constant, independently of the length of the ladder,
\begin{equation}\label{equation:overlap-product}
\prod_{j=1}^{\ell}o_j\ \ge\ e^{-c_0-c_\beta/2},
\end{equation}

{The individual guarantees are $o_1\ge e^{-c_0}$ and $o_j\ge e^{-c_\beta/2}$ for $j\ge2$.}

Equation~(\ref{equation:overlap-product}) makes sequential heralded filtering efficient. Starting from $\ket{0^n}$, apply at stage $j$ the filter $\mathcal{P}_m(A_j)$ belonging to the parent Hamiltonian at $\boldsymbol{\omega}^{(j)}$, and continue if its flag reports success. As shown in Appendix~\ref{appendix:overlaps}, all $\ell$ stages succeed with probability
\begin{equation}\label{equation:psucc}
{\begin{aligned}
p_{\mathrm{succ}}&\ge
 \left[\prod_{j=1}^{\ell}o_j^{1/2}-\ell\epsilon_f\right]_{+}^{\,2},\\
[x]_{+}&:=\max\{x,0\}.
\end{aligned}}
\end{equation}
and the fidelity $F$ of the output with $\ket{\Psi_\ell}$ then satisfies $1-F\le\epsilon_f^2/p_{\mathrm{succ}}$, where $\epsilon_f\le2e^{-2m\sqrt{\tilde{\delta}_{\min}}}$ is the leakage of $f=\mathcal{P}_m$. Only the leakage of the last filter enters the infidelity, because errors made at earlier stages are filtered again.
The following statement makes the access assumptions and expected cost explicit.
\begin{theorem}[Fine-ladder preparation]\label{theorem:fine-annealing}
Let $G$ have $\Delta_G\ge1$, let all target fugacities be finite and positive, and fix constants $c_0,c_\beta>0$ and $0<\kappa<1$. At each rung of Eq.~(\ref{equation:ladder}), assume coherent access to a $1$-normalized block encoding of the DL sweep, its inverse, and the controls required to implement the filter. Suppose a lower bound $0<\tilde\delta_{\min}<1$ on the excited spectral separation of every $A_j$ is known. Choose
\begin{equation}\label{equation:fine-leakage-choice}
\begin{aligned}
\epsilon_*&:= e^{-c_0/2-c_\beta/4}
 \min\left\{\frac{1}{2\ell},\frac{\sqrt\kappa}{2}\right\},\\
m&:=\left\lceil\frac{\ln(2/\epsilon_*)}
 {2\sqrt{\tilde\delta_{\min}}}\right\rceil .
\end{aligned}
\end{equation}
The resulting leakage satisfies $\epsilon_f\le\epsilon_*$. One attempt succeeds with probability at least
$p_\star:=\tfrac14e^{-c_0-c_\beta/2}$ and, on success, has infidelity at most $\kappa$. Repeating independent attempts until success therefore has expected cost
\begin{equation}\label{equation:cost}
\begin{aligned}
\mathbb E[N_{\mathrm{DL}}]
 &=\mathcal O\!\left(
 \frac{\ell}{\sqrt{\tilde\delta_{\min}}}
 \log\frac{2\ell}{\kappa}\right)\\
 &=\widetilde{\mathcal O}\!\left(
 \frac{(1+nt_\star)\Delta_G}{\sqrt{\gamma_{\min}}}\right)
\end{aligned}
\end{equation}
DL sweeps when the DL bound
$\tilde\delta_{\min}=\gamma_{\min}/(\Delta_G^2+\gamma_{\min})$ is used.
\end{theorem}
The proof is given in Appendix~\ref{appendix:overlaps}. Each attempt uses at most $2m\ell$ sweeps; early failure can only reduce this cost. A fixed budget of $\mathcal O(\log(2/\delta))$ attempts bounds the probability of no successful output by $\delta$. The exact gap factor before simplification is
$\tilde\delta_{\min}^{-1/2}=\sqrt{1+\Delta_G^2/\gamma_{\min}}$.
These are coherent query counts: the gate cost, flag-register operations, and ancilla preparation required for a sweep must also be included in an implementation estimate.

No amplitude amplification is required for this fine ladder. Conditional on a supplied coarser ladder with consecutive overlaps bounded below and on the same coherent access and gap promises, the phase rotations constructed in Appendix~\ref{appendix:coarse} permit a traversal using
$\widetilde{\mathcal O}(\sqrt{1+nt_\star}\,\Delta_G/\sqrt{\gamma_{\min}})$ sweeps. The coarse-ladder existence proof alone does not include the cost of discovering that ladder or certifying its gaps.

{Classically, Eq.~(\ref{equation:gap-relation}) gives the relaxation scale $1/\gamma$ in units of $n$ single-site updates. A worst-start spectral mixing bound retains the factor $\log(1/\pi_{\min})$; for the empty initial configuration, $\pi(\varnothing)=1/\Xi_G$ instead gives a bound of order $\gamma^{-1}[\log\Xi_G+\log(1/\varepsilon)]$ sweeps \cite{levin2017markov}. Thus the quantum construction improves the inverse-gap exponent under comparable access costs, while paying for the annealing path. This comparison concerns spectral bounds, not a proved speedup over the best classical sampler. The smallest gap along the quantum path can differ from the gap of the target classical chain. If those gaps are comparable, the degree is bounded, and classical mixing occurs on the relaxation scale up to logarithms, comparing costs suggests a crossover near $\gamma\sim\ell^{-2}$, or $\gamma\sim\tilde\ell^{-2}$ for a supplied coarse ladder. These are conditional comparisons of bounds. In regimes where classical mixing takes only logarithmically many sweeps, the fine ladder's linear dependence on $n$ gives no advantage.}}

\subsubsection{Jackson Kernel Filtering}\label{section:jackson}

Previously, we introduced the idea of spectral filtering by expressing an eigenvalue filter as a high-degree series of Chebyshev polynomials. In other words, we want to engineer a degree $m$ polynomial from the family of polynomials ${f_m(x) = {\sum_{k=0}^m \mu_kT_k(x)}}$ to suppress excited eigenstates. As shown above, $\mathcal{P}_m$ is optimal on the stopband $[0,1-\tilde{\delta}]$, and in the walk basis $T_k(2x-1)$ its weights are nonnegative and sum to one. Nonnegativity and normalization permit a random walk-length channel with this filter as its ground--excited decoherence function (Sec.~\ref{section:rkf}), or a coherent linear combination of walk powers without subnormalization (Sec.~\ref{section:implementation}). These are distinct operations. The weights $w_k$ of $\mathcal{P}_m$, however, depend on $\tilde{\delta}$, i.e., on a gap estimate, and have no simple closed form. In addition, we want to smooth out any Gibbs oscillation so that the ground state is fixed at $x=1$ while the excitation band $x < 1 - \tilde{\delta}$ has uniform and predictable suppression. To address these issues, we introduce approximation kernel filtering, which uses nonnegative Chebyshev weights that sum to unity, are given in closed form, and do not depend on the gap (only the degree does), with implementations that are simple and numerically stable. As shown in Appendix~\ref{appendix:jackson}, the signed kernel weights are the distribution of a sum of differences of independent uniformly distributed integers.

Kernel approximation methods are widely used to simplify complex calculations, particularly in problems involving integrals, differential equations, or particle interactions, and have found various applications in calculating physical properties in condensed matter physics and dynamical systems \cite{weisse2006kernel}. In this paper, we focus mainly on Jackson-type kernels. It is important to note that the authors in \cite{weisse2006kernel} refer to their minimum resolution kernel as the Jackson kernel, but it is not the same object as the Jackson-type kernel with $r=2$ \cite{jackson1912approximation}. By convention, the cases $r=1$ and $r=2$ are known as the Fej\'er and Jackson kernels, respectively. Jackson-type kernels are nonnegative, even trigonometric polynomials; for $r=2$,
\begin{equation}
\begin{aligned}
    & \mathcal{J}_{2,J}(\theta) = \frac{3}{J (2J^2 + 1)} \left(\frac{\sin(J\theta/2)}{\sin(\theta/2)}\right)^4, \quad m=2J-2
\end{aligned}
\end{equation}
where the integer $J\ge1$ is the kernel parameter. Normalizing the kernel to unit peak at the removable singularity $\theta=0$, using $\sin z/z\to1$ as $z\to0$, gives
\begin{equation}
   \mathcal{K}_{2,J}(\theta) = \frac{\mathcal{J}_{2,J}(\theta)}{\mathcal{J}_{2,J}(0)} =\frac{1}{J^4} \left(\frac{\sin(J\theta/2)}{\sin(\theta/2)}\right)^4
\end{equation}
Expanding the peak-normalized Jackson kernel in the Chebyshev basis, and parameterizing with $x = \cos\theta$, we have
\begin{equation}
    \mathcal{K}_{2,J}(x) = \sum_{k=0}^{2J-2} \mu_k T_k(x)
\end{equation}
with coefficients
\begin{widetext}
\begin{equation} \label{equation:fejer-2-coef}
    \mu_k = \frac{2-\delta_{k,0}}{6J^4}\begin{dcases}
        3k^3 - 6Jk^2 - 3k + 4J^3 + 2J,
            & 0 \leq k \leq J-1, \\[2pt]
        -k^3 + 6Jk^2 - 12J^2k + k + 8J^3 - 2J,
            & J \leq k \leq 2J-2, \\[2pt]
        0, & k > 2J-2.
    \end{dcases}
\end{equation}
\end{widetext}%
An exact derivation of the coefficients and other properties of the Jackson kernels can be found in Appendix~\ref{appendix:jackson}.

We now prove a contraction bound for the Jackson kernel. For the stopband $x = \cos\theta \leq  1- \tilde{\delta}$, we have $1 - \cos\theta \geq \tilde{\delta}$ which in turn implies that $2\sin^2 (\theta/2) \geq \tilde{\delta}$ and $\sin^4(\theta/2) \geq \tilde{\delta}^2/4$. Since $|\sin(J\theta/2)| \leq 1$, we have
\begin{equation}
\begin{aligned}
|\mathcal K_{2,J}(\cos\theta)|
 &\le\frac{1}{J^4\sin^4(\theta/2)},\\
\sup_{-1\le x\le1-\tilde\delta}|\mathcal K_{2,J}(x)|
 &\le\frac{4}{J^4\tilde\delta^2}
 =\frac{64}{(m+2)^4\tilde\delta^2}.
\end{aligned}
\end{equation}
Applying the polynomial with the detectability lemma, we achieve
\begin{equation}
    \|\mathcal{K}_{2,J}(A) \ket{\psi_{\perp}}\| \leq \frac{64}{(m + 2)^4 \tilde{\delta}^2}.
\end{equation}
In the walk implementation the kernel is evaluated at $2x-1\le1-2\tilde{\delta}$ instead of $x$ (Appendix~\ref{appendix:halmos}), and the same bound holds with $\tilde{\delta}$ replaced by $2\tilde{\delta}$. It thus suffices to pick $m+2 \ge c_J/\sqrt{\tilde{\delta}}$ for some constant $c_J > 2\sqrt{2}$ such that the stopband contraction per round is a constant. Choosing an admissible even degree with $m+2\ge2\sqrt2\,\epsilon_f^{-1/4}\tilde\delta^{-1/2}$ suppresses all excited components below $\epsilon_f$. The other option is to apply the filter iteratively, given a constant single-round suppression, which requires total effective degree $m=\mathcal O(\tilde\delta^{-1/2}\log(1/\epsilon_f))$.

We note that the Jackson kernel gives a similar bound compared to the Chebyshev filter, but at the cost of a larger constant and multiple iterations, which is the price for closed-form weights that do not depend on the gap. In principle, one can also use the Jackson-type kernel with $r=4$, defined as the fourth power of the Fej\'er kernel (equivalently, two successive Jackson-2 filters).
\begin{equation}
    \mathcal{K}_{4,J}(\theta) = \frac{1}{J^8} \left(\frac{\sin(J\theta/2)}{\sin(\theta/2)}\right)^8, \quad m=4J-4
\end{equation}
The result of the expansion can be written as a piecewise degree $7$ polynomial (see Appendix~\ref{appendix:jackson}). Constructing a stopband and applying the detectability lemma, we have
\begin{equation}
    \|\mathcal{K}_{4,J} (A) \ket{\psi_{\perp}}\| \leq \frac{2^{20}}{(m+4)^8 \tilde{\delta}^4}
\end{equation}
which has a large constant, but offers a theoretically asymptotically better suppression.

\subsubsection{\texorpdfstring{Randomized Kernel Filtering}{Randomized Kernel Filtering}} \label{section:rkf}
Nonnegative, normalized Chebyshev weights have a direct operational meaning: such a filter can be implemented by {randomizing the number of steps of a unitary walk}, without a selection register, without QSP phase angles, and without postselection. Let $\UDL$ be a block encoding of $\mathrm{DL}$ with flag projector $\Panc=\ket{0}\bra{0}_{\mathrm{anc}}\otimes\mathbb{I}$ (Sec.~\ref{section:implementation}), and define the walk
\begin{equation}\label{equation:walk}
W:=\UDL^\dagger\,(2\Panc-\mathbb{I})\,\UDL\,(2\Panc-\mathbb{I}),
\end{equation}
a product of two reflections whose $k$-th power contains $T_{|k|}(2A-\mathbb{I})$ as its flagged block (Appendices~\ref{appendix:halmos} and \ref{appendix:rkf}). Let $f(x)=\sum_{k=0}^{m}\mu_kT_k(2x-1)$ with $\mu_k\ge0$ and $\sum_k\mu_k=1$, draw a signed step number $k\in\{-m,\dots,m\}$ with probability $\hat{\mu}_k:=\mu_{|k|}/(2-\delta_{k,0})$, and apply $W^k$. The resulting random-unitary channel
\begin{equation}\label{equation:rkf-channel}
\mathcal{E}_f(\rho)=\sum_{k=-m}^{m}\hat{\mu}_k\,W^{k}\big(\ket{0}\bra{0}\otimes\rho\big)W^{-k}
\end{equation}
leaves the populations in the eigenbasis of $W$ untouched and multiplies the coherence between $\ket{0}\ket{\psi_0}$ and an excited eigenvector of $A$ with eigenvalue $x$ by $f(x)$ where {the filter function is the decoherence function of the channel}. Consequently (Appendix~\ref{appendix:rkf}), the output is almost block diagonal between $\ket{0,\psi_0}$ and its orthogonal complement, with a ground--excited cross term of trace norm at most $\epsilon_f$. This does not assert closeness to the full two-outcome L\"uders pinching of the input: the channel can also change the excited block. This is the phase-randomization implementation of the quantum Zeno effect \cite{somma2008quantum}, with the kernel weights playing the role of the distribution of evolution times. Both the Jackson weights of Eq.~(\ref{equation:fejer-2-coef}) and, by Eq.~(\ref{equation:walk-basis}), the weights $w_k$ of the optimal filter are admissible. Since $W\ket{0}\ket{\psi_0}=\ket{0}\ket{\psi_0}$, the joint population of $\ket{0,\psi_0}$ is conserved exactly before the flags are discarded. For the local-reflection block encoding of Sec.~\ref{section:implementation}, $W$ also preserves the atom ground-state population after flag resets. For an arbitrary block encoding, tracing out the flags can increase that population; the traversal proof only uses its nondecrease.

\textbf{Randomized traversal.} Along the ladder of Eq.~(\ref{equation:ladder}), apply for $j=1,\dots,\ell$ the channel $\mathcal{E}_{f_j}$ built from the parent Hamiltonian at $\boldsymbol{\omega}^{(j)}$, resetting the block-encoding ancillas after each stage. The state $\rho_\ell$ of the atoms after the last stage then satisfies (Appendix~\ref{appendix:rkf})
\begin{equation}\label{equation:rkf-fidelity}
\begin{aligned}
\braket{\Psi_\ell|\rho_\ell|\Psi_\ell}&\ge\prod_{j=1}^{\ell}o_j-\ell\,\epsilon_f\\
&\ge e^{-c_0-c_\beta/2}-\ell\,\epsilon_f,
\end{aligned}
\end{equation}
and the distribution of the final readout is within total-variation distance $1-\prod_jo_j+\ell\epsilon_f$ of the Gibbs distribution. An infidelity $\kappa$ is reached with $c_\beta=c_0=\kappa/2$ and $\ell\epsilon_f\le\kappa/4$, i.e., with $\ell=\mathcal{O}((n/\kappa)\log(n\omega_{\max}/\kappa))$ stages and weights of degree $m=\mathcal{O}(\tilde{\delta}_{\min}^{-1/2}\log(\ell/\kappa))$, for a total of at most $2m\ell=\widetilde{\mathcal{O}}(n\Delta_G/(\kappa\sqrt{\gamma_{\min}}))$ DL sweeps and no measurement other than the final readout. Measuring the block-encoding ancillas after each stage and aborting unless they are found in $\ket{0}$ heralds part of the failures without weakening these bounds, but only part: states annihilated by the sweep always pass. Compared with the heralded coherent filter of Sec.~\ref{section:annealing}, the unheralded traversal trades the logarithmic dependence on $\kappa$ for a linear one, because the guaranteed fidelity is controlled by the product of the overlaps; in exchange it requires no measurement and no coherent control beyond the walk itself, and the mean number of walk steps is several times smaller than the degree (Appendix~\ref{appendix:jackson}). We stress that $\mathcal{E}_f$ is not a filter: it destroys the coherence with $\ket{\psi_0}$ but leaves the excited populations essentially unchanged, and it becomes a state-preparation primitive only along a path of slowly varying ground states (Appendix~\ref{appendix:rkf}).

\textbf{Heralded randomized filter.} Randomization does filter once the flags are read. For odd $d$ let
\begin{equation}\label{equation:odd-sequence}
S_d:=\UDL\big[(2\Panc-\mathbb{I})\,\UDL^\dagger\,(2\Panc-\mathbb{I})\,\UDL\big]^{(d-1)/2},
\end{equation}
a sequence of $d$ sweeps whose flagged block is $\pm T_d^{(\mathrm{SV})}(\mathrm{DL})$, the Chebyshev polynomial applied to the singular values of $\mathrm{DL}$. In one round, draw $d$ uniformly from $\{1,3,\dots,2m_{\mathrm{h}}-1\}$, apply $S_d$, measure the flags, and abort unless they are all zero. The component along $\ket{\psi_0}$ passes with certainty and unchanged. For $m_{\mathrm{h}}:=\max\{2,\lceil[4\tilde{\delta}(1-\tilde{\delta})]^{-1/2}\rceil\}$ the weight of everything orthogonal to it is reduced by a factor of at most $3/4$ per round on average, and components annihilated by the sweep are removed in the first round (Appendix~\ref{appendix:rkf}). After $r_{\mathrm{h}}$ rounds, a state with $F=\braket{\psi_0|\rho|\psi_0}$ is accepted with a probability between $F$ and $F+(3/4)^{r_{\mathrm{h}}}(1-F)$, and the accepted state $\rho^{\mathrm{acc}}$, unnormalized and averaged over the random lengths, satisfies
\begin{equation}\label{equation:heralded-rounds}
1-\frac{\braket{\psi_0|\rho^{\mathrm{acc}}|\psi_0}}{\operatorname{Tr}\rho^{\mathrm{acc}}}\ \le\ \Big(\frac34\Big)^{r_{\mathrm{h}}}\,\frac{1-F}{F}.
\end{equation}
The relative weight of the Gibbs state is thus amplified by postselection, exactly as with the coherent filter, whereas the acceptance probability is not: it tends to the initial overlap. With $r_{\mathrm{h}}=\mathcal{O}(\log(\ell/\kappa))$ rounds per rung of the ladder of Eq.~(\ref{equation:ladder}), the heralded randomized filter has the success probability and the cost of Eqs.~(\ref{equation:psucc}) and (\ref{equation:cost}) up to constants, with $(3/4)^{r_{\mathrm{h}}/2}$ in the place of $\epsilon_f$. It needs neither QSP phases nor a selection register, and its coherent segments are at most $2m_{\mathrm{h}}-1\approx\tilde{\delta}^{-1/2}$ sweeps long. The even sequences $W^k$ of Eq.~(\ref{equation:rkf-channel}) are not suitable for this purpose, because their flagged blocks $T_{|k|}(2A-\mathbb{I})$ act as $\pm1$ on the kernel of $\mathrm{DL}$.

For bounded diagonal observables, an interferometric variant with one additional qubit gives unbiased estimates of unnormalized filtered expectations and an additive-confidence estimate of their normalized ratio (Appendix~\ref{appendix:rlcu}). The filtering contribution to the error is exponentially small in the degree; the empirical ratio has a separate finite-sample error and is not unbiased. This additive guarantee does not establish bounded relative variance for the exponential observables used in partition-function estimation. Unit $\ell_1$ norm of the weights avoids a normalization penalty.

\subsection{\texorpdfstring{Coherent Implementation of Spectral Filtering}{Coherent Implementation of Spectral Filtering}}\label{section:implementation}
Under the coherent-access model of Sec.~\ref{section:model}, the normalized local projectors yield block encodings of the DL sweep. We describe their use in quantum signal processing (QSP), quantum singular value transformation (QSVT), and walk-based filtering \cite{low2019hamiltonian, gilyen2019quantum, martyn2021grand, lin2020near, lin2020optimal}. For a frustration-free local Hamiltonian with constraints $H_i$, choose a coloring $C_1,\dots, C_{\ncol}$ and define the detectability lemma sweep $\mathrm{DL} = \Pi_1 \cdots \Pi_{\ncol}$ as in Eq.~(\ref{equation:DL-vertex}). Each local projector is a combination of two unitaries, $\mathbb{I}-H_i=(\mathbb{I}+R_i)/2$ with the local reflection $R_i=\mathbb{I}-2H_i$, so that one ancilla per term yields a $1$-normalized block encoding of $\mathbb{I}-H_i$, and the product over all terms, with separate ancillas, is a block encoding $\UDL$ of $\mathrm{DL}$. (Alternatively, the layer reflection $2\Pi_a - \mathbb{I}$ can be implemented by coherently computing the $|C_a|$ local constraint flags; it is not the product of the local reflections.) Interleaving calls to $\UDL$ and $\UDL^\dagger$ with phase rotations controlled on the block-encoding ancillas then implements any bounded polynomial $f_m$ of definite parity of the singular values of $\mathrm{DL}$; an even polynomial of degree $2m$ in the singular values is a polynomial of degree $m$ in $A=\mathrm{DL}^\dagger\mathrm{DL}$, which is how the filters of Sec.~\ref{section:filtering} are realized. The filter is heralded by finding all ancillas in $\ket{0}$, with the probability discussed in Sec.~\ref{section:annealing}. We do not attempt a gate-level resource estimate; the ancilla overhead of one qubit per site and the multiply controlled phase on the flag register are the main costs beyond the DL sweeps themselves.

A general filter can be implemented coherently using either LCU or QSVT machinery, subject to the respective encoding conditions. We highlight two simplifications. For bipartite graphs (e.g., square lattices), $\ncol=2$ and the two layer reflections give a unitary walk $W = (2\Pi_1-\mathbb{I})(2\Pi_2-\mathbb{I})$ that acts directly on the atoms and whose powers contain the Chebyshev polynomials $T_k(2\Pi_2\Pi_1\Pi_2-\mathbb{I})=T_k(2A-\mathbb{I})$ as blocks with respect to $\Pi_2$, which takes the place of the flag projector (see Appendix~\ref{appendix:halmos}); the input must then lie in the range of $\Pi_2$ (Appendix~\ref{appendix:rkf}). For general $\ncol$, i.e., on arbitrary graphs, the same role is played by the walk of Eq.~(\ref{equation:walk}) with its block-encoding ancillas. On the other hand, if the filter coefficients in this basis are nonnegative and sum to unity, the filter can be realized either as a linear combination of the walk powers $W^k$ with a selection register prepared in $\sum_k\sqrt{\mu_k}\ket{k}$, without subnormalization and without QSP phases, or by the randomized schemes of Sec.~\ref{section:rkf}, which reduce the task to implementing individual powers $W^k$. In the QSP model, we may choose the simple schedule $\boldsymbol{\Phi} = (0, 0, ..., 0)$ such that $\mathbf{QSP}(\boldsymbol{0}, x) = T_m(x) \mathbb{I}+i \sqrt{1-x^2 }U_{m-1}(x) \sigma_x$ where $U_m(x)$ is the Chebyshev polynomial of the second kind. The $(0, 0)$ entry of $\mathbf{QSP}$ is precisely $T_m(x)$. In full QSVT, the same block lifts to singular values of any block-encoded operator $B$ with $\|B\| \leq 1$, so the fixed schedule implements the singular value transformation $T_m^{(\mathrm{SV})}(B)$; for $B=\mathrm{DL}$ and $m=2k$ this is $T_k(2A-\mathbb{I})$, i.e., Eq.~(\ref{equation:walk-block}).

\section{Verification of hardcore model Gibbs sampler}
\label{section:verification}
In the previous section, we discussed using spectral filtering to accelerate quantum Gibbs state preparation. In order to demonstrate the advantage, the prepared quantum state must be sufficiently close to the purported state to perform any useful sampling. Therefore, it is imperative that the prepared quantum state can be verified. This motivates the need for an efficient verification or testing procedure. Throughout the paper, we measure closeness of classical output distributions using the $\ell_1$ distance
\begin{equation}
    \| p - q\|_1 := \sum_{x \in \conf} |p(x) - q(x)|
\end{equation}
between the unknown (device) distribution $p$ and the target (reference) distribution $q$ on a support $\conf$. The corresponding total variation distance $\|p - q\|_{\mathrm{TV}} = \frac{1}{2}\|p-q\|_1$.

Distribution identity testing asks how many independent samples from an unknown distribution $p$ are needed to distinguish $p=q$ from $\|p-q\|_{\mathrm{TV}}>\eta$. For a known reference $q$ on a domain of size $|\conf|$, the worst-case sample complexity at constant success probability is $\Theta(|\conf|^{1/2}/\eta^2)$ \cite{valiant2017automatic, acharya2015optimal}. If both distributions are accessible only through samples (closeness testing), the optimal rate is
$\Theta(\max\{|\conf|^{2/3}\eta^{-4/3},|\conf|^{1/2}\eta^{-2}\})$.
These generic rates can be exponential in $n$ when $|\conf|$ is exponential. Below, $\eta$ denotes TV separation, $\varepsilon_{\mathrm S}$ denotes symmetric-KL separation, $\kappa$ denotes quantum infidelity, and $\delta$ is the failure probability.

Quantum property testing aims to reduce the complexity of such tasks using quantum access models \cite{montanaro2013survey}. A closely related notion is quantum state verification (QSV): given copies $\sigma_1, \sigma_2, ...,\sigma_N$ produced from a quantum device with underlying state $\sigma$ and a target state $\rho$, QSV seeks to distinguish $\rho = \sigma$ and the alternative $F(\sigma, \rho) \leq 1 - \kappa$ with high probability. Fidelity is related to trace distance by the  Fuchs--van de Graaf inequalities
\begin{equation}
    1 - \sqrt{F(\sigma, \rho)} \leq D(\sigma, \rho) \leq \sqrt{1 - F(\sigma, \rho)},
\end{equation}

Here $F(\sigma,\rho)=(\operatorname{Tr}\sqrt{\sqrt\rho\,\sigma\sqrt\rho})^2$ is the squared Uhlmann fidelity and $D(\sigma,\rho)=\tfrac12\|\sigma-\rho\|_1$. For any measurement producing distributions $p,q$, data processing gives $\|p-q\|_{\mathrm{TV}}\le D(\sigma,\rho)$. Hence $F(\sigma,\rho)\ge1-\eta^2$ certifies $\|p-q\|_{\mathrm{TV}}\le\eta$. This is a sufficient quantum certificate of sampling accuracy, with completeness for the target quantum state; it is a stronger task than distribution identity testing. For example, at unit fugacity on one vertex, $\ket{+}$ and $\ket{-}$ have the same computational-basis distribution although their fidelity is zero.

The distribution testing problem in the context of the hardcore model is the following.
Given a known graph $G=(V,E)$, and distributions at fixed inverse temperature $\beta$ (absorbed into the fugacities), with finite positive effective fugacities,
\begin{equation}
    \operatorname{Pr}_{p}[I] = \frac{\prod_{i\in I}\boldsymbol{\lambda}_{p,i}}{\mathcal{Z}(\boldsymbol{\lambda}_p)}, \quad \operatorname{Pr}_{q}[I] = \frac{\prod_{i\in I}\boldsymbol{\lambda}_{q,i}}{\mathcal{Z}(\boldsymbol{\lambda}_q)}
\end{equation}
where $q$ is the baseline distribution and $p$ is an unknown hardcore distribution, the goal is to distinguish $p=q$ from $\|p-q\|_{\mathrm{TV}}>\eta$. Even with uniform fugacity, the support $\conf=\mathcal S(G)$ can be exponentially large, and explicitly enumerating it defeats the purpose. The closest precedents for testing within this structured model class concern Ising and graphical models \cite{daskalakis2019testing, bezakova2020lower}.

\subsection{Classical Testing of Hardcore Model} \label{section:verification-classical}

We adapt the approach of Ref.~\cite{daskalakis2019testing} to hardcore distributions on a known graph. The sampled distribution $p$ is promised to belong to this model class, with unknown activities satisfying known bounds
$0<\lambda_{\min}\le\boldsymbol\lambda_{p,v},\boldsymbol\lambda_{q,v}\le\lambda_{\max}<\infty$.
The parameters of $q$ are known. For the test below, an oracle provides reference marginals $\bar\mu_{q,v}$ approximating $\mu_{q,v}:=\mathbb E_q[X_v]$. Such an oracle is efficient in the bounded-degree uniqueness regime for the reference model, with parameters fixed away from its boundary \cite{weitz2006counting}. The statistical bounds require only the finite activity promises; uniqueness is used for this oracle's computational cost. In particular, $\lambda_{\max}$ remains finite when $\Delta_G\le2$, for which the tree uniqueness threshold is infinite. The test certifies identity within the promised hardcore family. The quantum protocol of Sec.~\ref{section:verification-quantum} instead certifies the coherent target state and thereby gives a sufficient certificate of its output distribution.

For two hardcore distributions $p, q$ on the same graph with onsite fugacities $\boldsymbol{\lambda}_p, \boldsymbol{\lambda}_q$, we define the symmetric Kullback--Leibler (SKL) divergence as
\begin{equation} \label{equation:d_skl}
    {D}_{\mathrm{SKL}}(p, q) :=  \sum_{v \in V} \left[\ln \frac{\boldsymbol{\lambda}_{p, v}}{ \boldsymbol{\lambda}_{q, v}}\left(\mathbb{E}_p[X_v] - \mathbb{E}_q[X_v]\right)\right],
\end{equation}
where $X_v\in\{0,1\}$ is the occupation of vertex $v$ in a sample (the measured value of $n_v$). This identity follows by symmetrizing the KL divergence using the log-likelihood expansion on independent sets (see Appendix~\ref{appendix:skl-derivation}). We work with SKL, rather than KL or total variation, because it yields a testing criterion that separates deviations in the marginal occupancies from deviations in the fugacity parameters.

Given $N$ independent samples $X^{(1)}, X^{(2)}, \ldots, X^{(N)}$ from $p$, we form for each vertex $v$ a conditional occupancy estimate $\tilde{p}_v$ and a fugacity estimate $\tilde{\boldsymbol{\lambda}}_{p,v}$ via maximum likelihood on the neighborhood-conditioned statistics (see Appendix~\ref{appendix:estimator-construction} for definitions and the treatment of degenerate cases). From these, we may compute the estimators
\begin{equation}
    \ln \tilde{\boldsymbol{\lambda}}_{p,v} = \operatorname{logit}\left(\tilde{p}_v\right), \quad \widetilde{X}_v = \frac{1}{N} \sum_{i=1}^N X_v^{(i)}
\end{equation}
where $\operatorname{logit}$ is the inverse logistic function. Fix $0<\varepsilon_{\mathrm S}\le1$, put $s=\sqrt{\varepsilon_{\mathrm S}/n}$, and require $|\bar\mu_{q,v}-\mu_{q,v}|<s/4$. The protocol rejects whenever an estimator is undefined, or if for some vertex $v$,

\begin{equation}
\begin{aligned}
 |\ln\tilde{\boldsymbol\lambda}_{p,v}-\ln\boldsymbol\lambda_{q,v}|&>\frac{s}{2}
 \quad\text{or}\\
 |\widetilde X_v-\bar\mu_{q,v}|&>\frac{s}{2},
\end{aligned}
\end{equation}
and accepts otherwise. Completeness and soundness follow from concentration and a vertex-wise pigeonhole argument (Appendix~\ref{appendix:completeness-soundness}). Define
\begin{equation}\label{equation:verification-parameters}
\begin{aligned}
 L&:=2+\lambda_{\max}+\lambda_{\min}^{-1},\\
 \mathsf B&:=(1+\lambda_{\max})^{\Delta_G}.
\end{aligned}
\end{equation}
A direct binomial KL--Chernoff argument in Appendix~\ref{appendix:hoeffding} shows that
\begin{equation}\label{equation:fugacity-bound}
 N\ge\frac{16e\,nL\mathsf B}{\varepsilon_{\mathrm S}}
       \ln\frac{8n}{\delta}
\end{equation}
suffices to distinguish $p=q$ from $D_{\mathrm{SKL}}(p,q)\ge\varepsilon_{\mathrm S}$ with probability at least $1-\delta$. The empirical marginal error and the reference-oracle error each receive a budget of $s/4$; the log-fugacity error receives a budget of $s/2$. The KL bound also covers both empirical-logit endpoints. It improves the factor $L^2$ obtained by applying Hoeffding's inequality before the logit transformation to a single factor $L$. For fixed degree and fixed positive activity bounds, the sample count is $\widetilde{\mathcal O}(n/\varepsilon_{\mathrm S})$. The reduction relative to generic distribution testing follows from the promise of a hardcore distribution on a known graph.

We convert this guarantee to TV distance using Pinsker's inequality in both directions:
\begin{equation}\label{equation:verification-pinsker}
 D_{\mathrm{SKL}}(p,q)\ge4\|p-q\|_{\mathrm{TV}}^2
                         =\|p-q\|_1^2.
\end{equation}
For $0<\eta<1$, choose $\varepsilon_{\mathrm S}=\min\{1,4\eta^2\}$. Then TV separation greater than $\eta$ implies the SKL alternative, and Eq.~(\ref{equation:fugacity-bound}) gives
$N=\widetilde{\mathcal O}(nL\mathsf B/\eta^2)$.
The squared dependence on TV accuracy reflects the fact that SKL can be of order TV squared.

The scale $\sqrt{\varepsilon_{\mathrm S}/n}$ in the coordinate-wise thresholds gives the linear dependence on $n$; using $\sqrt{\varepsilon_{\mathrm S}}/n$ instead would give a quadratic dependence by this argument. A further improvement in $n$ may be possible: on the empty graph, binary-product identity testing at TV separation $\eta$ has the optimal rate $\Theta(\sqrt n/\eta^2)$ \cite{canonne2022topics}. This comparison concerns TV distance; a parameter-uniform $\mathcal O(\sqrt n/\varepsilon_{\mathrm S})$ SKL guarantee does not hold without additional bounds on the Bernoulli parameters.

\begin{figure*}[!tp]
\includegraphics[width=0.8\linewidth]{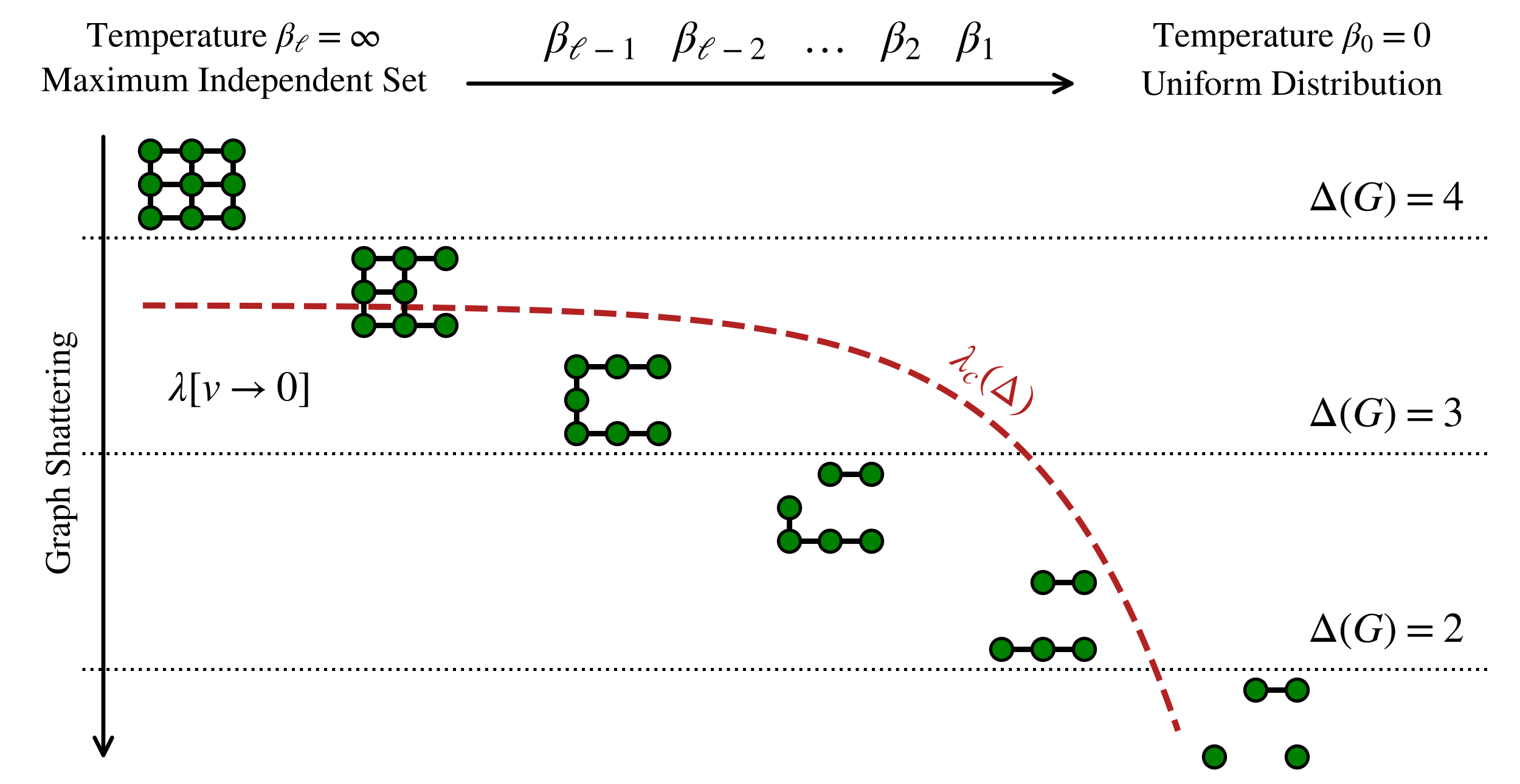}
\caption{\label{fig:gradient} \textbf{Algorithm pathways for computing hardcore partition function.} Along the temperature route (horizontal axis), the hardcore distribution at unit base fugacities interpolates between the uniform distribution over independent sets at $\beta=0$ and the uniform distribution over maximum independent sets as $\beta\to\infty$; nonuniform base fugacities instead weight these configurations. The tree threshold $\lambda_c(\Delta_G)$ is a worst-case uniqueness threshold, rather than the critical point of every graph family. Beyond this worst-case threshold, it can become computationally intractable to prepare a Gibbs distribution on hardcore models, with the spectral gap closing exponentially on worst-case instances. Along the graph-shattering route (vertical axis), iterative vertex removals reduce the system size and cannot increase the graph's maximum degree $\Delta_G$, and may eventually bring the remaining instance into a regime for efficient Gibbs state preparation. Together, temperature moves and shattering provide dual perspectives on controlling complexity in evaluating the partition function. The telescoping product of Sec.~\ref{section:hardcore-estimator} traverses this diagram from the target point to the trivial corner (empty graph); since every rung requires samples, a target in the hard regime cannot be reached without sampling there.}
\end{figure*}

\subsection{\texorpdfstring{Lower Bound for SKL Identity Testing}{Lower Bound for SKL Identity Testing}}\label{section:lowerbound}

We give an information-theoretic lower bound for identity testing at fixed symmetric-KL separation $\varepsilon_{\mathrm S}$ via Le Cam's two-point method~\cite{yu1997assouad}. The construction concerns saturation of a single-vertex Bernoulli model and does not rely on nonuniqueness or a phase transition. It also applies to the general site-dependent model class after padding with isolated vertices whose activities agree in the two models; this padding need not preserve uniform activity on all vertices.

The single-vertex hardcore model is $X\sim\operatorname{Ber}(\operatorname{sig}(\theta))$, where $\operatorname{sig}(\theta)=1/(1+e^{-\theta})$ and $\theta=\ln\lambda$. Write $\theta_p=\ln\lambda_p>0$ and $\theta_q=\theta_p-\zeta$, with $0<\zeta\le\theta_p$. Equation~(\ref{equation:d_skl}) becomes
\begin{equation}
 D_{\mathrm{SKL}}(p,q)=
 \zeta\bigl[\operatorname{sig}(\theta_p)
       -\operatorname{sig}(\theta_p-\zeta)\bigr].
\end{equation}
We choose $\theta_p$ sufficiently large that both
\begin{equation}
 \frac{\theta_p}{2}e^{-\theta_p/2}\le\varepsilon_{\mathrm S},
 \qquad
 \frac{\theta_p}{2}\tanh\frac{\theta_p}{2}\ge\varepsilon_{\mathrm S}.
\end{equation}
At $\zeta=\theta_p/2$, the divergence is at most the first expression, whereas at $\zeta=\theta_p$ it equals the second. Continuity therefore gives a $\zeta_*\in[\theta_p/2,\theta_p]$ for which $D_{\mathrm{SKL}}(p,q)=\varepsilon_{\mathrm S}$. At that separation,
\begin{equation}
\begin{aligned}
 \|p-q\|_{\mathrm{TV}}
 &=\operatorname{sig}(\theta_p)
       -\operatorname{sig}(\theta_p-\zeta_*)\\
 &=\frac{\varepsilon_{\mathrm S}}{\zeta_*}
 =\Theta\!\left(\frac{\varepsilon_{\mathrm S}}{\ln\lambda_p}\right).
\end{aligned}
\end{equation}
For $N$ independent samples, $\|p^{\otimes N}-q^{\otimes N}\|_{\mathrm{TV}}\le N\|p-q\|_{\mathrm{TV}}$. Distinguishing the null distribution $q$ from $p$ with both error probabilities at most $1/3$ thus requires
\begin{equation}
 N=\Omega\!\left(\frac{\ln\lambda_p}{\varepsilon_{\mathrm S}}\right).
\end{equation}
Equivalently, this is a worst-case SKL lower bound for the class with activity cap $\lambda_{\max}=\lambda_p$, in the stated parameter regime. A gap remains between this logarithmic dependence and the factors $L\mathsf B$ in the upper bound. Crucially, the constructed TV separation decreases with $\lambda_p$: this argument gives no fugacity-dependent lower bound at fixed TV separation $\eta$. On one vertex, the Bernoulli sample mean already gives a TV tester using $\mathcal O(\eta^{-2}\ln(2/\delta))$ samples uniformly over all fugacities.

\subsection{Quantum Verification of Hardcore Model}\label{section:verification-quantum}

Since the parent Hamiltonian has a unique ground state on $\HIS$ for finite positive activities, verifying that coherent state gives a sufficient certificate of the target sampling distribution. We give a detectability-lemma protocol for this state-verification task. Given a vertex coloring $\mathcal C=\{C_1,\ldots,C_{\ncol}\}$, measure the projectors $\{H_i,\mathbb I-H_i\}$ layer by layer and accept this part of the test if every outcome is ``satisfied.'' As in the verification methods of Ref.~\cite{zhu2024efficient}, the all-success Kraus operator is $\mathrm{DL}(H_q)=\prod_a\Pi_a$, with the chronological measurement order chosen to realize Eq.~(\ref{equation:DL-vertex}). A state passes with certainty exactly when it lies in every local kernel. The required instrument is the nondemolition (L\"uders) measurement of the full neighbor-conditioned projector, supported on at most $\Delta_G+1$ sites. Measuring neighbors individually in the computational basis first generally dephases the target and does not implement this instrument.

Since the operator $\mathrm{DL}$ is generally non-Hermitian and not positive semidefinite (PSD), we define an acceptance element of a positive operator-valued measure (POVM)
\begin{equation}
    A:= \mathrm{DL}^{\dagger} \mathrm{DL}
\end{equation}
[the operator of Eq.~(\ref{equation:A-def})]. Clearly $A \succcurlyeq 0$, where $\succcurlyeq$ is the Loewner order. Moreover, $\mathrm{DL}$ is a product of projectors, hence $\|\mathrm{DL}\| \leq 1$, which implies that $A \preccurlyeq \mathbb{I}$. Therefore, $0 \preccurlyeq A \preccurlyeq \mathbb{I}$ and $\operatorname{Tr}[A \rho]$ for some $\rho$ is a valid acceptance probability. The frustration-free property of the construction implies $\Pi_a \ket{\psi_0} = \ket{\psi_0}$ for all layers $a$, and hence $\mathrm{DL}\ket{\psi_0} = \ket{\psi_0}$ and $A\ket{\psi_0} = \ket{\psi_0}$ with perfect completeness.

Soundness requires one more ingredient. On the full Hilbert space there can be additional common-kernel states: for example, on a graph with no isolated vertices and at least one edge, $\ket{1^n}$ passes but is orthogonal to the target. We therefore read out all atoms in the computational basis after the DL sweep and reject unless the outcome is an independent set. Since $\Pi_{\mathrm{IS}}$ commutes with every $H_i$, the completed acceptance operator is
\begin{equation}\label{equation:AIS}
 A_{\mathrm{IS}}:=\mathrm{DL}^\dagger\Pi_{\mathrm{IS}}\mathrm{DL}
              =\Pi_{\mathrm{IS}}A\Pi_{\mathrm{IS}}.
\end{equation}
Its only eigenvector with eigenvalue one is $\ket{\psi_0}$.

Let $\nu_\perp(A_{\mathrm{IS}})$ be defined as the largest eigenvalue on the orthogonal complement of $\ket{\psi_0}$, then
\begin{equation}
    \nu_{\perp}(A_{\mathrm{IS}}) =  \sup_{\|\psi\|=1,\ \psi \perp \psi_0} \braket{\psi | A_{\mathrm{IS}} |\psi} = \big\|\mathrm{DL}|_{\HIS}\big\|_{\perp}^2
\end{equation}
By the detectability lemma applied on $\HIS$, $\|\mathrm{DL}\|_{\perp}^2 \leq \Delta_G^2/(\gamma + \Delta_G^2)$, hence the verification spectral gap $\nu := 1 - \nu_{\perp}(A_{\mathrm{IS}})$ satisfies
\begin{equation}
    \nu \geq \frac{\gamma}{\gamma + \Delta_G^2}\,=\tilde{\delta}.
\end{equation}

For an edgeless graph, all terms commute and the completed sweep is the exact target projector, so $\nu=1$. Otherwise the preceding DL bound applies. Consequently, for any state with target fidelity at most $1-\kappa$,
\begin{equation}
 \max_{\langle\psi_0|\rho|\psi_0\rangle\le1-\kappa}
 \operatorname{Tr}(A_{\mathrm{IS}}\rho)=1-\nu\kappa.
\end{equation}
Repeat the test on $N$ independent and identically prepared copies and accept if all rounds pass. The soundness error is at most $(1-\nu\kappa)^N\le e^{-N\nu\kappa}$, so it suffices to choose
\begin{equation}
\begin{aligned}
 N&=\left\lceil\frac{1}{\nu\kappa}\ln\frac1\delta\right\rceil =\mathcal O\!\left(
       \frac{\gamma+\Delta_G^2}{\gamma\kappa}\ln\frac2\delta
      \right).
\end{aligned}
\end{equation}
Here $N$ counts copies or full verification rounds; a certified lower bound on $\nu$, such as one obtained from a known lower bound on $\gamma$, can be substituted. Each round uses $n$ local-projector measurements and a computational-basis readout of all $n$ sites. For bounded degree, the copy count is $\widetilde{\mathcal O}(1/(\gamma\kappa))$, whereas the number of elementary local measurements has an additional factor $n$. To certify TV error at most $\eta$, set $\kappa=\eta^2$; the copy dependence is then $\widetilde{\mathcal O}(1/(\gamma\eta^2))$.

The number of copies becomes independent of the gap if the DL sweep is replaced by a coherent filter. For $0<\tilde\delta<1$, let $f=\mathcal P_m$ with leakage $\epsilon_f\le1/2$. The choice $m=\lceil0.7\,\tilde\delta^{-1/2}\rceil$ suffices because $2e^{-1.4}<1/2$. Under the ideal normalized block-encoding access model, apply $f(A)$, accept only when its flag reports success, and perform the independent-set readout. The acceptance effect is $f(A)^2\Pi_{\mathrm{IS}}$ and its verification gap is at least $1-\epsilon_f^2\ge3/4$. Hence
\begin{equation}\label{equation:amplified-test}
 N\ge\left\lceil\frac{4}{3\kappa}\ln\frac1\delta\right\rceil
\end{equation}
copies suffice, with total cost $\mathcal O(\tilde\delta^{-1/2}\kappa^{-1}\ln(2/\delta))$ DL sweeps. The plain sweep test costs $\mathcal O(\tilde\delta^{-1}\kappa^{-1}\ln(2/\delta))$ sweeps. The amplified copy bound is optimal up to a constant for small $\kappa$: a perfect-completeness verifier must accept the all-target component of
$[(1-\kappa)\ket{\psi_0}\!\bra{\psi_0}+\kappa\ket\phi\!\bra\phi]^{\otimes N}$, of weight $(1-\kappa)^N$, for any $\phi\perp\psi_0$. Thus $N\ge\ln\delta/\ln(1-\kappa)$ is necessary. The edgeless case uses the exact DL projector directly. For TV accuracy, the amplified costs become $\mathcal O(\eta^{-2}\ln(2/\delta))$ copies and $\mathcal O(\tilde\delta^{-1/2}\eta^{-2}\ln(2/\delta))$ sweeps. These resource counts separate coherent filtering operations from the local measurements used by the plain test.

\section{Partition Function Approximations and Complexity} \label{section:algorithms-for-counting-independent-sets}
In this section, we lay out a partition function estimation algorithm that computes the hardcore partition function by sampling from the prepared Gibbs sampler.  We also extend the framework to several other types of counting problems, including matchings and colorings. We show that two planar \#$\mathbf{P}$ counting problems \cite{hunt1998complexity} can be reduced to counting independent sets, or computing the hardcore partition function.

\subsection{Hardcore Partition Function}\label{section:hardcore-estimator}
Our goal is to estimate the partition function $\Xi(\beta,\boldsymbol{\lambda})$ at a target point; for $\beta=0$ and $\boldsymbol{\lambda}=\mathbf{1}$ this is the number of independent sets $|\mathcal{S}(G)|$.

We allow site-dependent finite nonnegative effective fugacities and write the target as $\Xi_{\mathrm{tar}}:=\mathcal{Z}(\boldsymbol{\omega}^{(0)})$. For $\boldsymbol{\omega}^{(0)}=\boldsymbol{\lambda}$ this is $\Xi(0,\boldsymbol{\lambda})$, the independence polynomial. If all target fugacities vanish, the answer is exactly one; otherwise $\omega_{\max}>0$. Superscripts below index the decreasing counting schedule, rather than the increasing preparation schedule of Eq.~(\ref{equation:ladder}). Choose a schedule of length $\ell$ satisfying
\begin{equation}
\boldsymbol{\omega}^{(0)}\succeq\boldsymbol{\omega}^{(1)}
\succeq\cdots\succeq\boldsymbol{\omega}^{(\ell)}=\boldsymbol{0},
\end{equation}
where $\succeq$ is the product partial order. The endpoint is supported on the empty configuration and has partition function one. This formulation uses only effective fugacities and does not require negative inverse temperatures. Set $\Xi_i:=\mathcal{Z}(\boldsymbol{\omega}^{(i)})$ and $\pi_i:=\pi_{0,\boldsymbol{\omega}^{(i)}}$. The telescoping product is
\begin{equation}\label{equation:telescope}
\Xi_{\mathrm{tar}}=\prod_{i=0}^{\ell-1}\varrho_i^{-1},
\qquad \varrho_i:=\frac{\Xi_{i+1}}{\Xi_i}.
\end{equation}
For each $0\le i<\ell$, let $X_i\sim\pi_i$, so that
\begin{equation}
\Pr[X_i=I]=\pi_i(I)
=\frac{\prod_{v\in I}\omega_v^{(i)}}{\Xi_i},
\qquad I\in\mathcal{S}(G).
\end{equation}
Define the random weight $R_i$ on the support of $\pi_i$ by
\begin{equation}
R_i(I):=\prod_{v\in I}
\frac{\omega_v^{(i+1)}}{\omega_v^{(i)}}\in[0,1].
\end{equation}
Every denominator in this product is positive on that support. Define $R_i(I)=0$ off the support, including invalid bitstrings; this also specifies the handling of erroneous sampler outputs. A factor is one at an unchanged site and zero when an occupied site is deleted. Direct cancellation gives
\begin{equation}
\begin{aligned}
\mathbb{E}[R_i(X_i)]
&=\sum_{I:\,\pi_i(I)>0}\pi_i(I)R_i(I)\\
&=\frac{\sum_{I\in\mathcal{S}(G)}
             \prod_{v\in I}\omega_v^{(i+1)}}{\Xi_i}
=\varrho_i.
\end{aligned}
\end{equation}
Thus $R_i(X_i)$ is an unbiased estimator of the scalar ratio $\varrho_i$.

Two useful moves are uniform rescaling, $\boldsymbol{\omega}^{(i+1)}=e^{-s_i}\boldsymbol{\omega}^{(i)}$ with $s_i\ge0$, and deletion of a vertex set $D$ by setting its fugacities to zero. For rescaling, $R_i(I)=e^{-s_i|I|}$, so $s_i\le c_\beta/n$ ensures $\varrho_i\ge e^{-c_\beta}$. For deletion, $R_i(I)=\mathbf{1}_{D\cap I=\emptyset}$ and
$\varrho_i\ge\prod_{v\in D}(1+\omega_v^{(i)})^{-1}$; see Appendix~\ref{appendix:hardcore}. Both moves, and any combination of them, are implemented by the generic weight-ratio trial in Algorithm~\ref{alg:ratio}. The ladder of Eq.~(\ref{equation:ladder}) read backwards, with counting index $i$ corresponding to preparation index $j=\ell-i$, has a constant lower bound
$\alpha:=\min_i\varrho_i\ge\min\{e^{-c_\beta},e^{-c_0}\}$;
its last move deletes all sites at the first nonzero activity. Deleting vertices one by one at the target instead gives $\ell=n$ and $\alpha\ge(1+\omega_{\max})^{-1}$.
For $0<\varepsilon\le1$ and $0<\delta<1$, assume that calls to the Gibbs sampler are independent and their output distributions are within total-variation distance $\varepsilon\alpha/(6\ell)$ of the corresponding $\pi_i$. The Chernoff argument in Appendix~\ref{appendix:hardcore} shows that it suffices to take

\begin{equation}
    N \geq \frac{864\,\ell^2}{\alpha \varepsilon^2} \ln \frac{2\ell}{\delta}
\end{equation}
samples per rung, i.e., $\ell N=\mathcal{O}(\ell^3\alpha^{-1}\varepsilon^{-2}\log(2\ell/\delta))$ samples in total, to achieve a $(1\pm \varepsilon)$ estimate of the hardcore model partition function for any graphs, where $\alpha$ is a lower bound on the smallest ratio $\min_i \varrho_i$ in the telescoped product. This requirement can be reduced substantially (Appendix~\ref{appendix:improved-estimators}). For both variance-based estimators below, use independent batches and require each approximate sample to be within TV distance $1/(16N_{\mathrm{tot}})$ of its prescribed Gibbs law, where $N_{\mathrm{tot}}$ is the number of samples in one repetition. First, controlling the variance of the product rather than each factor separately \cite{dyer1991random} shows that
\begin{equation}\label{equation:product-N}
N=\Big\lceil\frac{32\,\ell}{\alpha\,\varepsilon^2}\Big\rceil
\end{equation}
samples per rung give a $(1\pm\varepsilon)$ estimate with probability at least $4/5$, which the median of $\lceil6\ln(1/\delta)\rceil$ independent repetitions raises to $1-\delta$; the total is $\mathcal{O}(\ell^2\alpha^{-1}\varepsilon^{-2}\log(2/\delta))$. Second, the ratios need not be estimated along the fine ladder. On a supplied coarse ladder satisfying Appendix~\ref{appendix:coarse}, whose $\tilde{\ell}$ rungs have consecutive overlaps $o_j\ge o_{\min}$, each ratio of consecutive partition functions is the quotient of two expectation values, taken at the two neighboring rungs, whose relative variances both equal $1/o_j-1$: the estimation problem is well conditioned exactly when consecutive coherent Gibbs states overlap. For $o_{\min}=1/e$ this two-sided estimator needs

\begin{equation}\label{equation:bridge-N}
\begin{aligned}
N_{\mathrm{tot}}
&\le\frac{250\,n\,t_\star}{\varepsilon^2}
  +\mathcal{O}\!\left(\frac{\sqrt{n\,t_\star}+1}{\varepsilon^2}\right),\\
t_\star
&=\max\!\left\{0,\ln\frac{n\,\omega_{\max}}{c_0}\right\}
  +\mathcal{O}(n^{-1}).
\end{aligned}
\end{equation}
samples per repetition, nearly linear in $n$ when $t_\star$ is polylogarithmic in $n$. This is a sampling bound conditional on the supplied ladder; the cost of finding and validating an adaptive ladder must be added. Ref.~\cite{vstefankovivc2009adaptive} provides relevant constructive annealing methods, but their construction cost is not included in Eq.~(\ref{equation:bridge-N}). Independent repetitions, and the sampling-accuracy requirement of Appendix~\ref{appendix:improved-estimators}, give confidence $1-\delta$.

The problem of finding the minimum number of vertices whose removal reduces a graph's maximum degree to at most a target threshold $d$ is, in general, computationally intractable. This problem, often called the Bounded-Degree Vertex Deletion (BDD) problem, generalizes the classical vertex cover problem, which is the special case when $d=0$. The problem has been shown to be $\mathbf{NP}$-complete for every fixed $d \geq 0$.

Unit disk graphs are limited in their expressiveness because of their inherent localness, and in general, it is impossible to embed an arbitrary graph into a unit disk graph. However, the Rydberg blockade mechanism provides a natural pathway to extend beyond this limitation. By interpreting the blockade as enforcing a unit ball constraint in higher dimensions, one can move from purely 2D embeddings to embeddings of graphs of sphericity 3 (the sphericity $\mathrm{sph}(G)$ is the smallest dimension in which $G$ is an intersection graph of unit balls). Graphs of sphericity 3 form a strictly richer family than unit disk graphs: for example, the star $K_{1,6}$ is a unit ball graph but not a unit disk graph, because a vertex of a unit disk graph has at most five pairwise non-adjacent neighbors. We close the section with the remark that unit-ball graph recognition is $\mathbf{NP}$-hard in every dimension $d\ge2$, including the unit disk case \cite{BREU19983}.

\subsection{Monomer-Dimer Partition Function}\label{section:monomer-dimer}
\begin{figure}[!htbp]
\includegraphics[width=\linewidth]{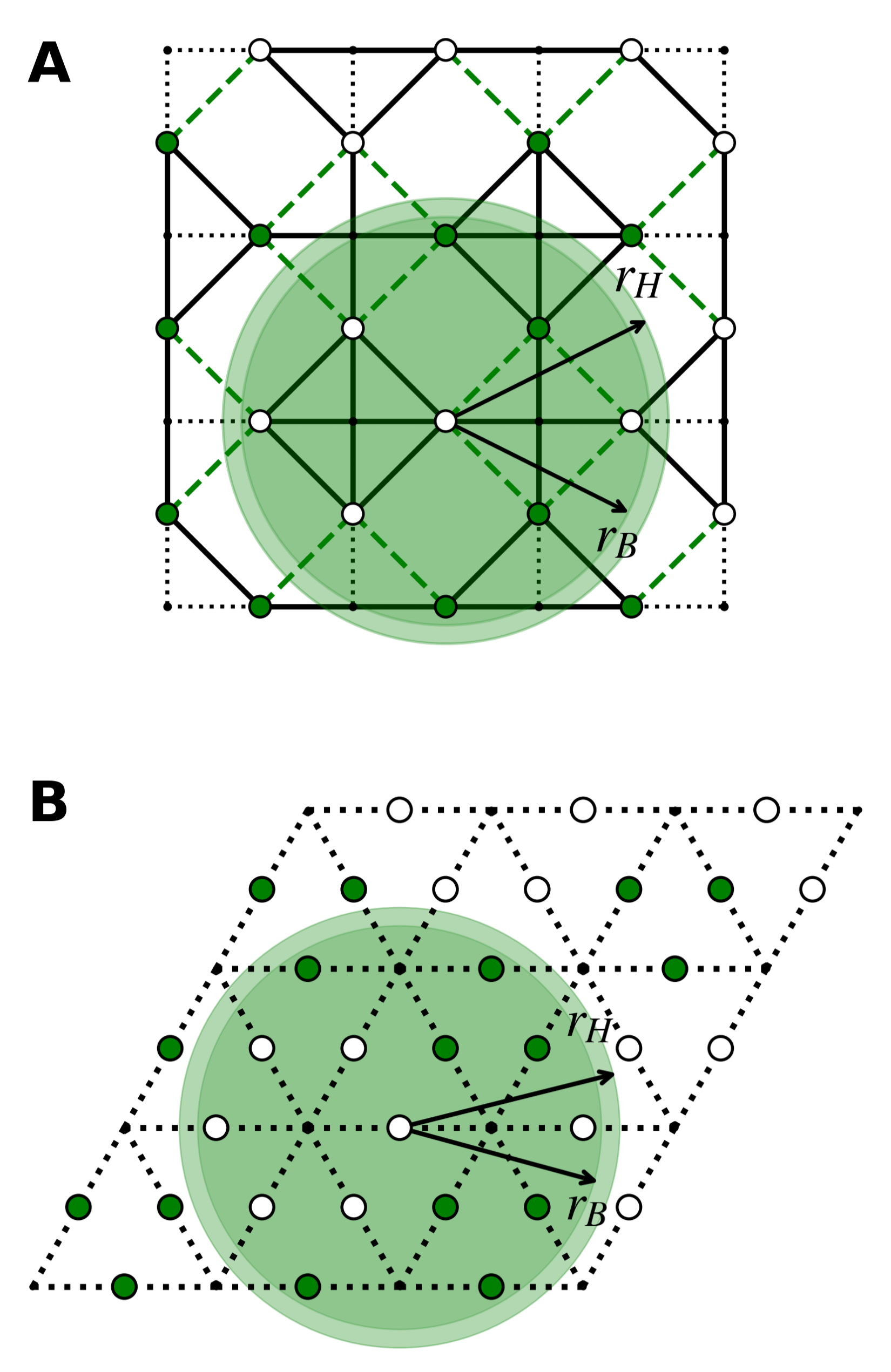}
\caption{\label{fig:line-graph-1} \textbf{Geometric reduction for dimer coverings with Rydberg atoms.} \textbf{(a)} Square lattice. \textbf{(b)} Triangular lattice. The vertices are separated into two planes with a distance of $h$. White vertices are on the bottom layer, and green on the top layer. Here $r_B$ is the blockade radius, and $r_H = \sqrt{r_B^2 - h^2}$. The dashed lines mark the lattice structure before separation into two planes.}
\end{figure}

Another intriguing problem in statistical physics is the classical monomer-dimer model. More formally, the monomer-dimer partition function is defined as
\begin{equation}
    M_G(\mu, \lambda) = \sum_{\mathcal{M}} \mu^{|V| - 2|\mathcal{M}|} \lambda^{|\mathcal{M}|}
\end{equation}
where $\mu$ is the monomer activity, $\lambda$ the dimer activity, and the sum runs over all matchings $\mathcal{M}\subseteq E$ of $G$. The partition function is related to the Heilmann--Lieb matching polynomial defined as
\begin{equation}
    \mathscr{M}_G(x) = \sum_{k=0}^{\lfloor |V|/2\rfloor} (-1)^k x^{|V| - 2k}  m_k(G)
\end{equation}
where $m_k(G)$ denotes the number of matchings in $G$ of size $k$. Hence the identity $\mathscr{M}_G(x) = M_G(x, -1)$. The number of perfect matchings is $M_G(0, 1)$ when $|V|$ is even. The number of perfect matchings of a planar graph can be computed in polynomial time \cite{kasteleyn1967graph}, by considering a Pfaffian orientation of the graph. The total number of matchings in $G$ is known as the Hosoya index, whose exact computation is $\#\mathbf{P}$-complete. At strictly positive monomer activity, the monomer-dimer model has no positive-activity thermodynamic singularity of the hardcore type; the close-packed limit is separate. For every fixed positive effective dimer activity, a classical FPRAS is available on every graph (Jerrum and Sinclair). Its runtime dependence on the activity must be retained: polynomial dependence on the numerical activity, as in the usual unary-activity convention, does not imply polynomial dependence on its binary encoding length. See also Ref.~\cite{dyer2021counting} for related results on claw-free-type graph classes. For counting unweighted matchings, bounded-degree graphs admit a deterministic FPTAS, and general graphs admit a deterministic algorithm with runtime $\exp(\mathcal{O}(\sqrt{|V|}\log^2|V|))$ at fixed relative accuracy \cite{bayati2007simple}. Consequently, a superpolynomial advantage in graph size is excluded by these classical upper bounds in the fixed-activity, fixed-accuracy regime; no uniform comparison over arbitrarily growing activities follows.

To approximate the monomer-dimer partition function with the Rydberg atoms, we first define a line graph. The line graph $L(G)$ of a graph $G$ is the graph whose vertices are the edges of $G$, with two vertices in $L(G)$ adjacent whenever the corresponding edges in $G$ share an endpoint. For a $d$-regular graph, $|V(L(G))|=|E(G)|=d|V(G)|/2$. We appeal to the property that an independent set in the line graph $L(G)$ corresponds to a matching in $G$. For $\mu>0$, the resulting partition-function identity is
\begin{equation}
    M_G (\mu, \lambda) = \mu^{|V|} \mathcal{Z}_{L(G)} \left(\frac{\lambda}{\mu^2}\right).
\end{equation}
In other words, the monomer-dimer model on $G$ is the hardcore model on $L(G)$ with fugacity $\lambda/\mu^2$, up to a global factor. The displayed identity does not directly apply at $\mu=0$; perfect matchings require a separate limiting or counting argument.
We note that such constructions have been employed to construct resonating valence bonds to probe for quantum spin liquids (QSLs) \cite{semeghini2021probing}. However, the unit disk property of $G$ is, in general, not preserved in the transformation $L(G)$. The correspondence holds exactly on lattices whose line graphs are again unit disk graphs. For instance, the kagome lattice is the line graph of the honeycomb lattice, so independent sets on the kagome are in bijection with matchings on the honeycomb \cite{kollar2020line}. On the ruby lattice, an analogous correspondence between blockade-constrained states and dimer coverings on the kagome emerges at the appropriate filling fraction \cite{verresen2022unifying}. In square lattices and triangle lattices, the correspondence does not hold for atoms placed at the edge midpoints in a single plane. In square lattices, for example, since the midpoints of two parallel edges on opposite sides of a plaquette are as far apart (one lattice constant $a_0$) as the midpoints of two collinear edges that share a vertex, the Rydberg blockade effect would incorrectly blockade a valid matching.

To address this issue, Ref.~\cite{zeng2025quantum} constructed dimer gadgets to realize monomer-dimer models on square and triangular geometries, using additional atoms and site-dependent detunings. Enlarging the many-body Hilbert space is distinct from requiring exponentially many physical atoms. Our construction instead retains one atom per original edge and separates these atoms into two parallel planes in $\mathbb{R}^3$.

For the square lattice with vertices $a_0(p,q)$, $p,q\in\mathbb{Z}$, place atoms above edge midpoints in two planes at heights $0$ and $h>0$. Assign the horizontal edge from $(p,q)$ to $(p+1,q)$ to the plane of parity $q$, and the vertical edge from $(p,q)$ to $(p,q+1)$ to the plane of parity $p$, with even parity at height $0$ and odd parity at height $h$. This assignment is illustrated in Fig.~\ref{fig:line-graph-1}. Collinear incident edges have midpoint distance $a_0$; perpendicular incident edges have distance at most $\sqrt{a_0^2/2+h^2}$. Disjoint parallel edges across a plaquette have distance $\sqrt{a_0^2+h^2}$. Disjoint perpendicular edges can also lie in the same plane, with minimum midpoint distance $\sqrt{5/2}\,a_0$. These exhaust the smallest separations in their respective classes. Thus the exact blockade graph is the line graph provided
\begin{equation}\label{equation:window}
\begin{aligned}
\max\!\left\{a_0,\sqrt{a_0^2/2+h^2}\right\}
&\le r_B,\\
r_B&<\min\!\left\{\sqrt{a_0^2+h^2},\sqrt{5/2}\,a_0\right\}.
\end{aligned}
\end{equation}
For example, $h=a_0/\sqrt{2}$ and $a_0\le r_B<\sqrt{3/2}\,a_0$ work. The same-plane upper bound cannot be omitted when $h$ is large.

For the triangular lattice, write vertices as $p\mathbf{e}_1+q\mathbf{e}_2$, with $\mathbf{e}_1=a_0(1,0)$ and $\mathbf{e}_2=a_0(1/2,\sqrt{3}/2)$. Assign edges in directions $\mathbf{e}_1$, $\mathbf{e}_2$, and $\mathbf{e}_2-\mathbf{e}_1$ to planes of parity $q$, $p$, and $p+q$, respectively. The maximum incident midpoint distance is $\max\{a_0,\sqrt{3a_0^2/4+h^2}\}$. The nearest disjoint pairs are parallel edges in different planes, at distance $\sqrt{a_0^2+h^2}$, or edges of different orientations in the same plane, at distance $\sqrt{7}\,a_0/2$. Consequently the sufficient window is
\begin{equation}\label{equation:triangular-window}
\begin{aligned}
\max\!\left\{a_0,\sqrt{3a_0^2/4+h^2}\right\}
&\le r_B,\\
r_B&<\min\!\left\{\sqrt{a_0^2+h^2},\frac{\sqrt{7}}{2}a_0\right\}.
\end{aligned}
\end{equation}
A split by edge orientation alone does not suffice. Both constructions apply to open lattice patches; periodic identifications require a separate embedding.
Because van der Waals interactions are not step functions, even these valid windows offer limited contrast. Optimizing the ratio of the smallest unwanted-blockade distance to the largest required-blockade distance gives squared ratios $3/2$ and $5/4$, attained at $h=a_0/\sqrt2$ and $h=a_0/2$, respectively.

\begin{figure}[!htbp]
\includegraphics[width=\linewidth]{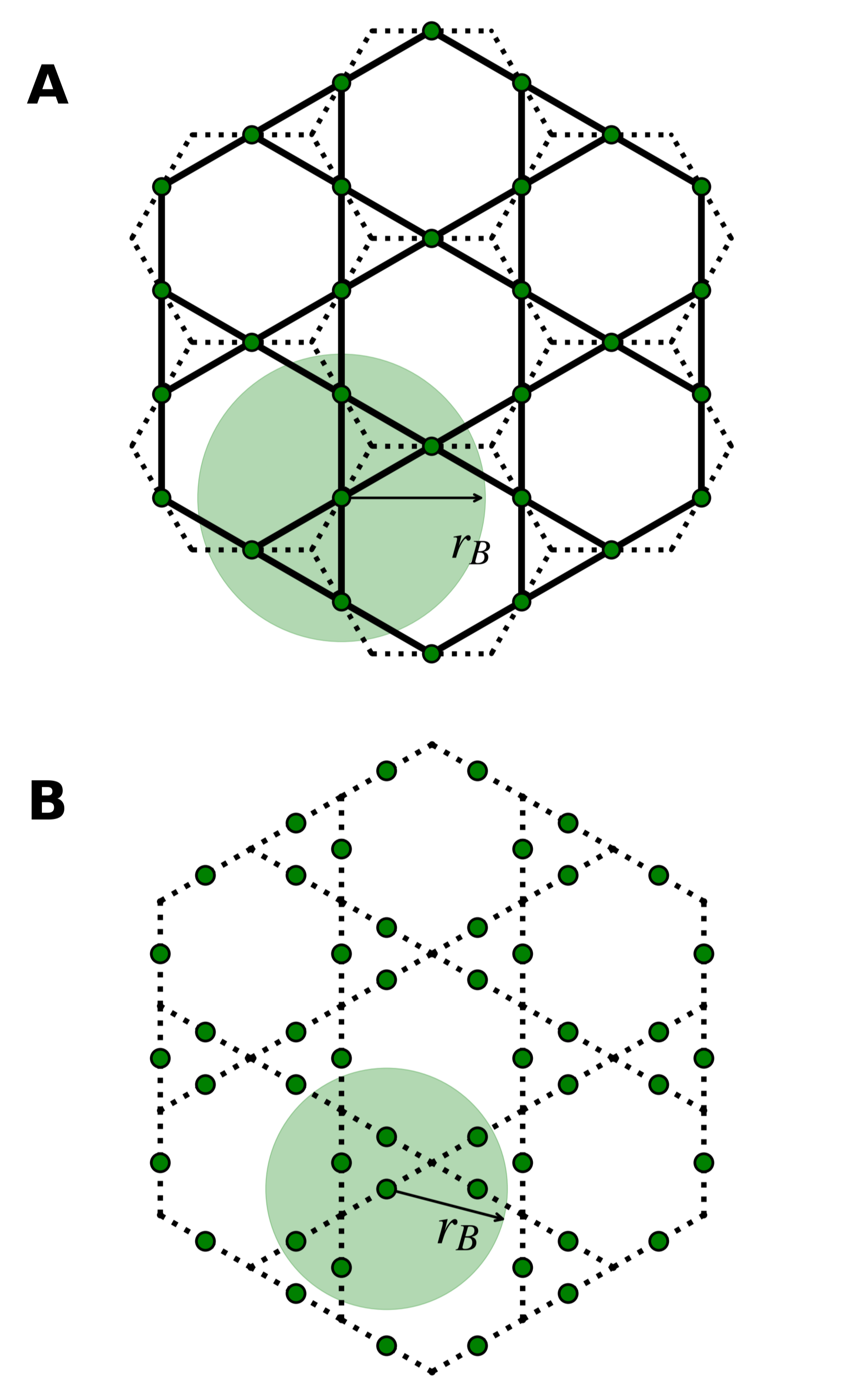}
\caption{\label{fig:line-graph-2} \textbf{Line graph transformations.} The black dots are the pre-transformation vertices of $G$, and the green vertices are the post-transformation vertices of $L(G)$. \textbf{(a)} Given a hexagonal lattice graph $H$, its line graph $L(H)$ is the kagome lattice $K$, which has a $\operatorname{sph}(K) = 2$. \textbf{(b)} The line graph of the kagome lattice $L(K) = L^2(H)$ also has a sphericity of 2. For $d$-regular graphs, taking the line graph transformation multiplies the vertex count by $d/2$ since $|V(L(G))| = |E(G)| = d|V(G)|/2$.}
\end{figure}

For the hexagonal lattice, its line graph is the kagome lattice, which is a UDG. The line graph of a kagome lattice is still a unit disk graph (see Fig.~\ref{fig:line-graph-2}). An explicit midpoint embedding uses kagome Bravais vectors $a_0(2,0)$ and $a_0(1,\sqrt3)$, with basis $a_0(0,0)$, $a_0(1,0)$, and $a_0(1/2,\sqrt3/2)$. Comparing the three edge orientations gives incident midpoint distances at most $a_0$ and disjoint midpoint distances at least $\sqrt7\,a_0/2$. Any threshold $a_0\le r_B<\sqrt7\,a_0/2$ realizes the line graph for open patches. This construction does not extend to every unit disk graph, as the following packing obstruction shows.

\begin{proposition}\label{proposition:linegraph-packing}
If a connected graph $H$ of diameter $D$ has a unit-ball representation in $\mathbb{R}^d$, then its independence number satisfies
\begin{equation}\label{equation:packing-bound}
\alpha(H)\le(2D+1)^d.
\end{equation}
In particular, the line graph of a unit disk graph need not have a unit-ball representation in three dimensions.
\end{proposition}
\begin{proof}
Rescale so that adjacency corresponds to distance at most one. Fix one represented vertex. Following a graph path of at most $D$ edges shows that every represented point lies within distance $D$ of it. Points representing an independent set are pairwise more than one apart. The radius-$1/2$ balls around them therefore have disjoint interiors and lie inside a ball of radius $D+1/2$. Comparing $d$-dimensional volumes proves Eq.~(\ref{equation:packing-bound}). Now $G=K_{252}$ is a unit disk graph, whereas $L(G)$ has diameter two and an independent set of size $126$, induced by a perfect matching of $G$. A three-dimensional representation would require $126\le5^3=125$, a contradiction.
\end{proof}

\subsection{Tutte Polynomial}\label{section:tutte}

The random-cluster partition function of a graph $G=(V,E)$ is
\begin{equation}
Z_{\mathrm{RC},G}(q,w)=\sum_{A\subseteq E}q^{k(A)}w^{|A|},
\end{equation}
where $k(A)$ is the number of components of $(V,A)$ \cite{grimmett2006random}. Its relation to the standard Tutte polynomial $T_G(x,y)$ is
\begin{equation}\label{equation:tutte-normalization}
\begin{aligned}
Z_{\mathrm{RC},G}(q,w)
&=q^{k(G)}w^{|V|-k(G)}\\
&\quad\times T_G(1+q/w,1+w),
\end{aligned}
\end{equation}
with exceptional parameter values interpreted through the polynomial identity. In particular, the chromatic polynomial is
$\chi_G(q)=Z_{\mathrm{RC},G}(q,-1)$, and at positive integer $q$ it counts proper $q$-colorings. The FPTAS in Ref.~\cite{lu2013improved} applies for constant $q$ and $\Delta_G$ satisfying $q\ge a\Delta_G+1$, where $a>a_\star\simeq2.58071$. This is the sufficient condition of that reference, not a claim that it is the current best bound. Randomized algorithms give stronger sufficient conditions \cite{jerrum1995very,vigoda1999improved}. Our goal here is to compute $\chi_G(3)$ with Rydberg atoms.

\begin{figure}[!htbp]
\includegraphics[scale=0.45]{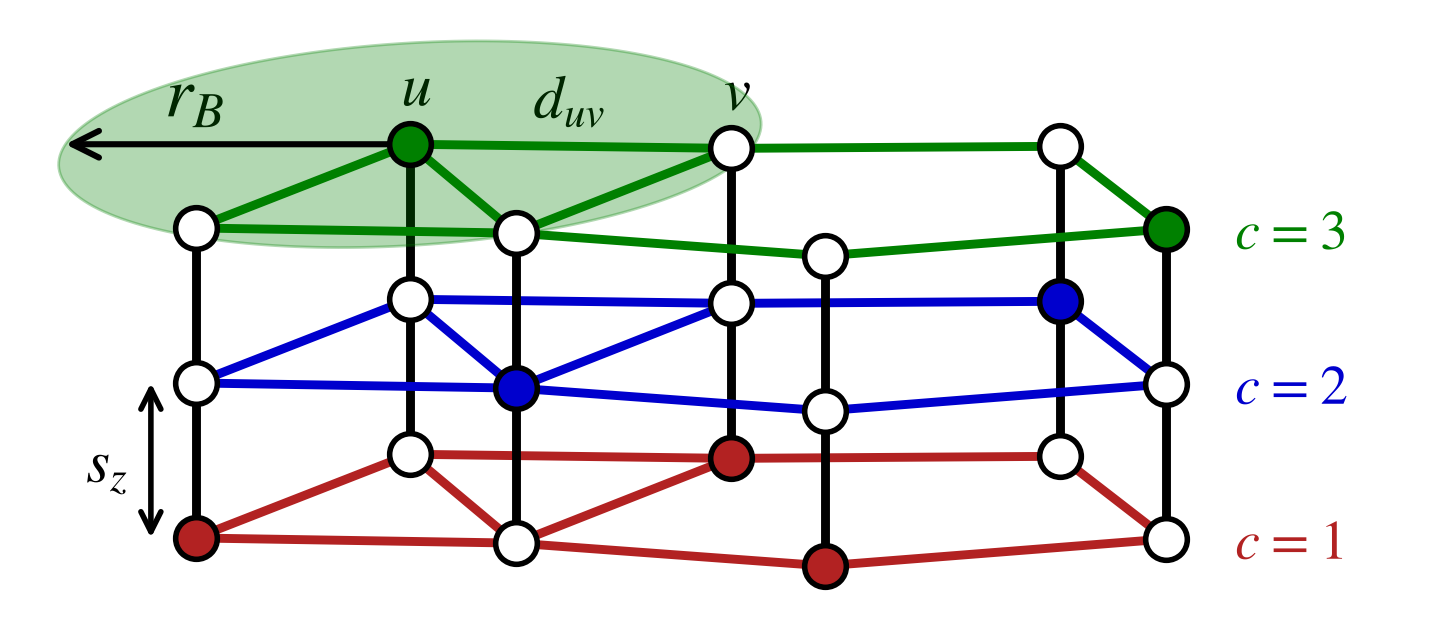}
\caption{\label{fig:chromatic} \textbf{Coloring reduction gadget on Rydberg atoms.} For each vertex $v \in V$, stack vertically three vertices $(v, c)$, one for each color, with vertical spacing $0<s_z\le r_B/2$, so that the three atoms of a stack blockade one another. For the three colored cross edges, place $[(u, c)-(v, c)]$ at a horizontal distance $d_{uv}\le r_B$, forbidding adjacent vertices from taking the same color. Atoms of different colors on adjacent stacks must not blockade each other, $\|(u, c) - (v, c')\|_2=[d_{uv}^2+(c-c')^2s_z^2]^{1/2} > r_B$ for $c \neq c'$, which requires $(r_B^2-s_z^2)^{1/2}<d_{uv}\le r_B$ for every edge of $G$ (and $d_{uv}>r_B$ for non-edges): $G$ must be a unit disk graph that can be drawn with nearly equal edge lengths. An independent set of size $|V(G)|$ in the constructed gadget picks exactly one node from each stack and encodes a proper 3-coloring of the graph $G$.}
\end{figure}

To reduce color sampling to hardcore sampling, we use the standard reduction from 3-coloring to independent sets \cite{brightwell1999graph, dyer2000complexity} by constructing a gadget that for each vertex $v$ of $G$ and color $c \in \mathcal{C}_3$, make a node $(v, c)$. Then add edges $[(v, c) - (v, c')]$ for $c \neq c'$ to enforce the at most one color per $v$ constraint, and edges $[(u, c) - (v, c)]$ for every edge $(u, v) \in E$ so that adjacent vertices do not share a color (see Fig.~\ref{fig:chromatic}). The resulting graph is the Cartesian product $G\,\square\,K_3$. Its independent sets are the partial proper colorings of $G$, and those of size $|V|$ correspond exactly to proper 3-colorings; if $G$ is not 3-colorable, the maximum size is smaller. With $i_k$ the number of independent sets of size $k$,
\begin{equation}\label{equation:colorings}
\begin{aligned}
\chi_G(3)&=i_{|V|}(G\,\square\,K_3)\\
&=\lambda^{-|V|}\,\mathcal{Z}_{G\square K_3}(\lambda)\,\Pr\nolimits_{\lambda}\big[|I|=|V|\big].
\end{aligned}
\end{equation}
For $n=|V|$ and $i_n>0$, the probability of a complete coloring is
\begin{equation}
p_n:=\Pr_\lambda[|I|=n]
=\left[1+\sum_{k<n}\frac{i_k}{i_n}\lambda^{k-n}\right]^{-1}.
\end{equation}
For any fixed $p_0\in(0,1)$, the condition $p_n\ge p_0$ necessarily implies
$\lambda\ge[p_0/(1-p_0)]i_{n-1}/i_n$, but this bound alone is not sufficient because lower coefficients also contribute. A simple sufficient choice is $\lambda\ge2\cdot4^n$: there are at most $4^n$ partial colorings, so then $p_n\ge2/3$ whenever $i_n>0$. One may estimate the partition function and $p_n$ separately in Eq.~(\ref{equation:colorings}), with separate relative-error budgets. To handle $i_n=0$, use independent samples and verify each reported size-$n$ independent set directly. If none is found after $\mathcal{O}(\log(2/\delta))$ exact samples at this activity, report zero; the probability of incorrectly reporting zero on a colorable graph is at most $\delta$. Approximate-sampling errors must also be included in this confidence budget.
This is a reduction with an explicit activity and sampling requirement, not a polynomial-time guarantee. Exponentially large activity has a polynomial-size binary encoding but increases the path extent, and the relevant parent gaps may be small. General 3-colorability hardness does not imply a small gap on every instance or establish hardness on the restricted geometric family in Fig.~\ref{fig:chromatic}.  To estimate the partition function, we may use the ratio ladder of Sec.~\ref{section:hardcore-estimator}, in the spirit of Ref.~\cite{vstefankovivc2009adaptive}.

\subsection{Phase Transitions and Computational Complexity} \label{section:phase-transition-and-complexity}
In the context of the hardcore model and independent sets, $\mathbf{NP}$-hardness can be understood through the lens of sampling. The hardcore model assigns probabilities to independent sets of a graph based on their size, and sampling from its Gibbs distribution is equivalent to drawing independent sets according to these weights. Above the uniqueness threshold {of the infinite regular tree, which need not coincide with the order-disorder transition of a given lattice}, the distribution {can change} qualitatively, developing long-range correlations and multiple competing modes. This transition marks the onset of computational hardness, and accurate sampling in this regime becomes intractable for general graphs. From a complexity perspective, the ability to efficiently sample would allow one to estimate partition functions or count the number of maximum independent sets, {problems that are $\#\mathbf{P}$-hard to solve exactly and $\mathbf{NP}$-hard to approximate at large fugacity}. Thus, $\mathbf{NP}$-hardness emerges not only in finding a single optimal configuration but also in the seemingly softer task of generating representative samples, since such samples implicitly encode solutions to hard counting problems. The phase transition perspective ties the hardness to a physical mechanism: the breakdown of simple local-update dynamics and the emergence of rugged, correlated landscapes in configuration space.

The critical fugacity of classical hardcore models is an extensively studied problem in statistical mechanics literature, and is known for many regular lattices \cite{baxter1980hard, vera2013improved, baxter1980hard1, debierre1983critical, baxter1999planar, sachdev1992kagome}. Further work is to be done to extend the monomer-dimer and Tutte polynomial reductions in this paper to random unit disk graphs. Although investigating the physical properties of regular lattices is in itself an interesting physical problem, real-world graphs are often not regular lattices. On random unit disk graphs $G(n, r)$, where $n$ points are placed uniformly in the unit square and connected if within distance $r(n)$, the expected degree {of a typical vertex is $\approx n\pi r(n)^2$ (the maximum degree exceeds it by a logarithmic factor when $n\pi r^2=\mathcal{O}(\log n)$)}, and the critical fugacity depends on $r(n)$ through this effective connectivity \cite{gilbert1961random}. Recent work proves subexponential mixing of Glauber dynamics for geometric intersection graphs, and rapid mixing on bounded-treewidth cases, suggesting a parameter-sensitive critical fugacity. In the large fugacity limit $\lambda\rightarrow \infty$, the problem reduces to MIS on UDGs.

Studies on critical phase transitions naturally lead to questions about the computational complexity of hardcore sampling. For instance, is Gibbs sampling for hardcore models on unit disk graphs average-case hard? The question is further related to the complexity of computing the hardcore partition function, which is \#$\mathbf{P}$-complete. {Two statements can be made. First, whenever the stoquastic frustration-free parent Hamiltonian has a $1/\mathrm{poly}(n)$ gap along the RK path, the corresponding adiabatic evolution can be simulated classically in randomized polynomial time \cite{bravyi2010complexity} (more generally, stoquastic adiabatic computation is contained in $\mathbf{PostBPP}$ \cite{10.5555/2011772.2011773}); this is consistent with the fact that Glauber dynamics then mixes in polynomial time, and it means that no superpolynomial advantage is possible in this regime. Second, a quantum fully polynomial-time randomized approximation scheme (QFPRAS) for the hardcore partition function at all fugacities would imply $\mathbf{NP} \subseteq \mathbf{BQP}$, because a constant-factor approximation of $\mathcal{Z}(\lambda)$ at $\lambda\ge4^n$ determines the size of the maximum independent set; and an exact polynomial-time quantum counting scheme would imply, from Toda's theorem, the even more unlikely inclusion $\mathbf{PH} \subseteq \mathbf{P}^{\mathbf{\#P}} \subseteq \mathbf{P}^{\mathbf{BQP}} = \mathbf{BQP}$.}
In Ref.~\cite{wild2021quantum}, the authors discussed potential quantum speedups for Gibbs sampling in chain graphs and star graphs, and traced, respectively, the sources of speedup to ballistic transport and tunneling. However, without loss of generality and ignoring the site-dependent fugacity, for the chain graph $P_n$ {with $n$ vertices}, the partition function is given as $\Xi_{P_n}(\lambda) = \sum_{k= 0}^{{\lceil n/2 \rceil}} \binom{{n +1- k}}{k}\lambda ^k$, and for a star graph $S_n$ with one center and $n$ leaves, the partition function is given as $\Xi_{S_n}(\lambda) = ( 1+ \lambda)^n + \lambda$. Therefore, {a sampling speedup on such instances does not by itself translate into a counting speedup}.

In recent years, many quantum optimization studies have been proposed to find maximum independent sets or solve various $\mathbf{NP}$-hard combinatorial optimization problems using Rydberg atoms \cite{perseguers2025hardness, finvzgar2024quantum, ebadi2022quantum, kim2024quantum, kim2022rydberg, schuetz2025qredumis, wurtz2022industry, dalyac2024graph, PhysRevA.110.052435, schuetz2025quantum, jeong2023quantum, byun2022finding, de2025demonstration, lanthaler2023rydberg, PhysRevA.111.042403}. Since it is unlikely that $\mathbf{NP}$ $\subseteq$ $\mathbf{BQP}$, it is equally unlikely that Rydberg technologies will solve any $\mathbf{NP}$-hard optimization problems {efficiently in the worst case}. Furthermore, since the platform is constrained by geometry, the bounded growth and low Vapnik--Chervonenkis dimension of unit disk graphs allow an efficient classical polynomial-time approximation scheme (PTAS) to find MIS on unit disk graphs \cite{hunt1998nc, chan2009approximation, andrist2023hardness}. {On general graphs MIS cannot be approximated within a factor $n^{1-o(1)}$ under standard complexity assumptions \cite{548522}, and on bounded-degree graphs it is $\mathbf{APX}$-complete, so that by the PCP theorem there is no PTAS unless $\mathbf{P} = \mathbf{NP}$.} Although it remains an open conjecture, it is likely that the MIS problem is difficult in the average-case \cite{10.1145/2554797.2554831}. Of course, these discussions do not rule out quadratic speedup (as in our case, and is perhaps the best we can hope for) or heuristic algorithms which have \textit{no} runtime guarantees.

Verification of a hardcore Gibbs distribution state is an equally difficult problem. In the extreme case, unless $\mathbf{NP} = \mathbf{coNP}$, there is no short certificate that can certify that there exists no independent set of size $|I| \geq k$. In general, it is also hard to perform identity testing on hardcore models \cite{bezakova2020lower}. Given efficient quantum circuits that prepare two states, deciding whether they are $\varepsilon$-close or far in trace distance is $\mathbf{QSZK}$-complete; in particular, estimating trace distance is $\mathbf{QSZK}$-hard \cite{PhysRevA.108.012409}.

\section{Summary and Outlook} \label{section:summary-and-outlook}

Building on the parent-Hamiltonian construction and Rydberg setting of Wild et al.~\cite{wild2021quantum}, we develop spectral-filtering, verification, and partition-function-estimation algorithms. The mathematical results use normalized local projectors and the coherent-access assumptions of Sec.~\ref{section:model}. We have shown that, among polynomial filters of $A=\mathrm{DL}^{\dagger}\mathrm{DL}$ that use only the gap promise, the Chebyshev filter is optimal, that it is a convex combination of powers of a unitary walk, and that along an annealing ladder with constant total overlap it yields a quadratic improvement in the gap dependence relative to Glauber dynamics. We have also shown that DL operators with Jackson-type kernels exhibit similar asymptotic scalings, and filters with nonnegative Chebyshev weights admit randomized walk implementations. Traversal through changing rungs trades coherent control for an inverse-accuracy overhead; a heralded variant contracts excited weight at a constant rate per round. Interferometry gives unbiased estimators of unnormalized filtered matrix elements. Their normalized quotient requires a denominator threshold and a concentration argument, and its additive-error bound does not establish the bridge estimator's relative-variance counting complexity. Aside from its key role in enabling the above-mentioned spectral filtering scheme, the DL operator turns out to be useful in certifying the ground states of frustration-free Hamiltonians, which adds to the growing literature of quantum state verification and quantum subspace verification. We have demonstrated that certifying the hardcore Gibbs state in our construction using DL operators and a final computational-basis readout requires no knowledge of baseline distributions. Conditional on a supplied suitable ladder and known gap bounds, the coarse traversal uses $\mathcal O(1+\sqrt{nt_\star})$ rungs; the bridge estimator uses $\widetilde{\mathcal O}((1+nt_\star)/\varepsilon^2)$ independent Gibbs samples. Schedule discovery is a separate cost. The simpler $\sqrt n$ and nearly linear-$n$ forms require a polylogarithmic activity-path extent.

Classically, complementing the quantum state verification approach, we also introduce a classical identity test for hardcore models whose sample complexity is polynomial in $n$ for bounded degree and bounded fugacities. It relies on the structural promise that the sampled distribution is a hardcore distribution on a known graph and is therefore not directly comparable with generic distribution testers. Building on the Jerrum--Valiant--Vazirani style reduction, we extend counting independent sets on Rydberg graphs to other combinatorial structures. The unified framework from quantum sampling to partition function computation not only provides quantum protocols for state preparation and certification on future Rydberg devices, but also offers insights into the computational complexity of sampling and counting problems across statistical mechanics.

Further work is required to extend the applicability of our approaches to state preparation and verification to a wider range of problems. As a first step, one may consider finding kernels that are more hardware efficient, since for the present approach, the hardware cost of implementing QSP/QSVT is nontrivial. So far, we have only constructed reductions to counting matchings and 3-colorings. It will be interesting to explore what other parsimonious reductions exist given the geometry of the Rydberg platforms. The direct binomial KL argument improves the classical tester's activity factor from $L^2$ to $L$. Further improvements may exploit instance-dependent opportunity probabilities and influences. Constructive coarse-schedule discovery with the stated primitives, relative-error guarantees for the interferometric bridge estimator, and implementation of the assumed coherent primitives remain separate problems.

\section*{Acknowledgments}
The authors thank Lorenza Viola and Deeparnab Chakrabarty for many enlightening conversations. The authors also thank Alex S. Carney, Juan S. Salcedo-Gallo, and Chris Wang for many useful suggestions and feedback on the manuscript. This work was supported by the U.S. National Science Foundation under Awards 2540460 (CAREER), 2412555 (with Lorenza Viola), and 2553633 (Quantum Leap Challenge Institute), as well as startup funds from the Thayer School of Engineering at Dartmouth College. \\

\noindent \textit{Note Added}.--- During the preparation of the manuscript, the authors became aware of related works \cite{gibson2025quantum, fang2026quantum}. Ref.~\cite{gibson2025quantum} approximates \#MONO-2SAT with Rydberg atoms. Since there are no negations in the SAT formula, \#MONO-2SAT $\leq$ \#INDSET, and is equivalent to computing the hardcore partition function at fugacity $\lambda=1$. Ref.~\cite{fang2026quantum} provides a general framework for using the detectability lemma to improve quantum Gibbs sampling and provides explicit resource estimates.

\appendix
\section{Frustration-Freeness of Parent Hamiltonian}\label{appendix:FF}

In this Appendix, we show that the parent Hamiltonian in Eq.~(\ref{equation:9}) is indeed a frustration-free Hamiltonian under the Rokhsar--Kivelson (RK) condition $(\ORK_i)^2 = V_i^e V_i^g$.  Consider the following definition of a frustration-free Hamiltonian.

\begin{lemma} Consider an arbitrary Hamiltonian written as $H = \sum_{i=1}^n h_i$ with $h_i \geq \varepsilon_i$ for all $i = 1,..,n$, where $\varepsilon_i$ is the lowest eigenvalue of $h_i$. If there is a state $\ket{\Psi}$ such that $h_i \ket{\Psi} = \varepsilon_i \ket{\Psi}$ for any $i = 1,...,n$, then $\ket{\Psi}$ is a ground state of $H$, and the ground state energy is $\mathscr{E}_G = \sum_{i=1}^n \varepsilon_i$.
\end{lemma}

We say that a Hamiltonian $H$ is frustration-free when it allows the decomposition as above and has a ground state with the above property.

\begin{proposition}
On the RK manifold $(\ORK_i)^2 = V_i^e V_i^g$, the Hamiltonian $H_q$ is frustration-free, with the hardcore Gibbs state $\ket{\Psi}$ as its zero-energy ground state, which is unique on $\HIS$.
\end{proposition}

\begin{proof}
Write $H_q = \sum_i H_i$ with
\begin{equation}
    H_i = P_i^{(0)} X_i P_i^{(0)}, \quad
    X_i = V_i^e n_i + V_i^g(1-n_i) - \ORK_i \sigma_i^x.
\end{equation}
Since $X_i$ acts only on site $i$ and $P_i^{(0)}$ only on $\mathcal N(i)$, we have $[P_i^{(0)},X_i]=0$. In the $\{\ket{0}_i,\ket{1}_i\}$ basis,
\begin{equation}
    X_i = \begin{pmatrix} V_i^g & -\ORK_i \\ -\ORK_i & V_i^e \end{pmatrix},
    \;
    \det X_i = V_i^g V_i^e - (\ORK_i)^2 = 0,
\end{equation}
where we have the last equality by the RK condition. As $\operatorname{Tr}(X_i)>0$, $X_i$ is rank-one positive semidefinite with kernel spanned by
\begin{equation}
    \ket{\phi_i} \propto \ket{0}_i + \omega_i^{1/2}\ket{1}_i,
\end{equation}
using $V_i^g/V_i^e = \omega_i$. Since the projector commutes with $X_i$, it follows that $H_i \succcurlyeq 0$, so the local ground energy is $\varepsilon_i = 0$ for every $i$.

To show that $\ket{\Psi}\in\ker H_i$ and is a ground state, it suffices to show $X_i P_i^{(0)}\ket{\Psi}=0$. Decompose $\ket{\Psi}$ according to the configuration of the neighbors of $i$. Configurations in which some neighbor of $i$ is occupied are annihilated by the hardcore projector. On the other hand, for each configuration $s$ of the vertices in $V\setminus(\{i\}\cup\mathcal N(i))$, with all of $\mathcal N(i)$ empty, the independent-set constraint leaves site $i$ free,
so the corresponding component of $\ket\Psi$ factorizes as
\begin{equation}
    \ket{\Psi}\big|_{s} \propto \ket{s}\otimes
    \big(\ket{0}_i + \omega_i^{1/2}\ket{1}_i\big) = \ket{s}\otimes\ket{\phi_i},
\end{equation}
with the relative weight $1:\omega_i^{1/2}$ being fixed by the weight $\omega_i$ of occupying $i$. Since $X_i\ket{\phi_i}=0$, we obtain $X_i P_i^{(0)}\ket{\Psi}=0$ and hence $H_i\ket{\Psi}=0$ for all $i$. Uniqueness on $\HIS$ follows from the ergodicity of the heat-bath chain on independent sets (every independent set is connected to the empty set by single-vertex removals) and Eq.~(\ref{equation:6}); on the full Hilbert space the kernel is degenerate, see Sec.~\ref{section:parent}.
\end{proof}

\section{Schrieffer--Wolff Transformation of Rydberg Hamiltonian} \label{appendix:SW}
In this Appendix, we derive the effective Hamiltonian of the Rydberg array in the blockade limit and compare it with the parent Hamiltonian $H_q$. Denote $V = \min V_{ij}$, $\Delta = \max |\Delta_i|$ and $\Omega = \max \Omega_i$. To derive, rewrite Eq.~(\ref{equation:11}) as a sum $H = H_0 + H_1$
\begin{equation}
    H = \underbrace{\sum_{\langle i,j\rangle} V_{ij}n_in_j}_{H_0} + \underbrace{\left(\frac{\hbar}{2}\sum_i\Omega_i \sigma_i^x -\hbar\sum_i \Delta_in_i\right)}_{H_1}.
\end{equation}
Performing a Schrieffer--Wolff transformation
\begin{equation}
\begin{aligned}
    \widetilde{H} &= U_SH U_S^{\dagger} \\
    &= H + [S, H] + \frac{1}{2!}[S, [S, H]] + \frac{1}{3!}[S, [S, [S, H]]] + ...\\
    &= H_0 + \left([S_1,H_0] + H_1\right) + \\
    &\quad +\left([S_2,H_0] + [S_1,H_1] + \frac{1}{2!}[S_1, [S_1, H_0]]\right) + ...
\end{aligned}
\end{equation}
for a unitary $U_S = e^S$ where $S=S_1+S_2+\dots$, with $S_k=\mathcal{O}((\Omega/V)^k)$, is an anti-Hermitian generator chosen to make $\widetilde{H}$ block diagonal in the eigenbasis of $H_0$. Assume without loss of generality a uniform $V$ throughout and set $\hbar=1$. It suffices to determine the first-order generator, which block-diagonalizes the Hamiltonian up to corrections of order $\mathcal{O}(\Omega^{2}/V)$,
\begin{equation}
    S_1 = \sum_i \sum_{d =1}^{|\mathcal{N}(i)|}\frac{\Omega_i}{2dV}\left(P_i^{(d)}\sigma_i^{+}  - P_i^{(d)} \sigma_i^{-}\right).
\end{equation}
It satisfies $[S_1,H_0]=-\sum_i\frac{\Omega_i}{2}(\mathbb{I}-P_i^{(0)})\sigma_i^x$, i.e., it removes the part of the drive that changes the number of blockade violations. Using the generator $S_1$ and expanding the Hamiltonian up to the first order
\begin{align}
    H^{(1)} = V\sum_{\langle i, j \rangle}n_i n_j + \sum_i \left(P_i^{(0)}\frac{\Omega_i}{2} \sigma_i^x - \Delta_i n_i\right)
\end{align}
gives the familiar PXP Hamiltonian with the spin flip dressed by the projector $P_i^{(0)}$; the detuning commutes with $H_0$ and is not dressed, but $n_i=P_i^{(0)}n_i$ on $\HIS$. Since the projected space prohibits neighboring excitations, the first term $V\sum_{\langle i, j \rangle}n_i n_j$ vanishes. To compare with the parent Hamiltonian, write Eq.~(\ref{equation:9}) as
\begin{equation}\label{equation:Hq-split}
H_q=\sum_iP_i^{(0)}\Big[V_i^g+(V_i^e-V_i^g)\,n_i-\ORK_i\sigma_i^x\Big],
\end{equation}
where the superscript distinguishes the RK parameter from the Rabi frequency. After the gauge transformation $\sigma_i^x\to-\sigma_i^x$ (a $\pi$ shift of the drive phase, which does not affect computational-basis statistics), the last two terms are reproduced by $H^{(1)}$ with
\begin{equation}
\frac{\Omega_i}{2}=\ORK_i=\frac{\omega_i^{1/2}}{1+\omega_i},\qquad\Delta_i=V_i^g-V_i^e=\frac{\omega_i-1}{\omega_i+1},
\end{equation}
which are bounded uniformly in $\omega_i$, so the expansion requires $V\gg1$ in these units. The first term of Eq.~(\ref{equation:Hq-split}), $\sum_iV_i^gP_i^{(0)}$, is \emph{not} reproduced. On $\HIS$ it equals the $V^g$-weighted number of sites without excited neighbor and is a genuine interaction among the neighbors of each site, of range two and of order up to the largest number of mutually non-adjacent neighbors. It is absent from Eq.~(\ref{equation:11}) at every order in $1/V$. Consequently the blockaded Rydberg array realizes the constrained model $H^{(1)}$, which lies off the RK manifold except in special cases (a clique, where the missing term reduces to a detuning; a chain, where it is a next-nearest-neighbor interaction of strength $V^g$). In general it must be added, e.g., by the blockade-conditioned ac Stark shift of Ref.~\cite{wild2021quantum}.

The leading corrections to $H^{(1)}$ follow from the second-order term $\frac12[S_1,H_1^{\mathrm{od}}]$, where $H_1^{\mathrm{od}}=\sum_i\frac{\Omega_i}{2}(\mathbb{I}-P_i^{(0)})\sigma_i^x$. Restricted to $\HIS$,
\begin{multline}
H^{(2)} = H^{(1)} +
    \frac{1}{4V}\Bigg(\sum_i \Omega_i^2 \sum_{d=1}^{|\mathcal{N}(i)|} \frac{P_i^{(d)}\sigma_i^z}{d}  \\ - \sum_{\langle i, j\rangle }\Omega_i\Omega_jP_{i, j}^{(0)}\left(\sigma^{+}_i\sigma^{-}_j + \text{h.c}\right)\Bigg)
\end{multline}
where the first term in parentheses is a multi-site interaction (the light shift of blockaded atoms; $\sigma_i^z=2n_i-1$), and the second term is an excitation hopping between neighboring sites under kinetic constraints ($P_{i,j}^{(0)}$ projects onto configurations in which no other neighbor of $i$ or $j$ is excited). These corrections are extensive, of norm $\mathcal{O}(n\Omega^2/V)$, and they are small compared with the gap $\gamma$ only if $n\Omega^2/V\ll\gamma$. The analog Hamiltonian is therefore neither exactly nor, in general, approximately frustration-free in a sense that would protect the Gibbs state, which is one more reason to implement the local projectors digitally (Sec.~\ref{section:model}).

\section{Properties of the Jackson Kernel Family} \label{appendix:jackson}

Using tools from Fourier analysis and generating functions, we compute several properties of the Jackson kernel family \cite{jackson1912approximation}, including the coefficient of the expansion in the Chebyshev basis and the expected value and variance of the normalized kernel degree. A function of the type
\begin{equation}
    \mathcal{J}_{r, J}(\theta) = \frac{1}{\mathcal{Q}_{r,J}} \left(\frac{\sin (J\theta/2)}{\sin (\theta/2)}\right)^{2r}, \quad J = 1, 2, 3,\dots
\end{equation}
where $r \in \mathbb{N}, J \in \mathbb{N}$ and
\begin{equation}
    \mathcal{Q}_{r,J} = \frac{1}{2\pi} \int_{-\pi}^{\pi} \left(\frac{\sin(J\theta/2)}{\sin(\theta/2)}\right)^{2r} \,d\theta
\end{equation}
is called a Jackson-type kernel with integer parameters $r$ and $J$; its trigonometric degree is $r(J-1)$. In particular, for the first four types $r = 1, 2, 3,4$
\begin{equation}
    \begin{aligned}
        \mathcal{J}_{1, J} (\theta) &= \frac{1}{J} \left(\frac{\sin (J\theta/2)}{\sin (\theta/2)}\right)^{2}, \qquad J=1,2,3... \\
        \mathcal{J}_{2, J} (\theta) &= \frac{3}{2J^3+J} \left(\frac{\sin (J\theta/2)}{\sin (\theta/2)}\right)^{4}\\
        \mathcal{J}_{3, J} (\theta) &= \frac{20}{11J^5 + 5J^3 + 4J} \left(\frac{\sin (J\theta/2)}{\sin (\theta/2)}\right)^{6}\\
        \mathcal{J}_{4, J} (\theta) &= \frac{315}{151J^7 + 70J^5 + 49J^3 +45J} \left(\frac{\sin (J\theta/2)}{\sin (\theta/2)}\right)^{8}\\
        &...
    \end{aligned}
\end{equation}
In the literature, $\mathcal{J}_{1, J}$ is frequently referred to as the Fej\'er kernel, and $\mathcal{J}_{2, J}$ as the Jackson kernel. The Jackson-type kernel satisfies the property that $\frac{1}{2\pi} \int_{-\pi}^\pi \mathcal{J}_{r,J}(\theta)\, d\theta = 1$.
The normalized Jackson kernel $\mathcal{K}_{r,J}$ can be expressed as
\begin{equation}
    \begin{aligned}\mathcal{K}_{r, J}(\cos \theta) &=  \frac{\mathcal{Q}_{r,J}}{J^{2r}} \mathcal{J}_{r, J} (\theta)\\  &=\frac{1}{J^{2r}} \left(\frac{\sin(J \arccos x/2)}{\sin(\arccos x/2)}\right)^{2r}.\end{aligned}
\end{equation}
where we have reparametrized $\theta = \arccos x$.

\subsection{Coefficients of Jackson Kernels in Chebyshev Basis}

The normalized Jackson kernel has an expansion in the Chebyshev basis $\mathcal{K}_{r, J}(x) = \sum_{k=0}^{r(J-1)} \mu_k T_k(x)$ with the sum of coefficients $\sum_k \mu_k = 1$. The coefficients $\{\mu_k\}$ of the normalized kernel in the Chebyshev basis can be computed with tools from Fourier analysis. It is well known that for $\mathcal{J}_{1, J}$, the kernel has the expansion \cite{grafakos2008classical}
\begin{equation}
    \mathcal{J}_{1, J}(\theta) = \sum_{|k| \leq J-1} c_{k} e^{ik\theta}, \quad c_k=\left(1 - {|k|}/{J}\right)
\end{equation}
To calculate the coefficient of the higher-order Jackson-type polynomials, we introduce a complex generating function, which is a Laurent series
\begin{equation}
    C(z) = \sum_{k \in \mathbb{Z}} c_kz^k = \frac{1}{J}\frac{(1-z^J)(1-z^{-J})}{(1-z)(1-z^{-1})}.
\end{equation}
We claim that the coefficients $c_k = [z^k]C(z)$. To see this, set $z = e^{i\theta}$, so $\mathcal{J}_{1, J}(z) = \sum_{|k| \le J-1} c_k z^k$. Observe the standard geometric sum properties
\begin{equation}
    \frac{1 - z^J}{1-z}  = 1 + z + ... + z^{J-1},
\end{equation}
\begin{equation}
    \frac{1 - z^{-J}}{1 - z^{-1}} = 1 + z^{-1} + ... + z^{-(J-1)}.
\end{equation}
Multiplying them gives
\begin{equation}
\begin{aligned}
    \frac{(1-z^J)(1-z^{-J})}{(1-z)(1-z^{-1})} &=\left(\sum_{u=0}^{J-1} z^u\right)\left(\sum_{u'=0}^{J-1} z^{-u'}\right)\\ &=\sum_{u, u'=0}^{J-1} z^{u-u'}.
\end{aligned}
\end{equation}
For a fixed integer $k$, the coefficients of $z^k$ count the number of pairs $(u, u')$ such that $u - u' = k$. For $|k| \le J-1$, the count is exactly $J - |k|$ and $0$ otherwise. Therefore
\begin{equation}
    \left[z^k\right] C(z)=\frac{J-|k|}{J}=1-\frac{|k|}{J},
\end{equation}
which is the Fourier coefficient $c_k$. Squaring $\mathcal{J}_{1,J}$ convolves its Fourier coefficients with themselves, so $C(z)^2$ generates the coefficients of $(\mathcal{J}_{1,J})^2$. More generally, $C(z)^r$ generates the coefficients of $(\mathcal{J}_{1,J})^r$. A convenient algebraic form for $C(z)^{r}$ is
\begin{equation}
    \begin{aligned}
        C(z)^{r} &=  \frac{1}{J^r}\frac{(1-z^J)^r(1-z^{-J})^r}{(1-z)^r(1-z^{-1})^r}\\ &= \frac{z^{-r(J-1)}}{J^r} \frac{(1-z^J)^{2r}}{(1-z)^{2r}}.
    \end{aligned}
\end{equation}
Expanding the two factors
\begin{equation}
    \begin{aligned}
        \left(1-z^J\right)^{2 r} &=\sum_{j=0}^{2 r}(-1)^j\binom{2 r}{j} z^{j J} \\
        (1-z)^{-2 r}&=\sum_{t \geq 0}\binom{t+2 r-1}{2 r-1} z^t
    \end{aligned}
\end{equation}
multiplying them and reading off the coefficients, we have
\begin{equation}
    c_k^{(r)}=\frac{1}{J^{r}} \sum_{j=0}^{2 r}(-1)^j\binom{2 r}{j}\binom{k+r(J-1)-j J+2 r-1}{2 r-1}
\end{equation}
with the convention that a binomial coefficient whose upper index is smaller than its lower index vanishes, symmetry $c_{-k}^{(r)} = c_k^{(r)}$ and $c_{k}^{(r)} = 0$ for $|k| > r(J-1)$.

We now expand the coefficients $c_{k}^{(r)}$ as a piecewise polynomial. Define the blocks $k \in [bJ, (b+1)J-1]$ for $b = 0, 1, ..., r - 1$, with the final block truncated at $k \leq r(J-1)$. On the block $b$, all terms with $j \ge r + b + 1$ are identically zero since their binomial tops are too small. So we may write a truncated coefficient representation
\begin{equation}
    c_k^{(r)}=\frac{1}{J^{r}} \sum_{j=0}^{r+b}(-1)^j\binom{2 r}{j}\binom{k+(r-j) J+r-1}{2 r-1}
\end{equation}
for the block $k \in [bJ, (b+1)J-1]$. Let $y_j := (r -j)J + r -1$, then
\begin{equation}
 \binom{k+y_j}{2r-1}=\frac{1}{(2r-1)!}\left(k+y_j\right)^{\underline{2r-1}}
\end{equation}
where $x^{\underline{t}}=x(x-1) \cdots(x-t+1)$ is the falling factorial. The falling polynomial can be related to the signed Stirling number of the first kind \cite{abramowitz1965handbook}, and so
\begin{equation}
    \begin{aligned}
        \binom{k+y_j}{2r-1} &=\frac{1}{(2r-1)!} \sum_{p=0}^{2r-1} s(2r-1, p)\left(k+y_j\right)^p \\
        &=\frac{1}{(2r-1)!} \sum_{p=0}^{2r-1} s(2r-1, p) \sum_{q=0}^p\binom{p}{q} y_j^{p-q} k^q .
    \end{aligned}
\end{equation}
The piecewise polynomial can be, in turn, written as
\begin{equation}
    c_k^{(r)}=\sum_{q=0}^{2r-1} a_{b, q} k^q,
\end{equation}
where the coefficients are
\begin{equation}
    \begin{aligned}
    a_{b, q}=\frac{1}{J^{r} (2r-1)!} &\sum_{j=0}^{r+b}(-1)^j\binom{2 r}{j}\\
    &\times\sum_{p=q}^{2r-1} s(2r-1, p)\binom{p}{q} y_j^{p-q} .
    \end{aligned}
\end{equation}
After the peak normalization, we have the final coefficients
\begin{equation}
    \mu_0=\frac{1}{J^{r}} c_0^{(r)}, \quad \mu_k=\frac{2}{J^{r}} c_k^{(r)}(k \geq 1) .
\end{equation}
in the Chebyshev basis, which are simply the rescaled versions of the Fourier coefficients for the Jackson kernels. For the special case where $r = 2$, we can write the coefficients $c_k^{(2)}$ as an explicit cubic polynomial on two intervals within the support:
\begin{equation}
    c_k^{(2)}= \begin{cases}\frac{3 k^3-6 J k^2-3 k+4 J^3+2 J}{6 J^2}, & 0 \leq k \leq J-1, \\ \frac{-k^3+6 J k^2-12 J^2 k+k+8 J^3-2 J}{6 J^2}, & J \leq k \leq 2 J-2, \\ 0, & k>2 J-2.\end{cases}
\end{equation}
After the peak normalization of $c_k^{(2)}$, we have exactly the coefficients $\mu_k$ in Eq.~(\ref{equation:fejer-2-coef}). The base coefficients $c_k$ are nonnegative, and convolution preserves nonnegativity, so $c_k^{(r)}$ and $\mu_k$ are nonnegative. Evaluating the expansion at $x=1$ gives $\sum_k\mu_k=\mathcal K_{r,J}(1)=1$.

\subsection{\texorpdfstring{{Kernel Weights as a Distribution of Walk Lengths}}{Kernel Weights as a Distribution of Walk Lengths}} \label{appendix:jackson-moments}
{The weights of the Jackson-type kernels have a simple probabilistic meaning, which underlies the randomized filter of Sec.~\ref{section:rkf}. The Fej\'er coefficients $c_k/J=(J-|k|)/J^2$ are the distribution of the difference $u-u'$ of two independent integers drawn uniformly from $\{0,\dots,J-1\}$. Since $C(z)^r$ generates the $r$-fold convolution, $c_k^{(r)}/J^r$ is the distribution of
\begin{equation}
k=\sum_{i=1}^{r}\big(u_i-u_i'\big),
\end{equation}
and $\mu_k$ is the distribution of $|k|$. Applying $W^k$ with this random $k$ therefore realizes the dephasing channel~(\ref{equation:rkf-channel}) whose decoherence function is $\mathcal{K}_{r,J}$: the Jackson kernels are what one obtains from the simplest randomization, sums of uniformly distributed walk lengths, and iterating a kernel filter corresponds to adding independent walk lengths. One has $\mathbb{E}[k]=0$ and $\mathbb{E}[k^2]=r(J^2-1)/6$, and for $r=2$ the mean and variance of the number of walk steps are
\begin{equation}
\begin{aligned}
\mathbb{E}|k|&=\sum_{k=0}^{2J-2}k\,\mu_k=\frac{7J^4-5J^2-2}{15J^3},\\
\operatorname{Var}|k|&=\frac{(J^2-1)(26J^6+21J^4+24J^2+4)}{225J^6},
\end{aligned}
\end{equation}
that is, $\mathbb{E}|k|\simeq7J/15=7(m+2)/30$: on average the randomized filter is about four times shallower than the deterministic filter of degree $m$.}

\section{Detailed Proof for Classical Verification of Hardcore Model}
In this section, we fill in the missing details for the definitions and bounds presented in Sec.~\ref{section:verification-classical}. {Throughout, assume a known finite graph $G=(V,E)$ with $n=|V|\ge1$, independent samples, and known promises $0<\lambda_{\min}\le\boldsymbol\lambda_{p,v},\boldsymbol\lambda_{q,v}\le\lambda_{\max}<\infty$. Write $L=2+\lambda_{\max}+\lambda_{\min}^{-1}$ and $\mathsf B=(1+\lambda_{\max})^{\Delta_G}$.} {The statistical bound does not require a correlation-decay or rapid-mixing promise. The accuracy promise for the reference-marginal oracle is separate from the task of computing those marginals.}

\subsection{Derivation of the Symmetric KL Divergence} \label{appendix:skl-derivation}

For two hardcore distributions $p, q$ on the same graph with onsite fugacities $\boldsymbol{\lambda}_p, \boldsymbol{\lambda}_q$, the log-likelihood ratio on independent sets $I$ expands as
\begin{equation}
    \ln \frac{\operatorname{Pr}_p(I)}{\operatorname{Pr}_q(I)} = \sum_{v\in V}X_v \ln \frac{\boldsymbol{\lambda}_{p, v}}{\boldsymbol{\lambda}_{q, v}}  - (\ln \mathcal{Z}_p - \ln \mathcal{Z}_q).
\end{equation}
Taking expectations under $p$, the KL divergence between $p$ and $q$ is
\begin{equation}
\begin{aligned}
    D_{\mathrm{KL}}(p \| q) &= \mathbb{E}_p\left[\ln \frac{\operatorname{Pr}_p(I)}{\operatorname{Pr}_q(I)}\right] \\
    &= \sum_{v\in V}\mathbb{E}_p[X_v] \ln \frac{\boldsymbol{\lambda}_{p, v}}{\boldsymbol{\lambda}_{q, v}} -  (\ln \mathcal{Z}_p - \ln \mathcal{Z}_q).
\end{aligned}
\end{equation}
The partition-function terms cancel in the sum $D_{\mathrm{SKL}}(p,q) = D_{\mathrm{KL}}(p \| q) + D_{\mathrm{KL}}(q \| p)$, yielding Eq.~(\ref{equation:d_skl}).

\subsection{Estimator Construction and Starvation} \label{appendix:estimator-construction}

Given $N$ independent samples $X^{(1)}, X^{(2)}, \ldots, X^{(N)} \sim p$, define for each vertex $v$ an opportunity count $A_v^{(i)}$ and a success count $B_v^{(i)}$ as
\begin{equation}
    \begin{aligned}
        A_v^{(i)} &= \mathbf{1}[X_{\mathcal{N}(v)}^{(i)} = 0], \\
        B_v^{(i)} &= \mathbf{1}[X_v^{(i)} = 1,\, X_{\mathcal{N}(v)}^{(i)} = 0],
    \end{aligned}
\end{equation}
and aggregates $A_v = \sum_i A_v^{(i)}$, $B_v = \sum_i B_v^{(i)}$. Intuitively, $A_v$ is the number of times vertex $v$ has the opportunity to be occupied given that its neighbors are unoccupied, and $B_v$ is the number of successful occupations among those opportunities. The conditional occupancy $p_v$ of $v$ satisfies
\begin{equation}
    p_v = \operatorname{Pr}\left[X_v = 1 \mid X_{\mathcal{N}(v)} = 0\right] = \frac{\boldsymbol{\lambda}_{p, v}}{1 +\boldsymbol{\lambda}_{p, v}},
\end{equation}
so we form the {conditional} maximum-likelihood estimator $\tilde{p}_v = B_v / A_v$ and
\begin{equation}
    \tilde{\boldsymbol{\lambda}}_{p,v} = \frac{\tilde{p}_v}{1-\tilde{p}_v} = \frac{B_v}{A_v - B_v}
\end{equation}
{whenever $0<B_v<A_v$. The protocol rejects if this condition fails at any vertex, including $A_v=0$, $B_v=0$, and $B_v=A_v$. These are the starvation events for the finite log-fugacity estimator. In the concentration proof, we use the extended conventions $\operatorname{logit}(0)=-\infty$ and $\operatorname{logit}(1)=+\infty$ only to include both endpoint events in a single tail bound.}

\subsection{Completeness and Soundness} \label{appendix:completeness-soundness}

\begin{proposition}[Deterministic acceptance and rejection]\label{proposition:verification-good-event}
Let $0<\varepsilon_{\mathrm S}\le1$, put $s=\sqrt{\varepsilon_{\mathrm S}/n}$, and assume $|\bar\mu_{q,v}-\mathbb E_q[X_v]|<s/4$ for every vertex. Suppose every estimator is defined and satisfies
\begin{equation}\label{equation:verification-good-errors}
\begin{aligned}
 |\ln\tilde{\boldsymbol\lambda}_{p,v}-\ln\boldsymbol\lambda_{p,v}|&<s/2,\\
 |\widetilde X_v-\mathbb E_p[X_v]|&<s/4.
\end{aligned}
\end{equation}
Then the test in Sec.~\ref{section:verification-classical} accepts when $p=q$ and rejects when $D_{\mathrm{SKL}}(p,q)\ge\varepsilon_{\mathrm S}$.
\end{proposition}
\begin{proof}
\noindent\textbf{Completeness.} If $p=q$, the true fugacities and marginal occupancies agree at every vertex. The log-fugacity error is below the test threshold $s/2$, while the empirical and oracle marginal errors add to less than $s/2$. Thus the test accepts whenever the stated bounds hold.

\noindent\textbf{Soundness.} If $D_{\mathrm{SKL}}(p,q)\ge\varepsilon_{\mathrm S}$, Eq.~(\ref{equation:d_skl}) and the pigeonhole principle give a vertex $v$ with
\begin{equation}
\begin{aligned}
 &|\ln(\boldsymbol\lambda_{p,v}/\boldsymbol\lambda_{q,v})|\\[-2pt]
 &\quad\times|\mathbb E_p[X_v]-\mathbb E_q[X_v]|
 \ge\varepsilon_{\mathrm S}/n.
\end{aligned}
\end{equation}
At least one factor is at least $s$. The corresponding empirical test statistic differs from that factor by less than $s/2$: for the marginal statistic this includes both the sampling and reference-oracle errors. It therefore exceeds $s/2$, so the test rejects. Starvation also causes rejection.
\end{proof}

\subsection{Derivation of Final Hoeffding Bounds} \label{appendix:hoeffding}
\begin{proposition}[Opportunity counts and starvation]\label{proposition:verification-starvation}
Under the stated activity promises, let $N\ge1$ independent configurations be drawn from $p$ and put
$\alpha=\min\{\lambda_{\min}/(1+\lambda_{\min}),1/(1+\lambda_{\max})\}$.
For each vertex, the opportunity probability $\tau_v:=\Pr[X_{\mathcal N(v)}=0]$ obeys $\tau_v\ge\mathsf B^{-1}$, and
\begin{equation}
\begin{aligned}
A_v&\sim\operatorname{Bin}(N,\tau_v),\\
B_v\mid A_v=k&\sim\operatorname{Bin}(k,p_v).
\end{aligned}
\end{equation}
The conditional law is asserted for counts $k$ with $\Pr[A_v=k]>0$.
The probability of any starvation event is at most $2n\exp(-N\alpha/\mathsf B)$.
\end{proposition}
\begin{proof}
Fix a vertex $v$. A configuration has an occupied opportunity, an unoccupied opportunity, or no opportunity with probabilities $\tau_vp_v$, $\tau_v(1-p_v)$, and $1-\tau_v$, respectively. Independence of configurations therefore gives the stated binomial laws.

To lower-bound $\tau_v$, order the neighbors $u_1,\ldots,u_d$ of $v$. The chain rule gives
\begin{equation}
 \tau_v=\prod_{k=1}^d
 \Pr[X_{u_k}=0\mid X_{u_1}=\cdots=X_{u_{k-1}}=0].
\end{equation}
Conditioning those sites to zero leaves a hardcore distribution on the induced graph with the same remaining activities. In that graph,
\begin{equation}
\begin{aligned}
 \Pr[X_u=1]
 &=\Pr[X_{\mathcal N(u)}=0]
       \frac{\boldsymbol\lambda_{p,u}}{1+\boldsymbol\lambda_{p,u}}\\
 &\le\frac{\lambda_{\max}}{1+\lambda_{\max}}.
\end{aligned}
\end{equation}
Each factor in the chain rule is therefore at least $(1+\lambda_{\max})^{-1}$, so $\tau_v\ge(1+\lambda_{\max})^{-\Delta_G}=\mathsf B^{-1}$.

The full starvation event is $Z_v=\{B_v=0\}\cup\{B_v=A_v\}$; it includes $A_v=0$. Since $p_v\ge\alpha$ and $1-p_v\ge\alpha$,
\begin{equation}
\begin{aligned}
 \Pr[B_v=0]&=(1-\tau_vp_v)^N
                   \le e^{-N\alpha/\mathsf B},\\
 \Pr[B_v=A_v]&=[1-\tau_v(1-p_v)]^N
                   \le e^{-N\alpha/\mathsf B}.
\end{aligned}
\end{equation}
A union bound over both tails and all vertices proves the claim. In particular,
\begin{equation}\label{eq:Nstarv}
 N\ge N_{\mathcal S}:=\frac{\mathsf B}{\alpha}
                         \ln\frac{8n}{\delta}
\end{equation}
makes starvation probability at most $\delta/4$ for $0<\delta<1$.
\end{proof}

The proof of Proposition~\ref{proposition:classical-verification} below already controls these endpoints through log-odds concentration, so it does not need an additional starvation budget.

\begin{lemma}[Binomial concentration in log-odds]\label{lemma:binomial-log-odds}
Let $\lambda\in[\lambda_{\min},\lambda_{\max}]$, $r=\lambda/(1+\lambda)$, and $Y\sim\operatorname{Bin}(k,r)$ for an integer $k\ge1$. With $\theta=\ln\lambda$ and the extended-logit conventions of Appendix~\ref{appendix:estimator-construction}, every $0<h\le1$ satisfies
\begin{equation}\label{equation:binomial-log-odds-tail}
\Pr\bigl[|\operatorname{logit}(Y/k)-\theta|\ge h\bigr]
\le2e^{-kh^2/(2eL)}.
\end{equation}
\end{lemma}
\begin{proof}
Let $\phi(\theta)=\ln(1+e^\theta)$ and $r=\operatorname{sig}(\theta)$. Then
\begin{equation}
\begin{aligned}
 \phi''(\theta)&=r(1-r),\\
 \left|\frac{d}{d\theta}\ln\phi''(\theta)\right|&=|1-2r|\le1.
\end{aligned}
\end{equation}
For $0<h\le1$ define $r_\pm=\operatorname{sig}(\theta\pm h)$. The exponential-family identity yields
\begin{equation}\label{equation:logit-kl-tail}
\begin{aligned}
 &D_{\mathrm{KL}}(\operatorname{Ber}(r_\pm)\|\operatorname{Ber}(r))\\
 &\quad=\int_0^h t\phi''(\theta\pm t)\,dt\\
 &\quad\ge\frac{e^{-h}r(1-r)h^2}{2}
 \ge\frac{h^2}{2eL}.
\end{aligned}
\end{equation}
The final inequality uses $r(1-r)\ge1/L$, which follows from
$[r(1-r)]^{-1}=2+\lambda+\lambda^{-1}\le L$ for every allowed true activity $\lambda$.
The log-odds deviation is the union of $Y/k\ge r_+$ and $Y/k\le r_-$. The binomial upper- and lower-tail Chernoff bounds, together with Eq.~(\ref{equation:logit-kl-tail}), give Eq.~(\ref{equation:binomial-log-odds-tail}). These tails include $Y=0,k$ under the extended-logit convention.
\end{proof}

\begin{proposition}[Finite-sample identity testing]\label{proposition:classical-verification}
Let $0<\varepsilon_{\mathrm S}\le1$ and $0<\delta<1$. Under the stated parameter promises, and with reference-marginal error below $\tfrac14\sqrt{\varepsilon_{\mathrm S}/n}$, the test in Sec.~\ref{section:verification-classical} distinguishes $p=q$ from $D_{\mathrm{SKL}}(p,q)\ge\varepsilon_{\mathrm S}$ with error probability at most $\delta$ using
\begin{equation}
 N\ge\frac{16e\,nL\mathsf B}{\varepsilon_{\mathrm S}}
                 \ln\frac{8n}{\delta}
\end{equation}
independent samples.
\end{proposition}
\begin{proof}
We first ensure enough opportunities. Since $A_v\sim\operatorname{Bin}(N,\tau_v)$ and $\tau_v\ge\mathsf B^{-1}$, the multiplicative Chernoff bound gives
\begin{equation}\label{equation:Av-concentration}
 \Pr[A_v<N\tau_v/2]
 \le e^{-N\tau_v/8}\le e^{-N/(8\mathsf B)}.
\end{equation}
Define $\mathcal G_v=\{A_v\ge N\tau_v/2\}$ and $\mathcal G=\bigcap_v\mathcal G_v$. Then
$\Pr(\mathcal G^c)\le n e^{-N/(8\mathsf B)}\le\delta/4$ if
\begin{equation}\label{equation:Av-requirement}
 N\ge N_{\mathcal G}:=8\mathsf B\ln\frac{4n}{\delta}.
\end{equation}

Next, write $s=\sqrt{\varepsilon_{\mathrm S}/n}$. Hoeffding's inequality and a union bound give
\begin{equation}
\begin{aligned}
 &\Pr\bigl[\exists v:\ |\widetilde X_v-\mathbb E_p[X_v]|\ge s/4\bigr]\\
 &\qquad\le2n e^{-N\varepsilon_{\mathrm S}/(8n)}.
\end{aligned}
\end{equation}
This is at most $\delta/4$ whenever
\begin{equation}\label{eq:N1}
 N\ge N_1:=\frac{8n}{\varepsilon_{\mathrm S}}
                       \ln\frac{8n}{\delta}.
\end{equation}
The quarter-$s$ error budget leaves another quarter for the reference oracle.

For the fugacity estimate, write $\theta_v=\ln\boldsymbol\lambda_{p,v}$ and $\widehat\theta_v=\operatorname{logit}(\tilde p_v)$. For each positive count $k$ with $\Pr[A_v=k]>0$, the binomial law in Proposition~\ref{proposition:verification-starvation} and Lemma~\ref{lemma:binomial-log-odds} give
\begin{equation}
 \Pr[|\widehat\theta_v-\theta_v|\ge h\mid A_v=k]
 \le2e^{-kh^2/(2eL)}.
\end{equation}
Set $h=s/2\le1/2$, and let $E_v$ denote the deviation event. Averaging the fixed-$k$ bound only over $k\ge N\tau_v/2$ gives
\begin{equation}
 \Pr(E_v\cap\mathcal G_v)
 \le2\exp\!\left(-\frac{N\varepsilon_{\mathrm S}}{16e\,nL\mathsf B}\right).
\end{equation}
To combine vertices, use intersections before taking the union bound:
\begin{equation}
\begin{aligned}
 \Pr\!\left(\mathcal G\cap\bigcup_vE_v\right)
 &\le\sum_v\Pr(E_v\cap\mathcal G_v)\\
 &\le2n\exp\!\left(-\frac{N\varepsilon_{\mathrm S}}{16e\,nL\mathsf B}\right).
\end{aligned}
\end{equation}
Thus the logit-failure contribution is at most $\delta/4$ if
\begin{equation}\label{equation:N2-fixed}
 N\ge N_2:=\frac{16e\,nL\mathsf B}{\varepsilon_{\mathrm S}}
                          \ln\frac{8n}{\delta}.
\end{equation}
On $\mathcal G$, all $A_v>0$; outside the logit-deviation events, both empirical endpoints are excluded.

Since $L\ge4$, $\mathsf B\ge1$, $n\ge1$, and $\varepsilon_{\mathrm S}\le1$, $N_2$ dominates $N_{\mathcal G}$ and $N_1$ (and also $N_{\mathcal S}$, since $\alpha^{-1}\le L$). Adding the opportunity, marginal, and logit failure probabilities gives at most $3\delta/4<\delta$. The bounds of Eq.~(\ref{equation:verification-good-errors}) therefore hold jointly with probability at least $1-\delta$, and Proposition~\ref{proposition:verification-good-event} proves the claim.
\end{proof}

The proof conditions each binomial law only on its own opportunity count $A_v$. It combines the resulting bounds through $\Pr(\mathcal G\cap\bigcup_vE_v)\le\sum_v\Pr(E_v\cap\mathcal G_v)$, without conditioning an individual binomial law on other vertices' opportunity events. Independence between the vertex estimators is neither assumed nor needed.

The final rate is $\widetilde{\mathcal O}(nL\mathsf B/\varepsilon_{\mathrm S})$, with only one factor $L$ rather than the $L^2$ from a Hoeffding--Lipschitz estimate. The Bernoulli KL estimate in Lemma~\ref{lemma:binomial-log-odds} is the step responsible for this dependence.

\section{\texorpdfstring{Detectability Lemma Operator}{Detectability Lemma Operator}} \label{appendix:halmos}
We show that the contraction generated from two reflections is equivalent to a contraction generated by DL operators up to an affine transformation. The analysis applies to two situations: (i) a bipartite graph, with the two layer projectors $P=\Pi_2$ and $Q=\Pi_1$, so that $\mathrm{DL}=QP$ and $A=\mathrm{DL}^\dagger\mathrm{DL}=PQP$; (ii) an arbitrary number of layers, with $P=\Panc$ and $Q=\Panc'=\UDL^\dagger\Panc\UDL$ of Eq.~(\ref{equation:walk}), for which $PQP=\ket{0}\bra{0}\otimes A$. To simplify the analysis, consider the following fundamental result for Hilbert space operators in operator theory
\begin{theorem} [Halmos subspace theorem \cite{halmos1969two}] \label{theorem:halmos}
If $M$ and $N$ are subspaces in generic position in Hilbert space $\mathcal{H}$ with respective projections $P$ and $Q$, then there exists a Hilbert space $\mathcal{K}$, and there exist positive contractions $S$ and $C$ on $\mathcal{K}$, with $S^2 + C^2 = \mathbb{I}$ and $\operatorname{ker}(S) = \operatorname{ker}(C) = 0$ such that $P$ and $Q$ are unitarily equivalent to
\begin{equation}
\widetilde{P} = \begin{pmatrix}
1 & 0\\
0 & 0
\end{pmatrix}
\quad \text{and} \quad
\widetilde{Q} = \begin{pmatrix}
C^2 & CS\\
CS & S^2
\end{pmatrix}
\end{equation}
respectively.
\end{theorem}

\begin{lemma}[Compression of the two-reflection walk]
\label{lemma:walk-compression}
Let $P,Q$ be orthogonal projections on a finite-dimensional Hilbert space, let $A_P=PQP|_{\operatorname{ran}P}$, and set $W=(2Q-\mathbb I)(2P-\mathbb I)$. For every integer $k$,
$PW^kP|_{\operatorname{ran}P}=T_{|k|}(2A_P-\mathbb I)$.
Moreover, $Pf(PQ)P|_{\operatorname{ran}P}=f(A_P)$ for every polynomial $f$.
\end{lemma}
\begin{proof}\normalfont
Hereafter, for ease of notation, let $P$ and $Q$ be as above. Also, for simplicity, let $\Theta$ be the self-adjoint angle operator on $\mathcal K$ for which $C = \cos\Theta$ and $S = \sin \Theta$. Let the projected subspaces be $M = P\mathcal{H}$ and $N = Q \mathcal{H}$. By Theorem~\ref{theorem:halmos}, the reflection operators $R_P=2P-\mathbb{I}$ and $R_Q=2Q-\mathbb{I}$ are unitarily equivalent to trivial blocks and 2D blocks parametrized by a principal angle $\theta \in [0, \pi/2]$, where
\begin{equation}
{R}_P = \begin{pmatrix}
\mathbb{I} & 0\\
0 & -\mathbb{I}
\end{pmatrix}
\quad \text{and} \quad
R_Q = \begin{pmatrix}
\cos 2\Theta & \sin 2\Theta\\
\sin 2\Theta & -\cos2\Theta
\end{pmatrix}
\end{equation}
respectively, which is equivalent to the Pauli matrix representation $R_P = \sigma_z$ and $R_Q = \cos(2\theta)\sigma_z + \sin(2\theta) \sigma_x$. Under the same transformation, on each SU(2) block, the walk operator $W:=R_QR_P$ is unitarily equivalent to
\begin{equation}
    W^k = \begin{pmatrix}
\cos (2k\Theta) & -\sin (2k\Theta)\\
\sin (2k\Theta) & \cos(2k\Theta)
\end{pmatrix} = e^{-i2k \theta \sigma_y}
\end{equation}
Hence, the operator $W^k$ rotates $2 k\Theta$ and has eigenvalues $\exp(\pm i2k\theta)$. Under the same construction then, the operator $QP$ has singular values $s = \{\cos\theta\}$, where $\theta$ runs over the principal angles between $M$ and $N$, so that $x=\cos^2\theta$ is the corresponding eigenvalue of $PQP$ and the rotation angle $\varphi_x=2\theta$ obeys $\cos\varphi_x=2x-1$. On the non-generic parts, $W=+1$ on $M\cap N$ and on $M^\perp\cap N^\perp$, and $W=-1$ on $M\cap N^\perp$ and on $M^\perp\cap N$. The subspace $M^\perp\cap N^\perp$ is orthogonal to the range of $P$ and is never populated when the input lies in the range of $P$; this is automatic in case (ii), where the ancillas start in $\ket{0}$, and requires a heralded projection onto the range of $\Pi_2$ in case (i).

Another important consequence of the subspace transform is the identification $P \mathcal{B}(\mathcal{H})P \cong \mathcal{B}(P\mathcal{H})$, i.e., compressing to the $P$ corner is equivalent to acting on the subspace $P\mathcal{H}$. Hence any polynomial calculus $f \in \mathbb{C}[z]$ has the following commutative diagram
\begin{center}
\begin{tikzpicture}
  \matrix (m) [matrix of math nodes, row sep=3em, column sep=4em, minimum width=2em]
  {
     \mathbb{C}[z] & \mathcal{B}(\mathcal{H}) \\
     \mathcal{B}(P\mathcal{H}) &  \mathcal{B}(P\mathcal{H}) \\};
  \path[-stealth]
    (m-1-1) edge node [left] {$\scriptstyle f \mapsto f (PQP)$} (m-2-1)
            edge node [below] {$\scriptstyle f \mapsto f (PQ)$} (m-1-2)
    (m-2-2)  edge node [below] {$\mathbb{I}$}
            node [above] {} (m-2-1.east|-m-2-2)
    (m-1-2) edge node [right] {$\scriptstyle X \mapsto PXP$} (m-2-2);
\end{tikzpicture}
\end{center}
Under the map, $Pf(PQ)P = f(PQP)$ on $P\mathcal{H}$.
Indeed, $P(PQ)^sP=(PQP)^s$ for every integer $s\ge1$, while the constant term compresses to $P$, the identity on $P\mathcal H$.
This mapping allows us to extract Chebyshev polynomials of $PQP$ from the powers of the walk by projecting onto $P$. Consider the dephasing completely positive trace-preserving (CPTP) channel
\begin{equation}
    \mathcal{D}_{}(\rho) = K_0 \rho K_0^{\dagger} + K_1 \rho K_1^{\dagger}
\end{equation}
which has two Kraus operators $K_0 = P$ and $K_1 = \mathbb{I} - P$. Applying the local dephasing channel $\mathcal{D}$, the Hilbert space is split into two blocks $\mathcal{B}(P\mathcal{H}) \oplus \mathcal{B}(P^{\perp}\mathcal{H})$. On the image $\mathcal{B}(P\mathcal{H})$,
\begin{equation}
    \begin{aligned}
&P W^{\pm k} P = PT_k(2 PQP - P)P.
    \end{aligned}
\end{equation}
\end{proof}

We can treat $PW^{\pm k}P$ as an effective shifted and rescaled Chebyshev polynomial $T_k(2A - \mathbb{I}) |_{\operatorname{Im}(P)}$, which is effectively a primitive for constructing any filter $f_m(x)$ [this is Eq.~(\ref{equation:walk-block})]. For a filter $f_m$ whose stopband bound holds on $[-1,1-\tilde\delta]$, the affine change $y=2x-1$ gives
\begin{equation}
\begin{aligned}
\sup_{0\le x\le1-\tilde\delta}|f_m(2x-1)|
 &=\sup_{-1\le y\le1-2\tilde\delta}|f_m(y)|\\
 &\le\sup_{-1\le y\le1-\tilde\delta}|f_m(y)|.
\end{aligned}
\end{equation}
This applies to the Jackson kernels. It does not justify replacing $\mathcal P_m(A)$ by $\mathcal P_m(2A-\mathbb I)$, since $\mathcal P_m$ was designed for $[0,1-\tilde\delta]$. For example, $\tilde\delta=1/5$ and $m=1$ give $\mathcal P_1(-1)=-7/3$. The valid implementation changes the polynomial basis, as in Eq.~(\ref{equation:walk-basis}), while retaining the operator $\mathcal P_m(A)$. The functions $T_k(2x-1)$ are the natural basis for the filters: in it the optimal filter has nonnegative weights that sum to one, Eq.~(\ref{equation:walk-basis}), whereas its expansion in $\{T_k(x)\}$ has large coefficients of both signs. The nonnegativity is what permits the randomized implementations of Sec.~\ref{section:rkf}.

\section{\texorpdfstring{{Detailed Derivations of Annealed and Randomized Filtering}}{Detailed Derivations of Annealed and Randomized Filtering}} \label{appendix:derivations}
{This Appendix collects the derivations behind the statements of Secs.~\ref{section:chebyshev}, \ref{section:annealing}, and \ref{section:rkf}.}

\subsection{\texorpdfstring{{Walk-basis Representation of the Optimal Filter}}{Walk-basis Representation of the Optimal Filter}} \label{appendix:walk-basis}
{With the dilation factor $b:=(1-\tilde{\delta})^{-1/2}>1$ the optimal filter of Eq.~(\ref{equation:Pm}) reads $\mathcal{P}_m(x)=T_{2m}(b\sqrt{x})/T_{2m}(b)$. Equation~(\ref{equation:walk-basis}) follows from the fact that, for $b\ge1$, the coefficients $\tau_{r,k}(b)$ of the expansion
\begin{equation}\label{equation:dilation}
T_r(bz)=\sum_{k=0}^{r}\tau_{r,k}(b)\,T_k(z)
\end{equation}
are nonnegative. This is trivial for $r\le1$. If it holds for all orders below $r$, then $\frac{d}{db}T_r(bz)=rz\,U_{r-1}(bz)$, where the Chebyshev polynomial of the second kind $U_{r-1}$ is a nonnegative combination of $T_{r-1},T_{r-3},\dots$, and multiplication by $z$ preserves nonnegativity because $zT_k=\frac12(T_{k+1}+T_{|k-1|})$; hence $\tau_{r,k}'(b)\ge0$ for $b\ge1$, while $\tau_{r,k}(1)=\delta_{k,r}$. Setting $z=\sqrt{x}=\cos(\theta/2)$ gives $T_{2k}(z)=\cos k\theta=T_k(2x-1)$, and only even orders appear by parity, so that
\begin{equation}
w_k=\frac{\tau_{2m,2k}(b)}{T_{2m}(b)}\ \ge0,\qquad \sum_{k=0}^{m}w_k=\mathcal{P}_m(1)=1 .
\end{equation}
In the basis $T_k(x)$ of the unshifted variable, by contrast, the coefficients of $\mathcal{P}_m$ have both signs and an $\ell_1$ norm that grows rapidly with $m$.}

\subsection{\texorpdfstring{{Overlaps Along the Ladder and Sequential Heralded Filtering}}{Overlaps Along the Ladder and Sequential Heralded Filtering}} \label{appendix:overlaps}
{Let $\Xi_j:=\mathcal{Z}(\boldsymbol{\omega}^{(j)})$ and $\langle\cdot\rangle_j$ denote the partition function and the Gibbs average at rung $j$ of the ladder~(\ref{equation:ladder}). Since $\mathcal{Z}(\boldsymbol{\omega})\le\prod_v(1+\omega_v)$, the first overlap is $o_1=1/\Xi_1\ge e^{-c_0}$. For $j\ge2$,
\begin{equation}
\braket{\Psi_{j-1}|\Psi_j}=\frac{\mathcal{Z}\big(e^{c_\beta/2n}\boldsymbol{\omega}^{(j-1)}\big)}{\sqrt{\Xi_{j-1}\Xi_j}} .
\end{equation}
The log-partition function $\Gamma(t):=\ln\mathcal{Z}(e^{t}\boldsymbol{\omega}^{(1)})$ is convex, and $\Gamma'(t_j)=\langle|I|\rangle_j$ at $t_j:=(j-1)c_\beta/n$, so that
\begin{equation}\label{equation:overlap-telescoping}
\begin{aligned}
\ln o_j&=\big[\Gamma(t_{j-1}+\tfrac{c_\beta}{2n})-\Gamma(t_{j-1})\big]\\
&\quad-\big[\Gamma(t_j)-\Gamma(t_{j-1}+\tfrac{c_\beta}{2n})\big]\\
&\ge-\frac{c_\beta}{2n}\,\big(\langle|I|\rangle_j-\langle|I|\rangle_{j-1}\big).
\end{aligned}
\end{equation}
The right-hand side telescopes, and since $0\le\langle|I|\rangle\le n$,
\begin{equation}\label{equation:overlap-refined}
\begin{aligned}
\prod_{j=1}^{\ell}o_j&\ge\exp\Big[-c_0-\frac{c_\beta}{2n}\big(\langle|I|\rangle_\ell-\langle|I|\rangle_1\big)\Big]\\
&\ge e^{-c_0-c_\beta/2},
\end{aligned}
\end{equation}
which is Eq.~(\ref{equation:overlap-product}). Applied to a single step, Eq.~(\ref{equation:overlap-telescoping}) gives $o_j\ge e^{-c_\beta/2}$.

For sequential filtering, starting from $\ket{\tilde{\Psi}_0}=\ket{0^n}$, let $\ket{\tilde{\Psi}_j}=\mathcal{P}_m(A_j)\ket{\tilde{\Psi}_{j-1}}$ be the unnormalized state after $j$ successful filters, where $A_j$ belongs to the parent Hamiltonian at $\boldsymbol{\omega}^{(j)}$. On $\HIS$, $\mathcal{P}_m(A_j)-\ket{\Psi_j}\bra{\Psi_j}$ annihilates $\ket{\Psi_j}$ and has norm at most the leakage $\epsilon_f\le2e^{-2m\sqrt{\tilde{\delta}_{\min}}}$ of $f=\mathcal{P}_m$. Decomposing $\ket{\tilde{\Psi}_j}=\braket{\Psi_j|\tilde{\Psi}_j}\ket{\Psi_j}+\ket{\tilde{\Psi}_j^\perp}$ therefore gives $\|\ket{\tilde{\Psi}_j^\perp}\|\le\epsilon_f$ and
\begin{equation}
|\braket{\Psi_j|\tilde{\Psi}_j}|\ \ge\ |\braket{\Psi_{j-1}|\tilde{\Psi}_{j-1}}|\,o_j^{1/2}-\epsilon_f .
\end{equation}
Iterating from $\braket{\Psi_0|\tilde{\Psi}_0}=1$ yields
\begin{equation*}
|\braket{\Psi_\ell|\tilde{\Psi}_\ell}|\ \ge\ \prod_jo_j^{1/2}-\ell\epsilon_f .
\end{equation*}
The probability that all flags succeed is
\begin{equation*}
p_{\mathrm{succ}}=\|\ket{\tilde{\Psi}_\ell}\|^2\ \ge\ |\braket{\Psi_\ell|\tilde{\Psi}_\ell}|^2,
\end{equation*}
which is Eq.~(\ref{equation:psucc}), and the fidelity of the normalized output with $\ket{\Psi_\ell}$ obeys
\begin{equation*}
1-F=\|\ket{\tilde{\Psi}_\ell^\perp}\|^2/p_{\mathrm{succ}}\ \le\ \epsilon_f^2/p_{\mathrm{succ}} .
\end{equation*}
With $\epsilon_f\le e^{-c_0/2-c_\beta/4}\min\{1/(2\ell),\sqrt{\kappa}/2\}$ one obtains $p_{\mathrm{succ}}\ge\frac14e^{-c_0-c_\beta/2}$ and $1-F\le\kappa$; this requires $m=\mathcal{O}(\tilde{\delta}_{\min}^{-1/2}\log(\ell/\kappa))$.}

\subsection{\texorpdfstring{{Shorter Ladders with Bounded Consecutive Overlaps}}{Shorter Ladders with Bounded Consecutive Overlaps}} \label{appendix:coarse}

\leavevmode
The fine ladder of Eq.~(\ref{equation:ladder}) guarantees a constant total overlap for sequential heralding. A coherent traversal with phase rotations about the rung states needs only constant consecutive overlaps. We first prove that a shorter ladder exists, and then give a traversal bound conditional on a supplied rung list, suitable block encodings, and a known gap lower bound. No cost for discovering the ladder or certifying the gap is included in that conditional bound.

Let $\boldsymbol{\omega}(t):=e^{t}\boldsymbol{\omega}^{(1)}$ for $0\le t\le t_\star$, where $t_\star:=(\ell-1)c_\beta/n\ge0$, so that $\boldsymbol{\omega}(t_j)=\boldsymbol{\omega}^{(j)}$ and $\boldsymbol{\omega}(t_\star)=\boldsymbol{\omega}$, and let $\ket{\Psi(t)}$ and $\langle\cdot\rangle_t$ denote the coherent Gibbs state and the Gibbs average at $\boldsymbol{\omega}(t)$. With $\Gamma(t)=\ln\mathcal{Z}(\boldsymbol{\omega}(t))$ as above, the overlap $o(t,t'):=|\braket{\Psi(t)|\Psi(t')}|^2$ is given by
\begin{equation}\label{equation:overlap-general}
-\ln o(t,t')=\Gamma(t)+\Gamma(t')-2\,\Gamma\big(\tfrac{t+t'}{2}\big).
\end{equation}
For $t<t'$ the right-hand side increases with $t'$, because $\Gamma'$ is increasing, and by the argument that led to Eq.~(\ref{equation:overlap-telescoping}),
\begin{equation}\label{equation:overlap-area}
-\ln o(t,t')\ \le\ \tfrac12\,(t'-t)\,\big(\langle|I|\rangle_{t'}-\langle|I|\rangle_{t}\big).
\end{equation}

\begin{lemma}[Existence of a short overlap ladder]
\label{lemma:coarse-ladder-existence}
If $t_\star>0$, then for every $0<o_{\min}<1$ there are rungs $0=\tau_0<\tau_1<\dots<\tau_{\tilde{\ell}}=t_\star$ with $o_j:=o(\tau_{j-1},\tau_j)\ge o_{\min}$ for all $j$ and
\begin{equation}\label{equation:coarse-bound}
\begin{aligned}
\tilde{\ell}\ &\le\ 1+\sqrt{\frac{t_\star\,\big(\langle|I|\rangle_{t_\star}-\langle|I|\rangle_0\big)}{2\ln(1/o_{\min})}}\\
&\le\ 1+\sqrt{\frac{n\,t_\star}{2\ln(1/o_{\min})}} .
\end{aligned}
\end{equation}
When $t_\star=0$, no interval is required.
\end{lemma}
\begin{proof}\normalfont
Choose the rungs greedily: $\tau_j$ is the largest $t\le t_\star$ with $o(\tau_{j-1},t)\ge o_{\min}$. Continuity and $o(t,t)=1$ ensure that each nonterminal step makes positive progress. For $j<\tilde{\ell}$ this gives $-\ln o(\tau_{j-1},\tau_j)=\ln(1/o_{\min})$ and hence, by Eq.~(\ref{equation:overlap-area}), $\Delta\tau_j\,\Delta\langle|I|\rangle_j\ge2\ln(1/o_{\min})$, where $\Delta\tau_j:=\tau_j-\tau_{j-1}$ and $\Delta\langle|I|\rangle_j:=\langle|I|\rangle_{\tau_j}-\langle|I|\rangle_{\tau_{j-1}}$. By the Cauchy--Schwarz inequality,
\begin{equation}
\begin{aligned}
(\tilde{\ell}-1)\sqrt{2\ln(1/o_{\min})}&\le\sum_j\big(\Delta\tau_j\,\Delta\langle|I|\rangle_j\big)^{1/2}\\
&\le\Big(\sum_j\Delta\tau_j\Big)^{1/2}\Big(\sum_j\Delta\langle|I|\rangle_j\Big)^{1/2},
\end{aligned}
\end{equation}
and the two sums are at most $t_\star$ and $\langle|I|\rangle_{t_\star}-\langle|I|\rangle_0\le n$. The same estimate bounds the length of every nonterminal prefix, so the greedy process terminates and obeys Eq.~(\ref{equation:coarse-bound}).
\end{proof}

The overlap with a candidate rung can be written in terms of expectations at the current rung,
\begin{equation*}
o(\tau,\tau')=\langle e^{(\tau'-\tau)|I|/2}\rangle_\tau^2\big/\langle e^{(\tau'-\tau)|I|}\rangle_\tau ;
\end{equation*}
but this identity alone does not bound the cost of estimating those expectations. For example, on one vertex take current fugacity $a\in(0,1)$ and next fugacity $1$, so $h=\log(1/a)$. For the occupancy $N\in\{0,1\}$ and $Y=e^{hN}$ under the current law, as $a\downarrow0$,
\begin{equation}\label{equation:coarse-variance-example}
\begin{aligned}
o&=\frac{(1+\sqrt a)^2}{2(1+a)}\longrightarrow\frac12,\\
\frac{\operatorname{Var}(Y)}{(\mathbb E Y)^2}
 &=\frac{(1-a)^2}{4a}\longrightarrow\infty .
\end{aligned}
\end{equation}
Thus constant overlap does not ensure bounded relative variance of the denominator observable. Constructive adaptive schedules require additional machinery, such as that developed in Refs.~\cite{vstefankovivc2009adaptive,harrow2020adaptive}, and its resource assumptions must be checked separately. Here the shorter-ladder traversal is conditional on having the rung list.

\begin{corollary}[Equidistant ladder from a variance bound]
\label{corollary:variance-ladder}
Suppose $V>0$ bounds $\operatorname{Var}_t(|I|)$ throughout $[0,t_\star]$. An equidistant ladder, with a possibly shorter final interval and spacing
$h=2\sqrt{\ln(1/o_{\min})/V}$, has consecutive overlaps at least $o_{\min}$ and at most $\lceil t_\star/h\rceil$ intervals. In particular, $V=\mathcal O(n)$ gives $\tilde\ell=\mathcal O(1+\sqrt n\,t_\star)$.
\end{corollary}
\begin{proof}\normalfont
Since $\Gamma''(t)=\mathrm{Var}_t(|I|)$, Eq.~(\ref{equation:overlap-general}) gives $-\ln o(t,t')\le V(t'-t)^2/4$. Each interval of length at most $h$ therefore satisfies the required overlap bound, and the stated interval count follows.
\end{proof}

If the rungs are instead chosen such that all products $\Delta\tau_j\,\Delta\langle|I|\rangle_j$ are equal, a ladder of $\ell'$ rungs with $\ell'>1$ satisfies $\prod_jo_j\ge\exp[-nt_\star\ell'/(2(\ell'-1)^2)]$ by Eq.~(\ref{equation:overlap-area}) and the same Cauchy--Schwarz argument. This sufficient bound is constant for $\ell'$ of order $nt_\star$ and motivates the explicit fine ladder. It is not a lower bound on the length of every possible heralded protocol.

\begin{lemma}[Selective phases from a normalized block encoding]
\label{lemma:coarse-selective-phase}
Let $\Pi_j^{\mathrm{gs}}:=\ket{\Psi(\tau_j)}\bra{\Psi(\tau_j)}$, let $\mathcal I_0$ append the zero flag register, and set $\Pi_{\mathrm f}=\mathcal I_0\mathcal I_0^\dagger$. All system operators and norms below are restricted to $\HIS$. Suppose a $1$-normalized unitary block encoding $\mathcal U_j$ satisfies
\begin{equation}\label{equation:coarse-filter-block}
\begin{aligned}
\mathcal I_0^\dagger\mathcal U_j\mathcal I_0&=f_j(A_j),\\
f_j(A_j)\Pi_j^{\mathrm{gs}}&=\Pi_j^{\mathrm{gs}},\\
\|f_j(A_j)(\mathbb I-\Pi_j^{\mathrm{gs}})\|&\le\epsilon_f .
\end{aligned}
\end{equation}
Define
\begin{equation}\label{equation:coarse-phase-gate}
\begin{aligned}
V_j(\varphi)&:=\mathcal U_j^\dagger
 \big[\mathbb I+(e^{i\varphi}-1)\Pi_{\mathrm f}\big]
 \mathcal U_j,\\
\mathcal S_j(\varphi)&:=\mathbb I+(e^{i\varphi}-1)\Pi_j^{\mathrm{gs}} .
\end{aligned}
\end{equation}
Then $V_j(\varphi)$ is unitary, implements the ground-state phase exactly, and satisfies
$\|V_j(\varphi)\mathcal I_0-\mathcal I_0\mathcal S_j(\varphi)\|\le2\epsilon_f$.
\end{lemma}
\begin{proof}\normalfont
The normalized ground block saturates the unitary norm, so
$\mathcal U_j\mathcal I_0\Pi_j^{\mathrm{gs}}=\mathcal I_0\Pi_j^{\mathrm{gs}}$ and $V_j(\varphi)$ applies exactly the desired ground phase. On the orthogonal complement,
\begin{equation}\label{equation:coarse-phase-error}
\begin{aligned}
&(V_j(\varphi)\mathcal I_0-\mathcal I_0)
 (\mathbb I-\Pi_j^{\mathrm{gs}})\\
&\quad=(e^{i\varphi}-1)\mathcal U_j^\dagger
 \mathcal I_0f_j(A_j)(\mathbb I-\Pi_j^{\mathrm{gs}}),\\
&\|V_j(\varphi)\mathcal I_0-\mathcal I_0\mathcal S_j(\varphi)\|
 \le2\epsilon_f .
\end{aligned}
\end{equation}
Thus two filter calls implement the required phase rotation to the claimed accuracy on zero-flag inputs; $-V_j(\pi)$ approximates the ground-state reflection. A hybrid argument bounds a sequence of such gates by summing their errors on the ideal zero-flag states.
\end{proof}

The operator $2f_j(A_j)-\mathbb I$ is generally nonunitary and cannot itself serve as a physical reflection. Lemma~\ref{lemma:coarse-selective-phase} supplies a genuine unitary with the required action on zero-flag inputs. The restriction to $\HIS$ excludes spurious common-kernel vectors outside the independent-set subspace.

Applying Lemma~\ref{lemma:coarse-selective-phase} to a normalized block encoding of $\mathcal{P}_m(A_j)$ implements a selective phase rotation about $\ket{\Psi(\tau_j)}$ with error at most $2\epsilon_f$ using two filter calls. For fixed $o_{\min}$, fixed-point amplitude amplification maps $\ket{\Psi(\tau_{j-1})}$ to $\ket{\Psi(\tau_j)}$ with error $\epsilon'$ using $\mathcal{O}(\log(1/\epsilon'))$ phase rotations about each of the two states \cite{wocjan2008speedup}; the first step, from $\ket{0^n}$ to $\ket{\Psi(0)}$, has overlap at least $e^{-c_0}$ and is treated in the same way. Including initialization, there are $1+\tilde{\ell}$ transitions. With $\epsilon'=\mathcal{O}(\sqrt{\kappa}/(1+\tilde{\ell}))$, and $\epsilon_f$ smaller than $\epsilon'$ by the number of rotations per transition, the errors add up to an infidelity $\kappa$. Using $\mathcal{O}(\log(2(1+\tilde{\ell})/\kappa))$ rotations per transition and $\mathcal{O}(\tilde{\delta}_{\min}^{-1/2}\log(2(1+\tilde{\ell})/\kappa))$ DL sweeps per rotation, the coherent Gibbs state is prepared with
\begin{equation}\label{equation:cost-coarse}
\begin{aligned}
N_{\mathrm{DL}}
&=\mathcal{O}\!\left(
\frac{1+\tilde{\ell}}{\sqrt{\tilde{\delta}_{\min}}}
\log^2\frac{2(1+\tilde{\ell})}{\kappa}
\right)\\
&=\widetilde{\mathcal{O}}\!\left(
(1+\sqrt{nt_\star})
\sqrt{1+\frac{\Delta_G^2}{\gamma_{\min}}}
\right).
\end{aligned}
\end{equation}
DL sweeps. Here $\gamma_{\min}$ covers all rung states used in the traversal, including the initial rung. For fixed $o_{\min}$ and $c_0$, and a path extent $t_\star$ bounded by a polylogarithmic function of $n$, the assumptions $\Delta_G\ge1$ and $\gamma_{\min}\le1$ reduce this bound to $\widetilde{\mathcal{O}}(\sqrt n\,\Delta_G/\sqrt{\gamma_{\min}})$. Under these conditions, the dependence on $n$ improves from linear to square root relative to Eq.~(\ref{equation:cost}), up to logarithmic factors, matching the scaling of quantum simulated annealing \cite{somma2008quantum, wocjan2008speedup, harrow2020adaptive}. This traversal remains conditional on a supplied coarse ladder, suitable coherent primitives, and known gap bounds. It requires coherence across $\mathcal{O}(\log(2(1+\tilde{\ell})/\kappa))$ filters per transition.

\subsection{\texorpdfstring{{Randomized Kernel Filtering as a Dephasing Channel}}{Randomized Kernel Filtering as a Dephasing Channel}} \label{appendix:rkf}
{The walk of Eq.~(\ref{equation:walk}) is a product of two reflections, about the range of $\Panc$ and about that of $\Panc':=\UDL^\dagger\Panc\UDL$, with $\Panc\Panc'\Panc=\ket{0}\bra{0}\otimes A$. By the two-subspace analysis of Appendix~\ref{appendix:halmos}, for every eigenvector $\ket{v_x}$ of $A$ with eigenvalue $x$ the state $\ket{0}\ket{v_x}$ lies in a $W$-invariant subspace of dimension at most two on which $W$ is a rotation by an angle $\varphi_x$ with $\cos\varphi_x=2x-1$. In particular $W\ket{0}\ket{\psi_0}=\ket{0}\ket{\psi_0}$ and
\begin{equation}\label{equation:walk-block}
(\bra{0}\otimes\mathbb{I})\,W^{k}\,(\ket{0}\otimes\mathbb{I})=T_{|k|}(2A-\mathbb{I}),\quad k\in\mathbb{Z}.
\end{equation}
The channel $\mathcal{E}_f$ of Eq.~(\ref{equation:rkf-channel}) multiplies the coherence between eigenvectors of $W$ with eigenphases $\varphi$ and $\varphi'$ by
\begin{equation}
\sum_k\hat{\mu}_ke^{ik(\varphi-\varphi')}=\sum_{k\ge0}\mu_k\cos[k(\varphi-\varphi')]
\end{equation}
Since $\ket{0}\ket{\psi_0}$ has eigenphase zero, its coherence with the block of $\ket{0}\ket{v_x}$ is multiplied by $\sum_k\mu_k\cos(k\varphi_x)=f(x)$. If $f$ has leakage $\epsilon_f$, then for every state $\rho$ on $\HIS$
\begin{equation}\label{equation:rkf-pinching}
\begin{aligned}
\mathcal{E}_f(\rho)&=F_\rho\,\ket{0,\psi_0}\bra{0,\psi_0}+\rho_\perp\\
&\quad+\big(\ket{0,\psi_0}\bra{\xi}+\mathrm{h.c.}\big),\\
F_\rho&:=\braket{\psi_0|\rho|\psi_0},\qquad\|\ket{\xi}\|\le\epsilon_f/2,
\end{aligned}
\end{equation}
where $\rho_\perp\succcurlyeq0$ and $\ket{\xi}$ are supported on the orthogonal complement of $\ket{0,\psi_0}$. Indeed, $W^k\ket{0,\psi_0}=\ket{0,\psi_0}$ gives the first term exactly. Writing $\bra{\psi_0}\rho=F_\rho\bra{\psi_0}+\bra{u}$ with $\braket{u|\psi_0}=0$ and $\|\ket{u}\|^2\le F_\rho(1-F_\rho)$, the symmetric average $\sum_k\hat{\mu}_kW^k$ acts on $\ket{0}\ket{u}$ blockwise as multiplication by $f(x)$, so that $\ket{\xi}=\sum_k\hat{\mu}_kW^k\ket{0}\ket{u}$ has norm at most $\epsilon_f/2$.

The argument uses nothing but a block encoding of $\mathrm{DL}$ and therefore applies to every graph and every coloring. The walk has many fixed vectors besides $\ket{0}\ket{\psi_0}$, namely all vectors orthogonal to the ranges of both $\Panc$ and $\Panc'$, but these are orthogonal to the flag space, in which the input $\ket{0}\bra{0}\otimes\rho$ lies. This is the point to watch for the ancilla-free walk $W=(2\Pi_1-\mathbb{I})(2\Pi_2-\mathbb{I})$ of bipartite graphs (Sec.~\ref{section:implementation}), in which $\Pi_2$ plays the role of $\Panc$. Its fixed space on $\HIS$ is $\mathrm{span}\{\ket{\psi_0}\}\oplus(\ker\Pi_1\cap\ker\Pi_2)$, of dimension $\dim\HIS-\operatorname{rank}\Pi_1-\operatorname{rank}\Pi_2+2$ and the coherence between $\ket{\psi_0}$ and the second summand is not removed, so that Eq.~(\ref{equation:rkf-pinching}) holds for inputs in the range of $\Pi_2$ only. For arbitrary inputs it is restored by applying the layer reflection $2\Pi_2-\mathbb{I}$ with probability $1/2$ before the walk, which is a non-selective measurement of $\Pi_2$. Along the ladder the omitted coherence is of second order in the step, because $n_i\ket{\Psi_j}$ lies in the range of $\Pi_2$ for $i\in C_1$ and in that of $\Pi_1$ for $i\in C_2$.

Let $\rho_j$ be the state of the atoms after stage $j$ of the traversal of Sec.~\ref{section:rkf}, $\rho_0=\ket{0^n}\bra{0^n}$, and let $F_j:=\braket{\Psi_j|\rho_{j-1}|\Psi_j}$ be the fidelity of the input of stage $j$ with $\ket{\Psi_j}$. Equation~(\ref{equation:rkf-pinching}) gives $\braket{\Psi_j|\rho_j|\Psi_j}\ge F_j$ and
\begin{equation}
F_{j+1}\ \ge\ F_j\,o_{j+1}-\epsilon_f ,\qquad F_1=o_1,
\end{equation}
hence $\braket{\Psi_\ell|\rho_\ell|\Psi_\ell}\ge F_\ell\ge\prod_jo_j-\ell\epsilon_f$, which together with Eq.~(\ref{equation:overlap-product}) is Eq.~(\ref{equation:rkf-fidelity}). By Eq.~(\ref{equation:rkf-pinching}), the readout distribution after the last stage is $F_\ell$ times the Gibbs distribution plus a nonnegative remainder of weight $1-F_\ell$ and a signed term of $\ell_1$ norm at most $\epsilon_f$, so that its total-variation distance from the Gibbs distribution is at most $1-F_\ell+\epsilon_f/2$. If the block-encoding ancillas are measured after each stage and the run is aborted unless they are found in $\ket{0}$, the same recursion holds for the unnormalized states: all heralds are passed with probability at least the right-hand side of Eq.~(\ref{equation:rkf-fidelity}), and the conditional fidelity obeys the same bound.

The heralded branch of $\mathcal{E}_f$ is the map $\rho\mapsto\sum_k\mu_k\,T_k(2A-\mathbb{I})\,\rho\,T_k(2A-\mathbb{I})$, a mixture of Chebyshev terms. It multiplies the population of an excited eigenvector by
\begin{equation}
\sum_k\mu_kT_k(2x-1)^2=\frac12[1+\sum_k\mu_k\cos(2k\varphi_x)]\approx\frac12
\end{equation}
rather than by $f(x)^2$: a single application is not a filter. What it does is destroy the coherence with $\ket{\psi_0}$, and this becomes a state-preparation primitive only along a path of slowly varying ground states.

\begin{proposition}[Odd heralded contraction]
\label{proposition:odd-walk-contraction}
Suppose the excited spectrum of $A$ on $\HIS$ lies in $[0,1-\tilde\delta]$, with $0<\tilde\delta\le1/2$. Let
$m_{\rm h}=\max\{2,\lceil[4\tilde\delta(1-\tilde\delta)]^{-1/2}\rceil\}$.
Choose $d$ uniformly from $\{1,3,\ldots,2m_{\rm h}-1\}$ and herald the sequence $S_d$ of Eq.~(\ref{equation:odd-sequence}) on its zero flag. The averaged accepted map preserves ground-state weight and contracts excited-state weight by a factor of at most $3/4$. After $r_{\rm h}$ rounds, the acceptance probability satisfies
\begin{equation}
F\le p_{\rm acc}\le F+(3/4)^{r_{\rm h}}(1-F),
\end{equation}
and the conditional infidelity is bounded by $(3/4)^{r_{\rm h}}(1-F)/F$ for $F>0$. Along an annealing ladder, $(3/4)^{r_{\rm h}/2}$ replaces the coherent-filter leakage in the sequential-heralding bounds.
\end{proposition}

\begin{proof}\normalfont
Let $\mathrm{DL}=\sum_x\sqrt{x}\,\ket{u_x}\bra{v_x}$ be the singular value decomposition on $\HIS$, with $\sqrt{x}=\cos\theta_x$, and let $S_d$ be the sequence of Eq.~(\ref{equation:odd-sequence}). It is the singular value transformation with trivial phases \cite{gilyen2019quantum}, whose flagged block is $\pm K_d$ with
\begin{equation}\label{equation:odd-block}
K_d:=T_d^{(\mathrm{SV})}(\mathrm{DL})=\sum_x\cos(d\,\theta_x)\,\ket{u_x}\bra{v_x} .
\end{equation}
Since $\ket{\psi_0}$ is a left and a right singular vector with $\theta=0$, $K_d\ket{\psi_0}=K_d^\dagger\ket{\psi_0}=\ket{\psi_0}$: the accepted branch $\rho\mapsto K_d\rho K_d^\dagger$ conserves $\braket{\psi_0|\rho|\psi_0}$ and maps the orthogonal complement of $\ket{\psi_0}$ into itself. For $d$ uniform on $\{1,3,\dots,2m_{\mathrm{h}}-1\}$,
\begin{equation}\label{equation:q-contraction}
\begin{aligned}
\mathbb{E}_d\big[K_d^\dagger K_d\big]&=q(A),\\
q(\cos^2\theta)&=\frac12+\frac{\sin(4m_{\mathrm{h}}\theta)}{4m_{\mathrm{h}}\sin(2\theta)},
\end{aligned}
\end{equation}
with $q(1)=1$ and $q(0)=0$.
The restriction $\tilde\delta\le1/2$ can always be imposed by capping a larger separation bound. For this heat-bath parent Hamiltonian, $\gamma\le1$: evaluating the variational gap formula on a nonconstant occupancy coordinate $n_v$ gives
\begin{equation}\label{equation:heatbath-gap-upper}
\gamma\le
\frac{\mathbb E_\pi[\operatorname{Var}(n_v\mid n_{V\setminus\{v\}})]}
     {\operatorname{Var}_\pi(n_v)}
\le1 .
\end{equation}
Thus the DL separation bound satisfies $\tilde\delta\le1/2$ for $\Delta_G\ge1$. On the central interval
$\arcsin\sqrt{\tilde\delta}\le\theta\le\pi/2-\arcsin\sqrt{\tilde\delta}$,
the correction to $1/2$ in Eq.~(\ref{equation:q-contraction}) has modulus at most
$[8m_{\mathrm h}\sqrt{\tilde\delta(1-\tilde\delta)}]^{-1}\le1/4$.
In the remaining interval put $\eta=\pi/2-\theta$, so $0\le\eta\le\pi/4$ and the correction is
$-\sin(4m_{\mathrm h}\eta)/[4m_{\mathrm h}\sin(2\eta)]$.
It is nonpositive when the numerator sine is nonnegative. Otherwise $4m_{\mathrm h}\eta\ge\pi$; using $\sin(2\eta)\ge4\eta/\pi$ gives
\begin{equation}\label{equation:odd-endpoint-bound}
\frac{|\sin(4m_{\mathrm h}\eta)|}
 {4m_{\mathrm h}\sin(2\eta)}
\le\frac{\pi}{16m_{\mathrm h}\eta}\le\frac14 .
\end{equation}
The endpoint $\eta=0$ is read by continuity and gives $q(0)=0$.
Hence $q(A)\le3/4$ on the orthogonal complement of $\ket{\psi_0}$ in $\HIS$ where every accepted round multiplies the weight there by at most $3/4$ on average, which gives Eq.~(\ref{equation:heralded-rounds}) for $F>0$. Along the ladder, with $r_{\mathrm{h}}$ rounds per rung, let $G_j$ be the weight of $\ket{\Psi_j}$ and $J_j$ the remaining weight in the unnormalized accepted state after rung $j$. Then $J_j\le(3/4)^{r_{\mathrm{h}}}$ and $\sqrt{G_{j+1}}\ge\sqrt{o_{j+1}G_j}-\sqrt{J_j}$, which is the recursion of the coherent filter with $\epsilon_f$ replaced by $(3/4)^{r_{\mathrm{h}}/2}$.
\end{proof}

\subsection{\texorpdfstring{{Unbiased Estimation of Expectation Values}}{Unbiased Estimation of Expectation Values}} \label{appendix:rlcu}
{If only expectation values of diagonal observables $\hat{O}=\sum_IO_I\ket{I}\bra{I}$ are needed, as in Sec.~\ref{section:algorithms-for-counting-independent-sets}, the cross terms that a classical mixture discards can be recovered with one additional qubit. Draw two independent sequences $\boldsymbol{k}=(k_1,\dots,k_\ell)$ and $\boldsymbol{k}'=(k_1',\dots,k_\ell')$ from the filter distributions, prepare a control qubit in $\ket{+}$, apply $W_j^{k_j}$ ($W_j^{k_j'}$) at stage $j$ if the control is in $\ket{0}$ ($\ket{1}$), measure the flags after each stage, and finally measure the control in the $X$ basis (outcome $\mathsf{x}=\pm1$) and the atoms in the computational basis (outcome $I$). With $\mathsf{b}=1$ if all flags are zero and $\mathsf{b}=0$ otherwise,
\begin{equation}\label{equation:rlcu}
\begin{aligned}
\mathbb{E}\big[\mathsf{x}\,\mathsf{b}\,O_I\big]&=\bra{0^n}\Upsilon^\dagger\,\hat{O}\,\Upsilon\ket{0^n},\\
\Upsilon&:=f_\ell(A_\ell)\cdots f_1(A_1).
\end{aligned}
\end{equation}
The ratio of the empirical means of $\mathsf{x}\mathsf{b}O_I$ and of $\mathsf{x}\mathsf{b}$ therefore estimates $\langle\hat{O}\rangle_\ell$ with a bias $\mathcal{O}(\epsilon_f\|\hat{O}\|)$, exponentially small in the degree for the weights $w_k$, and to additive accuracy $\varepsilon$ with $\mathcal{O}(\|\hat{O}\|^2/\varepsilon^2)$ shots, because $\mathbb{E}[\mathsf{x}\mathsf{b}]=\|\Upsilon\ket{0^n}\|^2\ge\frac14e^{-c_0-c_\beta/2}$ by Eq.~(\ref{equation:psucc}). This randomized linear combination of walk powers needs weights of unit $\ell_1$ norm: signed weights would cost a sampling overhead $\|\mu\|_1^{4\ell}$, which is why nonnegativity is essential here.}

\section{Detailed Proof for Computing the Hardcore Partition Function} \label{appendix:hardcore}
Let $G=(V, E)$ be a UDG with $n$ vertices, and let $\ell$ be the schedule length. If there exists an almost unbiased Gibbs sampler ${S}$, then there is an $(\varepsilon, \delta)$-approximation scheme for $\Xi$ such that
\begin{equation}
    \operatorname{Pr}\left[(1-\varepsilon)\Xi \leq \widetilde{\Xi} \leq (1 + \varepsilon) \Xi\right] \geq 1- \delta
\end{equation}
by making ${\mathcal{O}}(\ell^2\varepsilon^{-2}\alpha^{-1} \ln(\ell/\delta))$ calls to ${S}$ per rung, i.e., ${\mathcal{O}}(\ell^3\varepsilon^{-2}\alpha^{-1} \ln(\ell/\delta))$ calls in total. We first show the conditions under which $\varrho_i \in [\alpha, 1]$ for some constant $\alpha$ so that each individual ratio is not too small to estimate. Consider first fixing the temperature $\beta$, and a batch deletion of $|D|$ vertices. For every vertex $v \in V$, split the independent sets of $G$ according to whether it contains the vertex $v$
\begin{equation}
    \Xi_G= \Xi_{G\setminus v} + \omega_v \Xi_{G\setminus \mathcal{N}[v]}
\end{equation}
where $\omega_v = \boldsymbol{\lambda}_v e^{\beta}$ is the effective fugacity and $\mathcal{N}[v]= \{v\} \cup \mathcal{N}(v)$ is the set that contains $v$ and its neighborhood. Since $G\setminus \mathcal{N}[v]$ is an induced subgraph of $G\setminus v$, we must have $\Xi_G \geq (1 + \omega_v) \Xi_{G\setminus \mathcal{N}[v]}$, and thus
\begin{equation}
    \langle n_v\rangle = \underset{I\sim\pi_{\beta,{\boldsymbol{\lambda}}}}{\Pr}[v \in I] = \frac{\omega_v \Xi_{G \setminus \mathcal{N}[v]}}{\Xi_{G\setminus v} + \omega_v \Xi_{G\setminus \mathcal{N}[v]}} \leq \frac{\omega_v}{1 +\omega_v}
\end{equation}
Let $D$ be the vertex set to be deleted, then
\begin{equation}
    \begin{aligned}
    \underset{I\sim\pi_{\beta,{\boldsymbol{\lambda}}}}{\Pr}[D \cap I \neq \emptyset] &= \Pr\big[\cup_{v\in D}\{v\in I\}\big]\\
    &\leq \sum_{v\in D} \Pr[v\in I] = \sum_{v\in D}\langle n_v\rangle.
    \end{aligned}
\end{equation}
Intuitively, $\langle n_v\rangle$ is the probability that site $v$ is occupied by a particle. Equivalently, it is the thermodynamic response of the system to the local chemical potential at site $v$. The probability that $D$ does not intersect a randomly sampled independent set $I$ is given as
\begin{equation}
    \underset{I\sim\pi_{\beta,{\boldsymbol{\lambda}}}}{\Pr}[D\cap I = \emptyset] \geq 1 - \sum_{v\in D} \frac{\omega_v}{1 + \omega_v}
\end{equation}
and is precisely the ratio $\varrho_i$. This union bound is positive only for $|D|<1+1/\omega$, i.e., for single deletions when $\omega\ge1$. A bound that never degenerates follows by deleting the vertices of $D$ one at a time and applying $\Xi_{G'\setminus v}/\Xi_{G'}=1-\langle n_v\rangle_{G'}\ge1/(1+\omega_v)$ to each intermediate graph $G'$:
\begin{equation}\label{equation:deletion-bound}
    \varrho_i=\frac{\Xi_{G\setminus D}}{\Xi_G}\ \ge\ \prod_{v\in D}\frac{1}{1+\omega_v}\ \ge\ 1-\sum_{v\in D}\frac{\omega_v}{1+\omega_v},
\end{equation}
so that $\alpha\ge(1+\omega_{\max})^{-|D|}$, where $|D|$ is the deletion budget. For temperature moves ($\beta_{i+1} < \beta_i$ at fixed $\boldsymbol{\lambda}$), the ratio estimator satisfies $\varrho_i(I) = e^{-(\beta_{i}-\beta_{i+1})|I|} \in[e^{-(\beta_i-\beta_{i+1})n},1]$, so that $\beta_{i} - \beta_{i+1} \leq c_\beta/n$ for a constant $c_\beta > 0$ guarantees $\varrho_i\ge e^{-c_\beta}$.

\begin{lemma}
    Suppose that for all $0 \leq i \leq \ell-1$ the estimator $\tilde{\varrho}_i$ is an $(\varepsilon/2\ell, \delta/\ell)$-approximation for $\varrho_i$. Then $\widetilde{\Xi}:=\prod_{i}\tilde{\varrho}_i^{-1}$ satisfies $\Pr[|\widetilde{\Xi}/\Xi-1| \leq \varepsilon] \geq 1-\delta$.
    \end{lemma}
    \begin{proof}
    For each $0 \leq i \leq \ell-1$, we have $\operatorname{Pr}\big[|\tilde{\varrho}_i - \varrho_i| \leq (\varepsilon/2\ell) \varrho_i\big] \geq 1 - \delta/\ell$.
    This is equivalent to the statement $\operatorname{Pr}\big[|\tilde{\varrho}_i - \varrho_i| > (\varepsilon/{2\ell}) \varrho_i\big]< \delta/\ell$. By the union bound, the probability that $|\tilde{\varrho}_i - \varrho_i| > (\varepsilon /2\ell)\varrho_i$ for any $i$ is at most $\delta$. Therefore $|\tilde{\varrho}_i - \varrho_i| \leq (\varepsilon/2\ell)\varrho_i$ for all $i$ with probability at least $1-\delta$. This is equivalent to the statement that
    \begin{equation}
    1-\frac{\varepsilon}{2\ell} \leq \frac{\tilde{\varrho}_i}{\varrho_i} \leq 1+
    \frac{\varepsilon}{2\ell}
    \end{equation}
    holds for all $i$ with probability at least $1-\delta$. It follows that when these bounds hold for all $i$, the bounds can be combined to obtain
    \begin{equation}
    1-\frac{\varepsilon}{2} \leq \left(1-\frac{\varepsilon}{2\ell}\right)^\ell \leq \prod_{i=0}^{\ell-1}\frac{\tilde{\varrho}_i}{\varrho_i} \leq \left(1 + \frac{\varepsilon}{2\ell}\right)^\ell \leq e^{\varepsilon/2},
    \end{equation}
    and therefore $1-\varepsilon\le e^{-\varepsilon/2}\le \widetilde{\Xi}/\Xi\le(1-\varepsilon/2)^{-1}\le1+\varepsilon$ for $0<\varepsilon\le1$.
    Therefore, all we need is a method for obtaining an $(\varepsilon/2\ell, \delta/\ell)$-approximation for the $\varrho_i$.
\end{proof}

\begin{figure}
\begin{algorithm}[H]
    \caption{Estimating $\varrho_i$}\label{alg:ratio}
    \begin{algorithmic}
		\Procedure{Estimation} {Parameters $(\beta_{i}, \boldsymbol{\lambda}^{(i)}), (\beta_{i+1}, \boldsymbol{\lambda}^{(i+1)})$}:
        \State{$Z = 0$}
        \For{$N = \lceil{864 \ell^2 \varepsilon^{-2}\alpha^{-1}\ln(2\ell/\delta)}\rceil$ trials}:
            \State Sample $I \sim S(\beta_{i}, \boldsymbol{\lambda}^{(i)})$
                \If{$\boldsymbol{\lambda}^{(i+1)} \prec \boldsymbol{\lambda}^{(i)}$}
                \State \Comment{Vertex deletion move}
                \State If $D \cap I = \emptyset$, let $Z \gets Z+1$
                \Else
                \State \Comment{Global temperature move, $\beta_{i+1}<\beta_i$}
                \State Draw $u \sim \mathrm{Unif}[0,1]$
                \State If $u \leq \exp[-(\beta_{i+1} - \beta_{i})H_c(I)]\,=e^{-(\beta_i-\beta_{i+1})|I|}$, let $Z \gets Z + 1$
                \EndIf
        \EndFor
        \Return{$\tilde{\varrho}_i \leftarrow Z/N $}
		\EndProcedure
	\end{algorithmic}
\end{algorithm}
\end{figure}

\begin{proposition}
    There is an algorithm that produces an $(\varepsilon/2\ell, \delta/\ell)$-approximation of $\varrho_i$ with $\widetilde{\mathcal{O}}(\ell^2/(\alpha\varepsilon^2))$ calls to a $(\varepsilon\alpha/(6\ell))$-biased independent set sampler $S$, and in turn provides a $(\varepsilon, \delta)$-estimate of $\Xi$.
\end{proposition}

\begin{proof} Consider Algorithm~\ref{alg:ratio} that estimates the ratio $\varrho_i$. We show that when $\ell \geq 1$ and $0 < \varepsilon \leq 1$, the algorithm above yields an $(\varepsilon/2\ell, \delta/\ell)$-approximation for $\varrho_i$. Let $Z_k$ be the indicator variable for the $k$-th trial. Since $S$ is at most $(\varepsilon\alpha/6\ell)$-biased in total variation, we have $\left|\operatorname{Pr}[Z_k = 1] - \varrho_i\right| \leq \alpha\varepsilon/6\ell$, i.e., $\left|\mathbb{E}[Z_k] - \varrho_i\right| \leq \varepsilon\alpha/6\ell$. By the linearity of expectations
\begin{equation}
    |\mathbb{E}[\tilde{\varrho}_i] - \varrho_i| = \left|\mathbb{E}\left[\frac{\sum_{k=1}^N Z_k}{N}\right] - \frac{\Xi(\beta_{i+1}, \boldsymbol{\lambda}^{(i+1)})}{\Xi(\beta_i, \boldsymbol{\lambda}^{(i)})}\right| \leq \frac{\varepsilon\alpha}{6\ell}.
\end{equation}

For the remainder of the proof, we show that $\tilde{\varrho}_i$ will be close to $\mathbb{E}[\tilde{\varrho}_i]$ for a large enough number of samples. Using the previous bounds that $\varrho_i \geq \alpha$, we have $\mathbb{E}[{\tilde{\varrho}}_i] \geq \varrho_i - \varepsilon\alpha/6\ell \geq \alpha - \varepsilon\alpha/6\ell \geq \alpha/2$. Apply the following simplified Chernoff Bound. Let $X_1,...,X_N$ be i.i.d.\ indicator variables, with $\mu = \mathbb{E}[X_k]$. If $N \geq 3\ln(2/\delta')/(\varepsilon'^2 \mu)$, then
\begin{equation}
    \operatorname{Pr}\left[\left|\frac{1}{N}\sum_{k=1}^N X_k - \mu\right| \geq \varepsilon' \mu \right] \leq \delta'.
\end{equation}
With $\varepsilon'=\varepsilon/(12\ell)$, $\delta'=\delta/\ell$ and $\mu\ge\alpha/2$, it suffices to have the number of samples of $N$ satisfy
\begin{equation}
    N \geq \frac{3\ln(2\ell/\delta)}{(\varepsilon^2/144\ell^2)(\alpha/2)} = \frac{864 \ell^2}{\varepsilon^{2}\alpha} \ln \frac{2\ell}{\delta}
\end{equation}
to bound the probability
\begin{equation}
\begin{aligned}
    \operatorname{Pr}\left[\left|\frac{\tilde{\varrho}_i}{\mathbb{E}\left[\tilde{\varrho}_i\right]}-1\right| \geq \frac{\varepsilon}{12 \ell}\right]&=\operatorname{Pr}\left[\left|\tilde{\varrho}_i-\mathbb{E}\left[\tilde{\varrho}_i\right]\right| \geq \frac{\varepsilon}{12 \ell} \mathbb{E}\left[\tilde{\varrho}_i\right]\right] \\
    &\leq {\delta}/{\ell} .
\end{aligned}
\end{equation}
Equivalently, with probability $1-\delta / \ell$, $1-\varepsilon/12\ell \leq \tilde{\varrho}_i/{\mathbb{E}\left[\tilde{\varrho}_i\right]} \leq 1+\varepsilon/12\ell$. Since $\left|\mathbb{E}\left[\tilde{\varrho}_i\right]-\varrho_i\right| \leq \varepsilon\alpha / 6 \ell$ and  $\varrho_i \geq \alpha$, we have that $1-\varepsilon/(6\ell) \leq 1-\varepsilon\alpha/(6 \ell \varrho_i) \leq \mathbb{E}\left[\tilde{\varrho}_i\right]/\varrho_i \leq 1+\varepsilon\alpha/(6 \ell \varrho_i)\leq 1+\varepsilon/(6 \ell)$. It follows that, with probability $1-\delta / \ell$,
\begin{equation}
\left(1-\frac{\varepsilon}{6 \ell}\right)\left(1-\frac{\varepsilon}{12 \ell}\right) \leq \frac{\tilde{\varrho}_i}{\varrho_i} \leq\left(1+\frac{\varepsilon}{6 \ell}\right)\left(1+\frac{\varepsilon}{12 \ell}\right)
\end{equation}
which implies that
\begin{equation}
    1-\frac{\varepsilon}{2 \ell} \leq \frac{\tilde{\varrho}_i}{\varrho_i}  \leq 1+\frac{\varepsilon}{2 \ell}
\end{equation}
that gives the desired $(\varepsilon / 2\ell, \delta / \ell)$-approximation. Finally, given the $(\varepsilon / 2\ell, \delta / \ell)$-approximation of $\varrho_i$, the preceding Lemma gives $|\widetilde{\Xi}/\Xi-1|\le\varepsilon$ with probability at least $1-\delta$.
Thus, given a $(\varepsilon\alpha/6\ell)$-biased quantum sampler, we have constructed a randomized algorithm that approximates the partition function $\Xi$ with $\widetilde{\mathcal{O}}(\ell^2/(\alpha\varepsilon^2))$ calls to the sampler $S$ per rung and $\widetilde{\mathcal{O}}(\ell^3/(\alpha\varepsilon^2))$ calls in total.
\end{proof}

\subsection{\texorpdfstring{{Improved Estimators}}{Improved Estimators}} \label{appendix:improved-estimators}
If every sample is drawn from a distribution within total-variation distance $\eta$ of the Gibbs distribution, the $N_{\mathrm{tot}}$ samples of a run can be coupled to exact samples such that all of them coincide with probability at least $1-N_{\mathrm{tot}}\eta$. It therefore suffices to analyze exact samples and to require $\eta\le1/(16N_{\mathrm{tot}})$, at the price of a failure probability $1/16$. For samples obtained by measuring a state of infidelity $\kappa$ one has $\eta\le\sqrt{\kappa}$, so that $\kappa\le(16N_{\mathrm{tot}})^{-2}$ is sufficient; this enters the cost of the heralded filter only logarithmically.

Let $\tilde{\varrho}_i$ be the empirical means of Algorithm~\ref{alg:ratio} with $N$ exact samples per rung, independent across rungs. The product $\prod_i\tilde{\varrho}_i$ is an unbiased estimator of $\prod_i\varrho_i=1/\Xi$ with
\begin{equation}
\begin{aligned}
\frac{\mathbb{E}\big[\prod_i\tilde{\varrho}_i^{\,2}\big]}{\prod_i\varrho_i^{2}}&=\prod_{i=0}^{\ell-1}\Big(1+\frac{1-\varrho_i}{N\varrho_i}\Big)\\
&\le e^{\ell/(N\alpha)} .
\end{aligned}
\end{equation}
For $N\ge32\ell/(\alpha\varepsilon^2)$ its relative variance is at most $e^{\varepsilon^2/32}-1\le\varepsilon^2/31$, and Chebyshev's inequality gives a relative error of at most $\varepsilon/2$ for the product, hence $|\widetilde{\Xi}/\Xi-1|\le\varepsilon$, with probability at least $1-4/31$. Including the coupling, a run fails with probability at most $1/5$, and the median of $\lceil6\ln(1/\delta)\rceil$ independent runs is within $(1\pm\varepsilon)$ of $\Xi$ with probability at least $1-\delta$. The total number of samples is $\mathcal{O}(\ell^2\alpha^{-1}\varepsilon^{-2}\log(1/\delta))$, against $\mathcal{O}(\ell^3\alpha^{-1}\varepsilon^{-2}\log(\ell/\delta))$ for the rule of Algorithm~\ref{alg:ratio}.

In the notation of Appendix~\ref{appendix:coarse}, define for $j=1,\dots,\tilde{\ell}$
\begin{equation}\label{equation:two-sided}
\begin{aligned}
\varrho_j^{\uparrow}&:=\big\langle e^{\Delta\tau_j|I|/2}\big\rangle_{\tau_{j-1}},\\
\varrho_j^{\downarrow}&:=\big\langle e^{-\Delta\tau_j|I|/2}\big\rangle_{\tau_j},
\end{aligned}
\end{equation}
so that $\ln\varrho_j^{\uparrow}=\Gamma(\tau_{j-1}+\frac12\Delta\tau_j)-\Gamma(\tau_{j-1})$, $\ln\varrho_j^{\downarrow}=\Gamma(\tau_j-\frac12\Delta\tau_j)-\Gamma(\tau_j)$, and
\begin{equation}\label{equation:two-sided-product}
\begin{aligned}
\Xi&=\frac{1}{\varrho_\emptyset}\prod_{j=1}^{\tilde{\ell}}\frac{\varrho_j^{\uparrow}}{\varrho_j^{\downarrow}},\\
\varrho_\emptyset&:=\Pr\nolimits_{t=0}[I=\emptyset]\ \ge\ e^{-c_0}.
\end{aligned}
\end{equation}
By Eq.~(\ref{equation:overlap-general}) the two random variables have the same relative second moment,
\begin{equation}\label{equation:rel-variance}
\begin{aligned}
\frac{\langle e^{\Delta\tau_j|I|}\rangle_{\tau_{j-1}}}{(\varrho_j^{\uparrow})^2}&=\frac{\langle e^{-\Delta\tau_j|I|}\rangle_{\tau_j}}{(\varrho_j^{\downarrow})^2}\\
&=\frac{1}{o(\tau_{j-1},\tau_j)}\le\frac{1}{o_{\min}} ,
\end{aligned}
\end{equation}
so that the estimation problem is well conditioned exactly when consecutive coherent Gibbs states overlap. Let $\tilde{\varrho}_j^{\uparrow}$, $\tilde{\varrho}_j^{\downarrow}$ and $\tilde{\varrho}_\emptyset$ be empirical means over independent batches of $N$ exact samples, and $\widetilde{\Xi}$ the corresponding estimate of Eq.~(\ref{equation:two-sided-product}). Its numerator and its denominator are unbiased, with relative variances at most $e^{v}-1$, where $v:=[\tilde{\ell}(1/o_{\min}-1)+e^{c_0}-1]/N$. For
\begin{equation}\label{equation:two-sided-N}
N\ \ge\ \frac{144}{\varepsilon^2}\Big[\tilde{\ell}\Big(\frac{1}{o_{\min}}-1\Big)+e^{c_0}-1\Big]
\end{equation}
each of them is within $(1\pm\varepsilon/3)$ of its mean with probability at least $14/15$ by Chebyshev's inequality, and then $|\widetilde{\Xi}/\Xi-1|\le\varepsilon$. With the coupling a run fails with probability at most $1/5$, and the median of $\lceil6\ln(1/\delta)\rceil$ runs achieves confidence $1-\delta$. A run uses $N_{\mathrm{tot}}=(2\tilde{\ell}+1)N$ samples; with Eq.~(\ref{equation:coarse-bound}) and $o_{\min}=1/e$ this is Eq.~(\ref{equation:bridge-N}).}

\section{\texorpdfstring{{Summary of Notation}}{Summary of Notation}} \label{appendix:notation}
{Table~\ref{table:notation} collects the symbols used in the main text and in the appendices.}

\begin{table}[H]%
\caption{\label{table:notation}{Summary of Notation.}}
{\footnotesize%
\begin{tabular}{@{}p{0.29\linewidth}p{0.64\linewidth}@{}}
\hline\hline
Symbol & Meaning\\
\hline
$G=(V,E)$, $n$, $\Delta_G$ & graph, number of vertices $n=|V|$, maximum degree\\
$\mathcal{N}(i)$, $\mathcal{N}[i]$ & open and closed neighborhood of vertex $i$\\
$\mathcal{S}(G)$, $I$, $\HIS$ & independent sets of $G$; one of them; $\mathrm{span}\{\ket{I}\}$\\
$\boldsymbol{\lambda}$, $\beta$, $\omega_i$ & fugacities, inverse temperature, effective fugacity $\omega_i=\boldsymbol{\lambda}_ie^{\beta}$\\
$\Xi_G(\beta,\boldsymbol{\lambda})$, $\mathcal{Z}$, $\pi$ & partition function, $\mathcal{Z}(\boldsymbol{\lambda})=\Xi_G(0,\boldsymbol{\lambda})$; Gibbs distribution\\
$\ket{\Psi}\equiv\ket{\psi_0}$, $\ket{\psi_\perp}$ & coherent Gibbs state (ground state of $H_q$); a state orthogonal to it\\
$H_q=\sum_iH_i$, $P_i^{(d)}$ & parent Hamiltonian, local projectors; projector onto $d$ excited neighbors of $i$\\
$\ORK_i$, $V_i^{e}$, $V_i^{g}$ & Rokhsar--Kivelson parameters, Eq.~(\ref{equation:9})\\
$\Omega_i$, $\Delta_i$, $V_{ij}$ & Rabi frequency, detuning, interaction, Eq.~(\ref{equation:11})\\
$M$, $\eta_k$, $\gamma$ & heat-bath chain, its eigenvalues; gap of $H_q$ on $\HIS$, Eq.~(\ref{equation:gap-relation})\\
$C_a$, $\Pi_a$, $\ncol$ & color classes (layers), layer projectors, number of layers\\
$\mathrm{DL}$, $A$, $\tilde{\delta}$ & DL sweep, $A=\mathrm{DL}^\dagger\mathrm{DL}$, $\tilde{\delta}=\gamma/(\Delta_G^2+\gamma)$\\
$T_k$, $\mathcal{P}_m$, $w_k$ & Chebyshev polynomials; optimal filter of degree $m$; its weights, Eq.~(\ref{equation:walk-basis})\\
$\mathcal{K}_{r,J}$, $\mu_k$ & Jackson-type kernel with parameters $r,J$ and polynomial degree $r(J-1)$; its weights\\
$\epsilon_f$, $\kappa$ & leakage of a filter $f$; infidelity of a prepared state\\
$\UDL$, $\Panc$, $W$ & block encoding of $\mathrm{DL}$, flag projector, walk, Eq.~(\ref{equation:walk})\\
$\ell$, $c_\beta$, $c_0$ & length and constants of the ladder, Eq.~(\ref{equation:ladder})\\
$\boldsymbol{\omega}^{(j)}$, $\ket{\Psi_j}$, $o_j$ & rung $j$, its Gibbs state, overlap $|\braket{\Psi_{j-1}|\Psi_j}|^2$\\
$\tilde{\ell}$, $o_{\min}$, $t_\star$ & length of the coarse ladder, its overlap bound, extent of the path, Eq.~(\ref{equation:coarse-bound})\\
$\varrho_j^{\uparrow}$, $\varrho_j^{\downarrow}$ & two-sided ratios, Eq.~(\ref{equation:two-sided})\\
$m_{\mathrm{h}}$, $r_{\mathrm{h}}$ & largest half-length and number of rounds of the heralded randomized filter, Eq.~(\ref{equation:heralded-rounds})\\
$p$, $q$ & sampled (unknown) and reference distributions\\
$\varepsilon$, $\delta$, $N$ & accuracy, failure probability, number of samples\\
$\varrho_i$, $\alpha$ & ratios of the telescoping product, their lower bound\\
$\ln$, $\log$ & natural logarithm; unspecified base inside $\mathcal{O}(\cdot)$\\
\hline\hline
\end{tabular}}
\end{table}

\newpage

\bibliography{sampling}%

\end{document}